\documentclass{aa}  

\usepackage{xcolor}
\usepackage{color}
\usepackage{multirow}
\usepackage{graphicx}
\usepackage{txfonts}
\usepackage{lipsum}
\usepackage{subcaption}         
\usepackage{lscape}             
\usepackage{placeins}           

\usepackage{bm}       
\usepackage{hyperref}
\hypersetup{colorlinks=true,allcolors=[rgb]{0,0,0.8}}

\DeclareSymbolFont{CMmi}{OML}{cmm}{m}{it}
\DeclareMathSymbol{\wCM}{\mathalpha}{CMmi}{`w}

\begin{document}

   \title{ADELINE simulations. I. The impact of dark energy on the properties of massive galaxy clusters}

   \subtitle{$\bm{\wCM}$CDM model dependence \& AGN feedback}

\author{
F. Tornatore\inst{\ref{aff1}}\fnmsep\thanks{E-mail: \texttt{felix.tornatore@obspm.fr}}
\and P.S. Corasaniti\inst{\ref{aff1},\ref{aff2}}
\and A. M. C. Le Brun\inst{\ref{aff1}}
\and Y. Dubois\inst{\ref{aff2}}
}

\institute{
LUX, Observatoire de Paris, Universit\'e PSL, Sorbonne Universit\'e, CNRS, 92190 Meudon, France
\label{aff1}
\and
Institut d'Astrophysique de Paris, UMR 7095, CNRS, and Sorbonne Universit\'e, 98 bis boulevard Arago, 75014 Paris, France
\label{aff2}
}

\titlerunning{ADELINE simulations. I. Dark energy effects on massive galaxy clusters}
\authorrunning{Tornatore et al.}
\date{Received December XX, 2026}

\abstract{We introduce the \textsc{adeline} simulations: high-resolution zoom-in hydrodynamical simulations of 9 massive galaxy clusters evolved in a $\Lambda$CDM and two $\wCM$CDM dark energy models with constant equation of state, $\wCM=-0.8$ (quintessence) and $\wCM=-1.2$ (phantom). Using phase-matched initial conditions, cosmological parameters fixed to the Planck-2018 best-fit values, and consistent baryonic physics, including AGN feedback, we investigate the impact of dark energy on cluster formation, internal structure, and global properties from $z=3$ to the present. Quintessence and phantom cosmologies lead to earlier and later mass assembly, respectively, causing differences in DM, stellar and gas mass distributions, largest at high redshift. These reflect the different initial fluctuation amplitudes required to match the same present-day $\sigma_8$. Although the differences decrease towards the present, they do not vanish, indicating that non-linear structure formation retains a memory of the cosmological growth history, especially in cluster inner regions. The baryonic response is more complex: a coupling between AGN feedback and dark energy modelling strongly amplifies stellar mass differences in certain systems. The intracluster medium's thermodynamic properties, especially pressure and temperature distributions, also retain dark energy signatures. Variations in $\wCM$ significantly affect the mean Compton-Y parameter and X-ray luminosity at high redshift, but more modestly at low $z$. The $Y_{500}$-$M_{500}$ relation is remarkably stable across cosmologies, with small differences at low masses, whereas the $L_{X,500}$-$M_{500}$ relation exhibits a stronger, though still weak, dependence on $\wCM$. Our results highlight the redshift- and observable-dependent impact of dark energy on galaxy clusters and the importance of accounting for baryonic physics when interpreting these signatures.}


   \maketitle
   \nolinenumbers
   
\section{Introduction}\label{sec:intro}
Over the past decade, substantial efforts have been devoted to the development of increasingly sophisticated numerical simulations of galaxy clusters. Driven by the rapid growth and increasing precision of observational cluster samples, these simulations have become essential for interpreting the wealth of available data, providing predictions of the processes governing the gravitational assembly of clusters as well as the complex baryonic physics that shapes the distribution and thermodynamic properties of the intra-cluster (ICM) medium. 

Large-volume, high-resolution dark-matter-only (DMO) simulations have long been used in cosmological studies to obtain precise predictions for the abundance, spatial clustering, and internal structure of the dark matter (DM) haloes hosting galaxy clusters \citep[e.g.][]{2008ApJ...688..709T,2012MNRAS.426.2046A,Klypin2016}. However, the increasing availability of large cosmological hydrodynamical simulations, such as \textsc{cosmo-owls} \citep{LeBrun_2014}, \textsc{magneticum} \citep{Hirschmann2014,Dolag2025}, \textsc{bahamas} \citep{McCarthy2017}, \textsc{flamingo} \citep{Schaye2023} or \textsc{millennium-tng} \citep{2023MNRAS.524.2539P} has demonstrated that baryonic physics can significantly modify cluster observables, and cannot, in general, be treated as a small correction to DMO predictions. Processes such as radiative cooling, star formation, stellar and Active Galaxy Nuclei (AGN) feedback alter the distribution of gas and dark matter, thereby affecting cluster mass profiles, gas fractions, thermodynamic properties, and observable-mass scaling relations that are key to infer cosmological parameters from observations of galaxy clusters \citep[e.g.][]{2017MNRAS.466.4442L,Mummery2017,Barnes2017,Schaye2023,2025MNRAS.544...67A}.

Complementary to these large-volume simulations, zoom-in hydrodynamical simulations have provided higher mass and spatial resolution. From the first studies, conducted on single systems \citep[e.g.][]{Sijacki2007, Sijacki2008, Dubois2010, Dubois2011, Teyssier2011, Martizzi2012}, 
to the recent suites of zoom-in simulations that consider large samples of galaxy clusters (e.g. \textsc{rhapsody-g} \citep{Hahn_2017}, \textsc{c-eagle} \citep{Barnes2017}, \textsc{the Three Hundred} project \citep[The300,][]{Cui2018, Cui2022}, \textsc{fable} \citep{Henden2018}, \textsc{rhapsody-c} \citep{Pellissier2023}, \textsc{tng-cluster} \citep{Nelson2024}), these works have shown that the thermodynamic and structural properties of galaxy clusters are  shaped by the interplay between the gravitational mass assembly and baryonic feedback. In particular, the redistribution of gas by radiative processes and AGN feedback can significantly alter the ICM density, entropy, temperature, and pressure profiles, while the overall cluster structure retains signatures of its mass-accretion history and dynamical state. Consequently, clusters with similar present-day masses can exhibit markedly different internal structures depending on their recent assembly histories, with dynamically disturbed systems showing particularly strong deviations from the profiles of relaxed objects \citep{Cui2018,Henden2018,Cui2022}. 

Most hydrodynamical studies of galaxy clusters have so far been performed within the standard $\Lambda$CDM framework. However, because baryonic processes act in concert with the gravitational assembly of dark matter haloes, their impact on cluster properties may depend on the underlying cosmological model. This possibility is supported by DMO simulations, which have shown that the internal structure of massive haloes varies with the assumed dark energy (DE) scenario. As an example, early studies of quintessence models found that cluster-sized haloes are more concentrated and more abundant than in $\Lambda$CDM. This is particularly the case at high redshift, as a consequence of the earlier halo formation \citep{Klypin_2003,Dolag_2004}. This trend was subsequently shown to reverse for phantom $\wCM$CDM models that are characterized by a dark energy equation of state $\wCM<-1$, for which haloes exhibit lower concentrations than their $\Lambda$CDM counterparts \citep{Kuhlen_2005}.

The few hydrodynamical simulations exploring non-standard dark energy models also reported a dependence of cluster observables on the cosmological scenario. In particular,
\citet{De_Boni_2011,De_Boni_2012} found that the dark energy model leaves an imprint on the X-ray luminosity and cumulative mass functions as well on the star formation rate density, while the baryon and gas fractions remain comparatively insensitive to the cosmology. These studies further highlighted the dependence of halo concentrations on the amplitude of linear density fluctuations at early times, with higher amplitudes resulting in more concentrated haloes. However, the models studied where not $\wCM$CDM models and the baryonic modelling did not include AGN feedback, which is now known to be essential for reproducing realistic properties of galaxy groups and clusters \citep[see e.g.][]
{2012ARA&A..50..455F,2012AdAst2012E...6G,2021Univ....7..142E}. We also report the work of \cite{Aghanim2009} that investigated how mass-observables scaling relations are sensitive to a modification of the $\wCM$ parameter and found only a minor impact, concluding that using the $\Lambda$CDM scaling relation would be a reasonable approximation. However, their simulations were not sufficiently large to probe the galaxy cluster regime, achieved a relatively low resolution, and did not include any implementation of AGN feedback.

Despite the growing availability of DMO simulations of $\wCM$CDM and other non-standard dark energy models \citep[e.g.][]{Maksimova_2021,Rasera_2022,Moran_2022}, a systematic investigation of how 
a modification of the underlying DE model impacts the properties and the internal structure of galaxy clusters while accounting for realistic baryonic processes—particularly AGN feedback—remains lacking. To date, no dedicated suite of high-resolution hydrodynamical cluster simulations has systematically addressed this question.

It is the aim of this work to start to fill this gap by introducing the \textsc{adeline} simulation series, a suite of high-resolution zoom-in hydrodynamical simulations of a selected sample of galaxy clusters evolved in three different $\wCM$CDM dark energy models. 

Here, we describe the simulation suite and then present the results of a comparative analysis of the impact of DE on the distribution of the total, dark matter, gas, and stellar mass, the thermodynamic properties of the intracluster medium, and the efficiency and spatial distribution of AGN feedback. By considering these aspects together, we assess how changes in the dark energy model propagate from the gravitational assembly of clusters to their baryonic content and observable properties.

The paper is organised as follows. In Section~\ref{sec:cosmo}, we describe the DE models considered, while in Section~\ref{sec:simu_desc} we describe the characteristics of the hydrodynamical zoom-in simulations and the sub-grid physics implemented. In Section~\ref{sec:global_properties}, we discuss the global properties of the \textsc{adeline} clusters and present a comparative analysis of the effects of DE on the cluster profiles in Section~\ref{sec:de_cluster_profiles}. In Section~\ref{sec:obs_implications}, we discuss the observational implications and present our conclusions in Section~\ref{sec:conclusions}.

Unless stated otherwise, throughout this paper we use spherical-overdensity masses $M_{\Delta}$, defined as the mass enclosed within a sphere of radius $r_{\Delta}$ containing an overdensity $\Delta$ times the critical density at the redshift of the system.

\section{Dark energy models}\label{sec:cosmo}
We adopt as our reference cosmology a spatially-flat $\Lambda$CDM model with cosmological parameters set to the best-fit values of the \textit{Planck}-2018 analysis of the CMB anisotropy power spectra \citep{Planck_2020}. Specifically, we assume a cosmic baryon density $\Omega_{\rm b} = 0.04897$, total matter density $\Omega_{\rm m} = 0.3111$, Hubble parameter $H_0 = 67.66$ km s$^{-1}$ Mpc$^{-1}$, scalar spectral index $n_{\rm s} = 0.9665$, and normalization of the matter power spectrum $\sigma_8 = 0.8102$. We then consider two $\wCM$CDM dark energy models with constant equation of state $\wCM=-0.8$ and $\wCM=-1.2$  representative of \textit{quintessence}-like ($\wCM>-1$) and \textit{phantom}-like ($\wCM<-1$) dark energy, respectively.

To isolate the impact of the dark energy dynamics, we keep all other cosmological parameters fixed to their $\Lambda$CDM values. The resulting models should therefore be regarded as controlled cosmological experiments rather than as fully calibrated alternative cosmologies to $\Lambda$CDM. Indeed, we do not attempt to identify parameter combinations that best-fit CMB, large-scale structure, or other non-cluster data for each value of $\wCM$. Such a study would require a self-consistent re-calibration of the cosmological parameters for each DE model and that is beyond the scope of the present work. Our choice instead allows us to isolate the dependence of the galaxy cluster physics on the underlying dark energy dynamics, and to assess whether changing the DE model leaves a measurable imprint on the properties of galaxy clusters.

\begin{figure}
    \centering
    \includegraphics[width=1\linewidth]{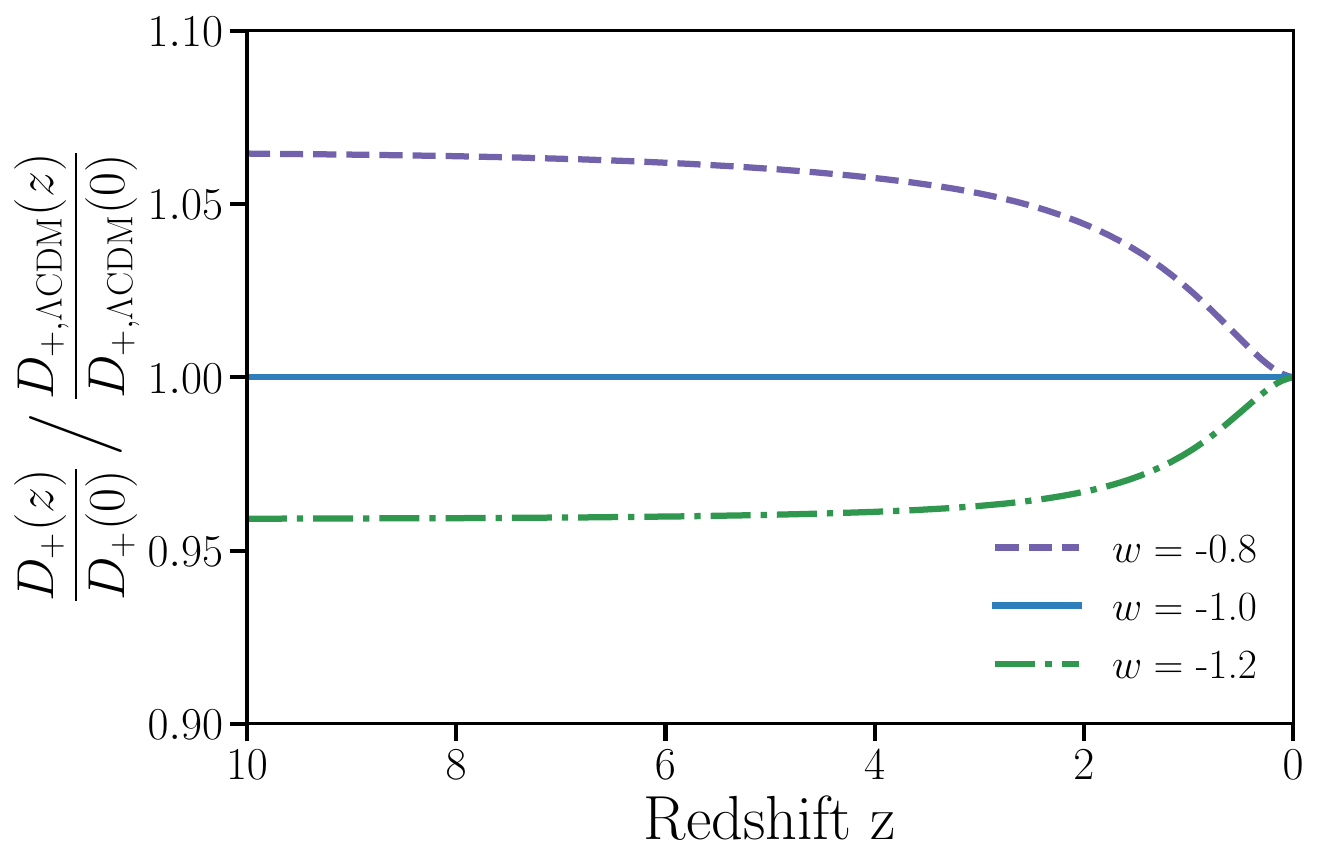}
    \caption{Ratio of the normalised linear growth factor at $z=0$ with respect to the $\Lambda$CDM case (solid blue line) for $\wCM=-0.8$ (dashed purple line) and $\wCM=-1.2$ (dashdotted green line). At high redshift, the differences translate into different amplitudes of the linear density fluctuations.}
    \label{fig:growth_factor}
\end{figure}

The main difference between these models arises from the evolution of the DE density, which follows $\rho_{\rm DE}\propto(1+z)^{3(1+\wCM)}$. Thus, it increases with redshift for the quintessence model, while it decreases for the phantom model. At a given redshift, this results in a higher Hubble rate for $\wCM=-0.8$ and a lower one for $\wCM=-1.2$ compared to $\Lambda$CDM. Thus, the enhanced expansion rate in the quintessence model suppresses the growth of matter density fluctuations, whereas the reduced expansion rate in the phantom model allows for more efficient growth. Because of this, we would expect that structures form later (earlier) in a quintessence (phantom) model than in $\Lambda$CDM. Indeed, the linear growth factors of the three models satisfy the following inequality $D_+(z;\wCM=-0.8)<D_+(z;\wCM=-1)<D_+(z;\wCM=-1.2)$ at $z>0$. This implies a lower (greater) amplitude of the matter density fluctuations for the quintessence (phantom) model relative to the $\Lambda$CDM case. However, since we impose the same present-day normalisation, $\sigma_8$, in all three models, this results in a greater (smaller) initial amplitude of the matter density fluctuations $A_s$ for the quintessence (phantom) model than the $\Lambda$CDM one. In such a case, cosmic structures form earlier in the quintessence scenario, and later in the phantom one, with differences with respect to the $\Lambda$CDM case being greater at higher redshifts. This behaviour is illustrated in Fig.~\ref{fig:growth_factor}, where we plot the linear growth factors, normalised to unity at the present time, relative to the $\Lambda$CDM case. This distinction is important for interpreting the impact of dark energy on the properties of the simulated galaxy clusters, as differences in their assembly histories ultimately reflect the different growth histories of the underlying cosmologies. Because quintessence haloes form earlier, we expect them to be in average more massive and more concentrated at a given $z$ than their $\Lambda$CDM counterparts, while the opposite goes for phantom haloes. Had we instead normalised the models to the same primordial fluctuation amplitude $A_{\rm s}$, their present-day $\sigma_8$ values would differ, and the resulting ordering of structure formation, mass and concentration among models would be reversed.

\section{ADELINE simulations}\label{sec:simu_desc}

The \textsc{adeline} suite consists of $9$ massive galaxy clusters, each of them simulated in the three cosmological models described in Section \ref{sec:cosmo}, for a total of 27 zoom-in simulations. The complete \textsc{adeline} dataset is made of $151$ simulations snapshots and halo catalogues per run covering $z=3$ to $z=0$ and will be released publicly. 

In this section, we describe the numerical setup of the \textsc{adeline} simulations, including the selection of clusters from large-volume DMO simulations, the generation of zoom-in initial conditions, the numerical implementation and the sub-grid physics adopted to model unresolved baryonic processes. 

\subsection{Numerical simulation code}
The \textsc{adeline} suite is realized with the parallel Adaptive Mesh Refinement (AMR) code \texttt{RAMSES} \citep{Teyssier_2002} with a multi-grid Poisson solver \citep{2011JCoPh.230.4756G} for the coarse levels while the conjugate gradient method is used on fine levels. The code evolves dark matter, stellar and black hole sink particles with the standard N-body technique with cloud-in-cell interpolation for gravity, while baryons are evolved by solving the Euler equations using the Godunov method with an approximate HLLC Riemann solver based on the MUSCL-Hancock scheme.

The zoom-in regions are selected from three $1h^{-1}\mathrm{Gpc}^3$ full-volume DMO simulations and re-simulated using the Horizon-AGN implementation \citep{Dubois_2014} that includes the sub-grid physics described in Section~\ref{sec:baryon_feedback}. \texttt{RAMSES} employs a quasi-Lagrangian refinement criterion where a cell is divided in 8 higher resolution children when $N_{\rm DM}+ (M_{\rm gas}+M_{*})/m_{\rm sph} > 8$ is verified where $N_{\rm DM}$ is the number of lowest resolution DM particle in the cell, $M_{\rm gas}$ and $M_{*}$ are respectively the gas and st mass in the cell, and $m_{\rm sph}$ the equivalent SPH mass at the coarse resolution of the zoom set to $m_{\rm sph} = \Omega_b/\Omega_m \times 0.5^{3i}$ with $i$ the coarsest level of the grid in the zoom region.

In the \textsc{adeline} suite, the coarse level in the zoom region is set to $13$ while the AMR hierarchy is authorised to reach level $20$ at $z=0$, corresponding to a minimum physical cell size of $0.95\, h^{-1}\,\mathrm{kpc}$, which is maintained at all redshifts. The effective resolution in the zoom region is set to $8192^3$, corresponding to a dark matter particle mass of $1.32\times10^8 h^{-1}\,M_{\odot}$.

\subsection{Target halo selection \& initial conditions}\label{target_halo}
We run one DMO mother simulation of $1\,h^{-1}\,\mathrm{Gpc}^{3}$ volume with $N_p=1024^3$ N-body particles  (corresponding to a particle mass resolution of $m_p=10^{11}\,M_{\odot}\,h^{-1}$) for each cosmological model described in Section~\ref{sec:cosmo}. Haloes are identified in the mother simulations using the code \texttt{rockstar} \citep{Behroozi_2013}. 
Since the impact of dark energy on the cosmic expansion becomes increasingly important at late times, its effects are expected to be particularly relevant for the most massive haloes, which form preferentially at relatively late epochs \citep[see e.g.][]{Lukic_2007,Courtin_2011}. We therefore first select haloes with $M_{200}>10^{15}\,\,M_{\odot}$, yielding an initial sample of 151 systems in the $\Lambda$CDM reference cosmology. We then select relaxed haloes at $z=0$ based on the time elapsed since their last major merger (LMM).\footnote{Here, we adopt the definition of major merger as the merger event with mass ratio of 3:1. This criterion is commonly adopted in studies of halo merger histories and is motivated by the substantial dynamical impact expected from mergers between haloes of comparable mass \citep[see e.g.][]{2011MNRAS.413.1373W,Wang2020}. Although the precise mass-ratio threshold separating major and minor mergers is not unique, \(3{:}1\) provides a conventional definition that identifies the merger events most capable of significantly perturbing the internal structure of the descendant halo.} Rather than using empirical indicators of the dynamical state, such as the centroid shift, the deviation from virial equilibrium, or the substructure mass fraction, we characterise the relaxation state through the number of dynamical times elapsed since the LMM. This is defined as \citep[see e.g.][]{2016MNRAS.458.2848J,Wang2020,2022MNRAS.513.4951R}:
\begin{equation}
T(z|z_{\mathrm{LMM}}) ²=
\dfrac{\sqrt{2}}{\pi}
\int_{z_{\mathrm{LMM}}}^{z}
\dfrac{\sqrt{\Delta_{\mathrm{vir}}(z')}}{1+z'}{\rm d}z',
\end{equation}
where $z$ is the redshift at which the halo properties are evaluated, $z_{\mathrm{LMM}}>z$ is the redshift of the LMM, and $\Delta_{\mathrm{vir}}(z)$ is the spherical virial overdensity, computed using the analytical expression of \citet{1998ApJ...495...80B}. \citet{2022MNRAS.513.4951R} showed that the impact of a major merger on the halo mass distribution persists for no more than approximately two dynamical times, independently of the redshift of the merger. Haloes that have evolved for more than two dynamical times since their LMM can therefore be considered to be in a quiescent state. We thus select, from our initial massive-halo sample, systems whose LMM occurred at $z>1$, ensuring that they have evolved for a sufficiently long time to relax by $z=0$. To complement this sample, we also select two systems that, despite having experienced a major merger at $z\approx0$, remained in a relatively quiescent state for most of the period $0<z<1$. This results in a final sample of $9$ haloes for each dark energy model. In Table~\ref{tab:mass_selected_halos}, we quote spherical overdensity masses $M_{200}$, $M_{500}$ and $M_{2500}$ of the systems of the \textsc{adeline} suite at $z=0$, as well as the half-mass redshift $z_{1/2}$ for the $\Lambda$CDM case.

It is important to note that, since the simulations share the same realisation of the initial conditions, structures form approximately at the same spatial locations within the simulations, with small position differences only arising from the different accretion histories. Consequently, a halo selected in one cosmology can be unambiguously identified with its counterpart in the other cosmological models, although the two systems may be at different stages of their growth and assembly \citep[see e.g.][]{Courtin_2011}.

\begin{figure}
\centering
    \includegraphics[width=1\linewidth]{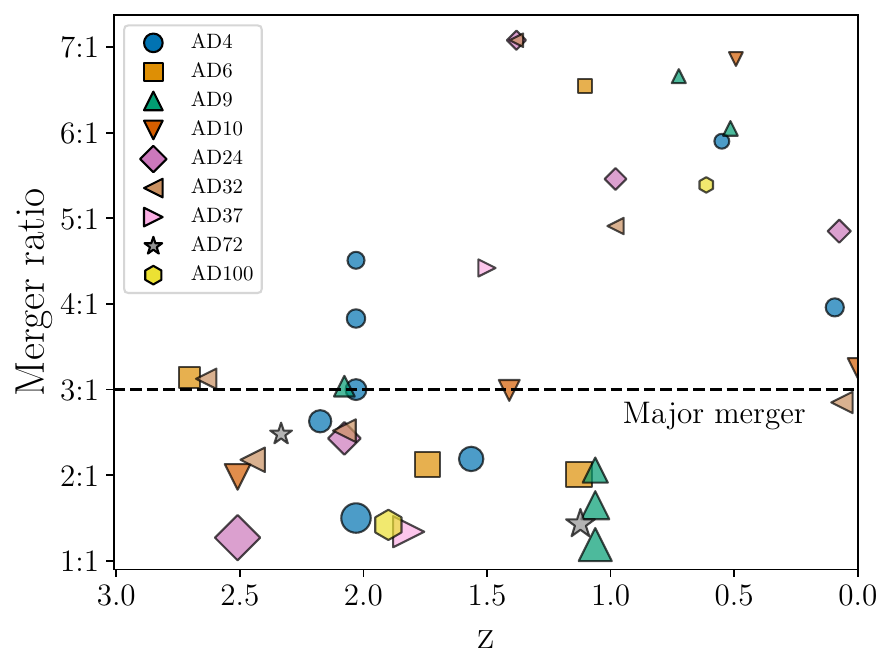}
    \caption{Mass ratios of merger events experienced by the $9$ selected systems over the redshift range $0\le z\le 3$ in the $\Lambda$CDM simulation. Each colour identifies one of the selected haloes, while the size of the symbols is proportional to the mass ratio.\label{fig:merger_ratio}}
\end{figure}

\begin{table}[t]
\centering
\begin{tabular}{lcccc}
\hline
Cluster & $M_{200}$ & $M_{500}$ & $M_{2500}$ & $z_{1/2}$ \\
\hline
AD4   & 2.71 & 1.66  &0.63       &0.64       \\
AD6   & 2.86 & 1.88  &0.84       &0.94       \\
AD9   & 3.00 & 2.20  &0.97       &0.75       \\
AD10  & 3.40  & 2.31  &0.89       &0.40       \\
AD24  & 2.22 & 1.55  &0.58       &0.49       \\
AD32  & 2.03 & 1.36  &0.46       &0.45       \\
AD37  & 1.90 & 1.43  &0.84       &1.38       \\
AD72  & 1.57 & 1.15  &0.57       &1.22       \\
AD100 & 1.34 & 0.90  &0.40       &0.90       \\
\hline
 
\end{tabular}
\caption{Spherical overdensity masses $M_{200}$, $M_{500}$ and $M_{2500}$ (in units of $10^{15}\,M_{\odot}$) at $z=0$ and the half mass redshift $z_{1/2}$ for the selected haloes of the  $\Lambda$CDM cosmology.}\label{tab:mass_selected_halos}
\end{table}

In Fig.~\ref{fig:merger_ratio}, we plot the mass ratio of the merger events of the $9$ selected haloes occurring in the redshift interval $0\le z\le 3$ for the $\Lambda$CDM case. Aside the case of AD10 and AD32 that have been selected despite having a major merger at $z\approx 0$, all other clusters have no major merger in the redshift range $0<z<1$. 

We generate $\wCM$CDM multi-resolution initial conditions with baryons in spheres of $8$ Mpc $h^{-1}$ radius centred on the position of the selected systems at $z\!=\!0$ using the code \texttt{MUSIC} \citep{2011MNRAS.415.2101H}. All simulations are initialised at $z\!=\!49$ using second-order Lagrangian perturbation theory of the dark matter particles and first-order linear Lagrangian approximation for the baryons. 

\subsection{Baryonic feedback models}\label{sec:baryon_feedback}
\subsubsection{AGN feedback}

AGN feedback is essential for reproducing realistic galaxy populations in simulations, as it prevents excessive gas cooling and star formation in cluster cores and can efficiently expel gas from developing proto-clusters \citep[see e.g.][for a review]{2012ARA&A..50..455F,2012AdAst2012E...6G}. In the following, we briefly describe the implementation of AGN feedback adopted in the version of the \texttt{RAMSES} code used in this work. We refer the reader to \citet{Dubois_2012} for a more detailed discussion.

Black holes (BHs) are modelled as sink particles seeded in cells on the finest AMR level where the gas and stellar densities exceed the star-formation threshold, $n_0=0.1\,\mathrm{H.cm^{-3}}$. The initial BH seed mass is $10^5\,M_{\odot}$. To prevent the formation of multiple BH particles within the same galaxy, new BHs are not allowed to form within a comoving distance of $50\,\mathrm{kpc}$ of an existing BH particle. The accretion rate onto a BH is computed using the Bondi--Hoyle--Lyttleton prescription:
\begin{equation}
\dot{M}_{\rm BH} =
\frac{4\pi\alpha \,G^2 M_{\rm BH}^2\,\bar{\rho}}
{(\bar{c}_s^2+\bar{u}^2)^{3/2}},
\end{equation}
where $M_{\rm BH}$ is the BH mass, $\bar{\rho}$ is the mean gas density, $\bar{c}_s$ is the mean sound speed, and $\bar{u}$ is the mean relative velocity of the gas with respect to the BH. The dimensionless factor $\alpha$ accounts for the unresolved structure of the gas surrounding the BH and boosts the Bondi accretion rate following \citet{Booth_Shaye_2009}. Specifically, $\alpha=(\rho/\rho_0)^2$ for $\rho>\rho_0$, while $\alpha=1$ otherwise, where $\rho_0$ is the star-formation threshold mass density. Finally, the BH accretion rate is capped at the Eddington rate.

AGN feedback is implemented through two distinct modes, intended to reproduce the \textit{quasar} and \textit{radio} regimes associated with high and low BH accretion rates, respectively. 

The quasar mode operates when $\chi\equiv\dot{M}_{\rm BH}/\dot{M}_{\rm Edd}>0.01$ and injects thermal energy isotropically into a spherical region of radius $\Delta x$, corresponding to the size of the finest AMR cell. The energy injection rate is
\begin{equation}
\dot{E}_{\rm AGN}=\epsilon_f\epsilon_r\dot{M}_{\rm BH}c^2,
\end{equation}
where $\epsilon_r=0.1$ is the radiative efficiency and $\epsilon_f=0.15$ is the coupling efficiency \citep{Dubois_2012}. To prevent the injected energy from being immediately radiated away, this is accumulated in the BH sink particle and released only once it exceeds a prescribed threshold \citep{Booth_Shaye_2009}. Specifically, an AGN burst is triggered when
\begin{equation}
E_{\rm AGN}>\frac{3}{2}m_{\rm gas}k_{\rm B}\Delta T,
\end{equation}
where $m_{\rm gas}$ is the gas mass enclosed within the sink radius and $\Delta T$ is the minimum temperature increase associated with an injection event. The value of $\Delta T$ controls the frequency and strength of individual bursts: lower values produce more frequent and weaker events, whereas higher values result in less frequent but more energetic bursts. The total energy released is unchanged, and only its temporal distribution is affected. We adopt $\Delta T=10^7\,\mathrm{K}$ throughout this work and do not vary this parameter, allowing us to isolate the impact of the dark energy model at fixed sub-grid physics. We note that variations of $\Delta T$ have been found to significantly affect ICM properties in simulations using SPH codes \citep{LeBrun_2014}, whereas this dependence was not recovered in subsequent studies employing \texttt{RAMSES} \citep{Hahn_2017,Pellissier2023}.

The radio mode is activated at low accretion rates $\chi<0.01$, and is implemented through bipolar outflows aligned with the BH spin. Momentum is injected into a cylindrical region of radius $\Delta x = 0.95 h^{-1} \rm kpc$ and height $2\Delta x$, with an outflow velocity of $10^4\,\mathrm{km\,s^{-1}}$. The energy injection rate is computed using the same prescription as in the quasar mode, but with a higher coupling efficiency, $\epsilon_f=1$. As in the quasar mode, the energy is accumulated before injection to limit radiative losses in the deposition region \citep{Booth_Shaye_2009}. In the radio mode, an injection event is triggered when the BH mass has increased by a factor $1+\Delta M_d$ since the previous event. We adopt $\Delta M_d=1$, such that a new jet is launched once the BH mass has doubled. This relatively large value is chosen to produce sufficiently energetic outbursts to redistribute gas in the central regions of massive clusters and counteract the cooling flows expected in cool-core systems. 

\subsubsection{Cooling, star formation, stellar feedback \& chemical evolution}

The \textsc{horizon-agn} numerical setup adopted for the \textsc{adeline} simulations includes collisional cooling from hydrogen, helium, and metals, using the cooling rates of \citet{Sutherland1993}. Unlike the original \textsc{horizon-agn} simulations, in which individual metal species are evolved separately, the \textsc{adeline} simulations only track the total metallicity of the gas.

Gas heating is modelled through a spatially uniform UV background, following the prescription of \citet{Haardt1996}, which is switched on at $z=10$. Star formation is allowed in gas cells with densities above the threshold $n_0=0.1\mathrm{H}.\,\mathrm{cm}^{-3}$. Star particles are then spawned through a random Poisson sampling \citep{Rasera2006} of the Schmidt law,
\begin{equation}
\dot{\rho}_{\star} = \epsilon_{\star}\frac{\rho_{\rm gas}}{t_{\rm ff}},
\end{equation}
where
\begin{equation}
t_{\rm ff} = \left(\frac{3\pi}{32G\rho}\right)^{1/2}
\end{equation}
is the local free-fall time and $\epsilon_{\star}=0.02$ is the star formation efficiency per free-fall time \citep{Kennicutt1998,Krumholz2007}.

In cold and dense gas cells, which represent the unresolved interstellar medium (ISM) of galaxies, cooling is regulated by imposing a minimum polytropic temperature floor,
\begin{equation}
   T_{\rm floor}=T_0\left(\frac{n_H}{n_0}\right)^{\gamma-1}, 
\end{equation}
where $\gamma=5/3$ is the adiabatic index and $T_0=10^4\,\mathrm{K}$ is the characteristic temperature. Supernova feedback is implemented following \citet{DuboisTeyssier2008}. After a delay of 4 Myr following the star-particle formation, a supernova event injects $\eta M_{\star} 10^{51}\,\mathrm{erg}$ of energy into the surrounding gas cells, with $\eta=0.1$, the energy efficiency of the supernova feedback and $M_\star$, the mass of the star particle. The supernova events also release a fraction $y=0.1$ of the metals of the star particle into the surrounding medium.

\subsection{Cluster finder algorithm}
To identify the \textsc{adeline} galaxy clusters in the \texttt{RAMSES} outputs, we developed a dedicated halo-finding and post-processing tool, \texttt{LASSO}. A detailed description of this halo finder and its validation will be presented in a forthcoming paper (Tornatore, in preparation). Its development is motivated by a limitation of existing publicly available halo finders, which generally do not account for the leaf cells of the AMR hierarchy when determining the galaxy cluster radii and masses using the spherical-overdensity method. We note that the \texttt{VELOCIraptor} halo finder \citep{Elahi2019} is in principle compatible both with \texttt{RAMSES} format and AMR data but turns out to be extremely slow in processing our simulations, making it impossible to use in practice for our purposes. Not taking into account the gas causes an underestimation of the cluster radius and mass of the order of a few per-cent which biases the cosmological analysis if the data of the simulations are used at some point for cosmological inference. \texttt{LASSO} is specifically designed to overcome this limitation and to provide a consistent treatment of dark matter particles, star particles, and gas cells, while allowing full control over the subsequent halo analysis.

Inspired by the \texttt{rockstar} halo finder \citep{Behroozi_2013}, \texttt{LASSO} first identifies a hierarchy of multi-level FoF groups using a recursive phase-space Friend-of-Friend (FoF) algorithm applied to the dark matter particles only. We use a re-implementation of the $\texttt{hfof}$ algorithm \citep{2018A&C....25..159C}, where the FoF algorithm relies on spatial hashing rather than tree-based methods, which can become inefficient in highly dense environments. Halo centres are subsequently determined using the shrinking-sphere method \citep{2003MNRAS.338...14P} and DM and star particles as well as AMR leaf cells are assigned to the cluster if they lie in the radius where the density of the cluster equals $200\rho_{c}(z)$, with $\rho_{c}(z)$ the critical density of the universe at the redshift of the snapshot. \texttt{LASSO} also computes several cluster properties at different user-defined spherical over-densities such as the mass of the DM, gas and star components as well as the volume-weighted and mass-weighted pressure, temperature, entropy and metallicity. 

\begin{figure*}
    \centering
    \includegraphics[width=0.95\linewidth]{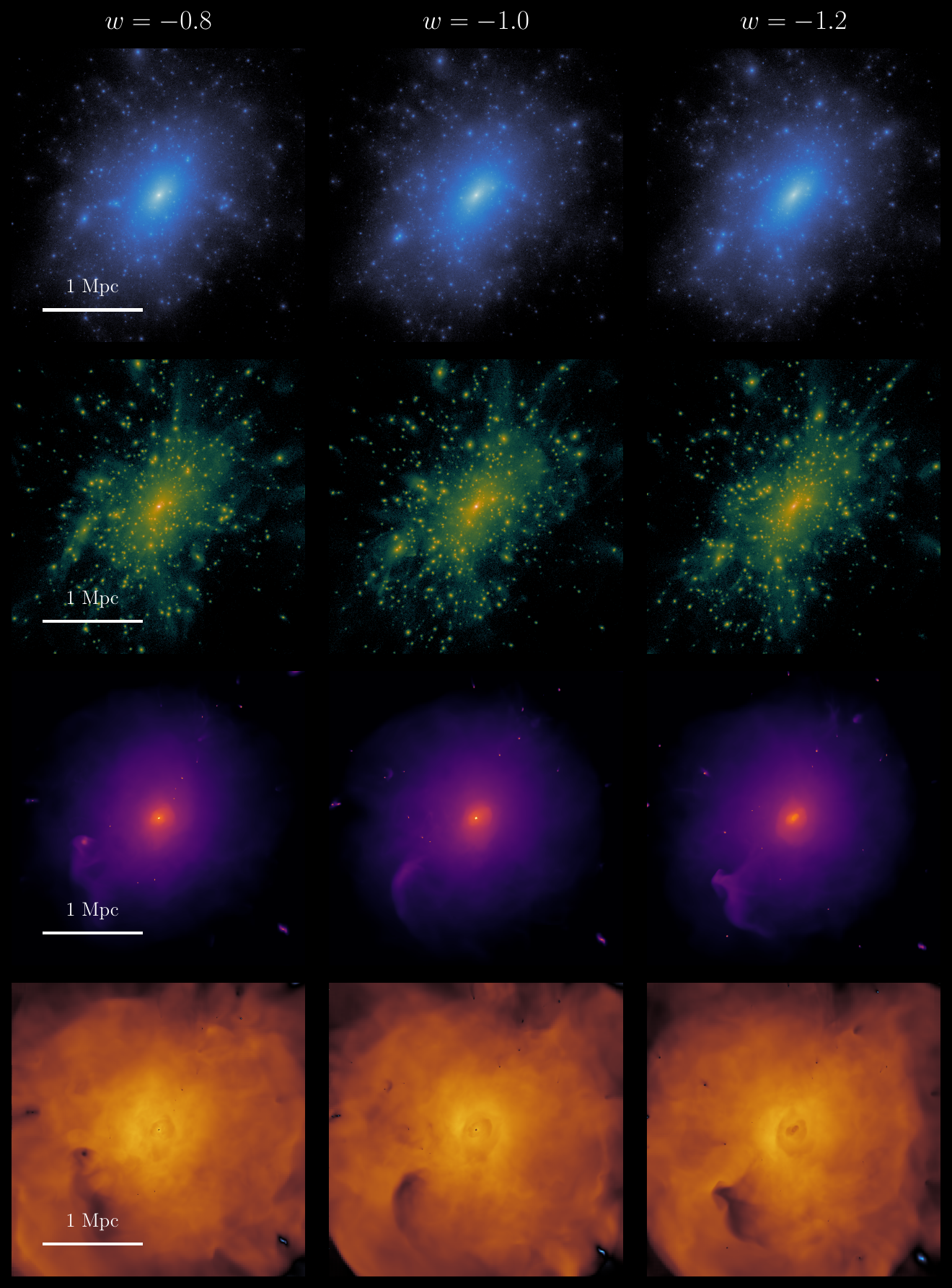}
    \caption{Projected DM density (first row), stellar density (second row), gas density (third row) and density-weighted temperature (fourth row) of the AD6 galaxy cluster for the quintessence (left column), $\Lambda$CDM (central column) and phantom (right column) models at $z=0$. }
    \label{fig:illustraion_plot_adeline1}
\end{figure*}

\begin{figure*}
    \centering
    \includegraphics[width=0.9\linewidth]{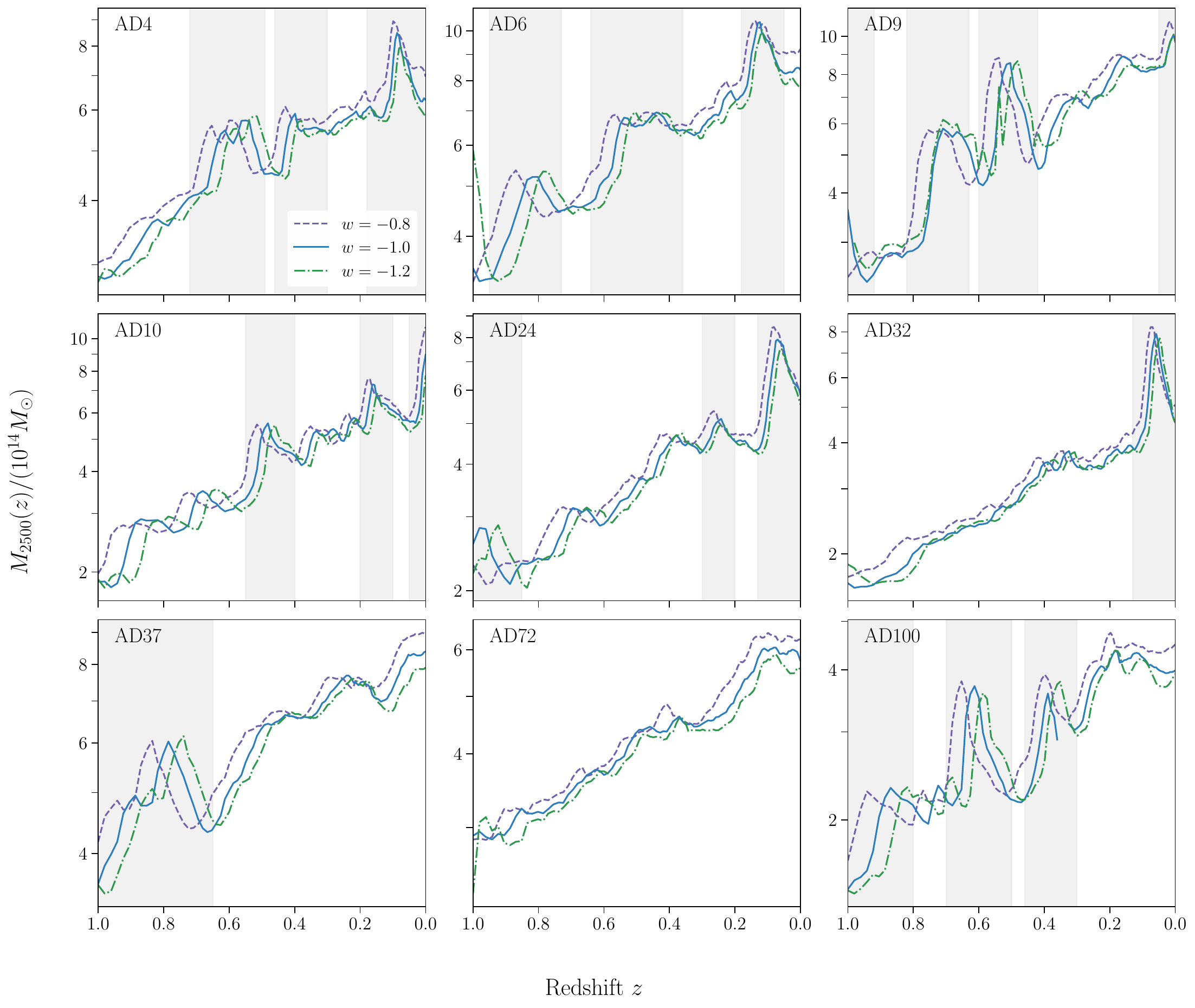}
    \caption{Redshift evolution of the mass $M_{2500}(z)$ of the $9$ zoom-in simulated clusters in the quintessence-like model (dashed purple line), the reference $\Lambda$CDM model (solid blue line) and the phantom model (dashdotted green line) in the redshift interval $0\le z\le 1$. In each panel the different shaded areas highlight the epochs during which the cluster undergoes a minor merger.}
    \label{fig:mass_assembly}
\end{figure*}

For each redshift snapshot, \texttt{LASSO} produces a halo catalogue containing the main properties of all identified haloes, together with \texttt{HDF5} files storing the dark matter and stellar particle properties as well as the hydrodynamic variables of the AMR leaf cells contained within each halo.

\section{DE models and cluster global properties}\label{sec:global_properties}

In this section, we discuss the impact of modifying $\wCM$, the state parameter of dark energy on the averaged global properties of the \textsc{adeline} sample.
As an illustration, we show in Fig~\ref{fig:illustraion_plot_adeline1}, diverse projected quantities of the AD6 system at $z\!=\!0$ in the three cosmological models explored. The systems are almost identical among cosmologies, which is expected as they arise from phase-matched initial conditions. However, minor visual differences can be observed, especially in the positions of sub-haloes and the morphology of shock waves propagating in the ICM. As we discuss in the following sections, a quantitative analysis of the global properties and internal distribution of mass reveal significant differences among cosmologies, which are direct signatures of the DE models.

\subsection{Mass assembly history}
\label{sec:mass_assembly_history}
In order to trace the mass assembly history of the simulated clusters, we compute the redshift evolution of $M_{2500}(z)$ over the redshift range $0\le z\le 1$ for each of the nine systems in the three dark energy cosmologies, thus providing insight into the evolution of the cluster cores during the epoch over which dark energy becomes dynamically important. We plot these in Fig.~\ref{fig:mass_assembly}, where the shaded regions mark periods associated with minor merger events.

First, we can see that relative to $\Lambda$CDM case, the clusters assemble their mass earlier in the quintessence model and later in the phantom model. This difference is reflected in the timing of the minor merger events, which occur systematically earlier for $\wCM=-0.8$ and later for $\wCM=-1.2$. This behaviour results from the different growth histories of the three cosmologies. In fact, as the models are normalised to the same present-day amplitude of matter fluctuations, the quintessence model has a larger initial fluctuation amplitude than $\Lambda$CDM, whereas the phantom model has a smaller one. Consequently, the growth histories are shifted in time relative to the reference $\Lambda$CDM cosmology, leading to an earlier or later evolutionary stage for a given cluster in the quintessence or phantom model, respectively.

This temporal shift affects the instantaneous ordering of the cluster masses between the different cosmologies. During periods of accretion, quintessence halos naturally exhibit a higher mass as they are ahead compared to $\Lambda$CDM and phantom clusters. On the other hand, when the enclosed mass temporarily diminishes (for example right after a merger event), the mass of a cluster in the phantom model can temporarily exceed that of its $\Lambda$CDM counterpart, while the opposite can occur in the quintessence model (see for example the minor merger in AD$37$ that occurs at $z\approx0.8$). The ordering with respect to $\Lambda$CDM can therefore be temporarily reversed as a consequence of the different merger timings rather than of a reversal in the underlying growth histories. Once the clusters return to an accretion phase, the expected ordering between the three dark-energy models is recovered.

\begin{figure}
    \centering
    \includegraphics[width=1.0\linewidth]{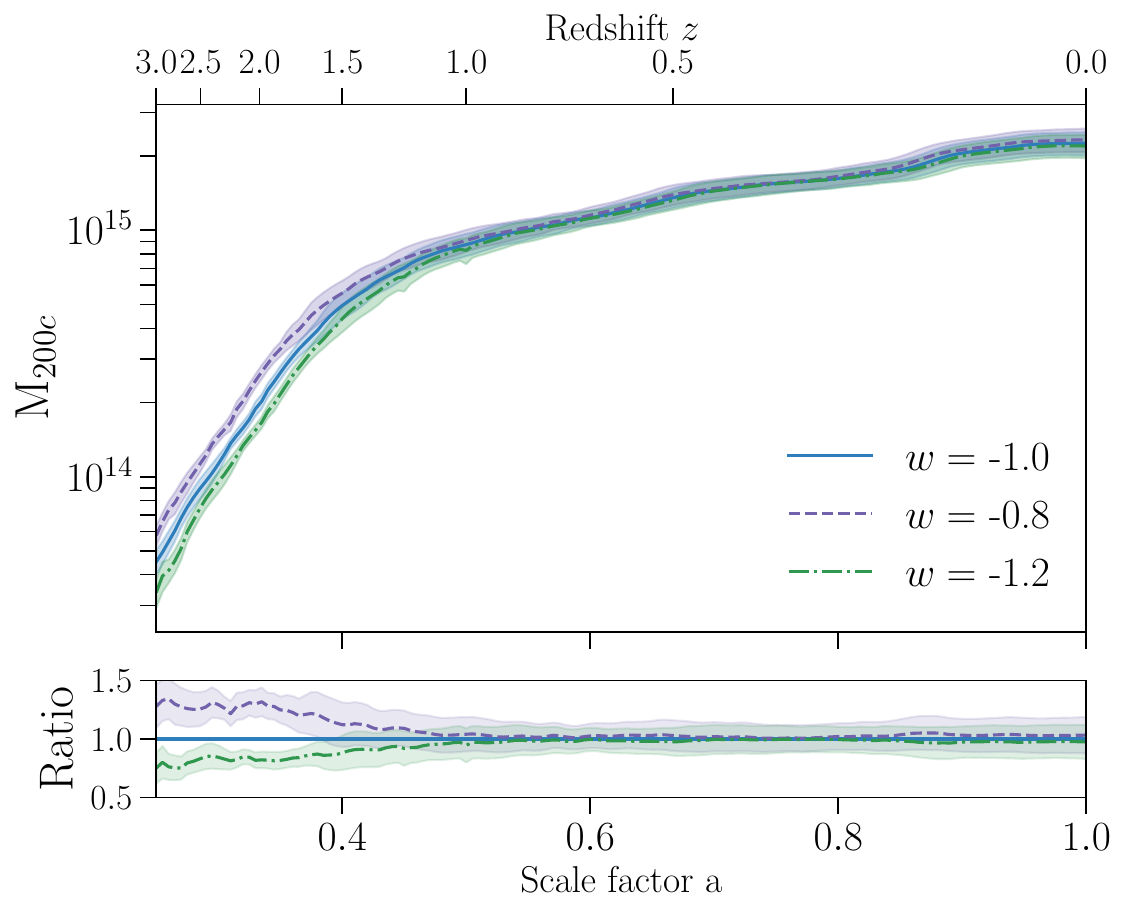}
    \caption{Redshift evolution of the average total mass $M_{200}$ of the \textsc{adeline} clusters for the $\Lambda$CDM (solid blue line), quintessence (dashed purple line) and phantom (dashdotted green line) models. The shaded area corresponds to the $1\sigma$ scatter around the mean.}
    \label{fig:m200_z}
\end{figure}

The individual differences in the mass-assembly histories of the simulated clusters are smoothed out when averaging over the full cluster sample. This can be seen in Fig.~\ref{fig:m200_z}, where we display the mean and scatter of $M_{200}$ over the redshift range $0\le z\le 3$. Again, we find that the average cluster mass at a given redshift is systematically higher in the quintessence model and lower in the phantom model than in the $\Lambda$CDM case. This ordering is coherent with the evolution of the ratio of the linear growth factors of the different dark-energy models shown in Fig.~\ref{fig:growth_factor}. The largest differences are found at high redshift, reaching approximately $+25\%$ and $-25\%$ for the quintessence and phantom models respectively, while they progressively decrease towards lower redshifts and converge towards the $\Lambda$CDM case, in agreement with the evolution of the linear growth-factor ratios. Nevertheless, small differences persist at $z=0$, with the average mass being approximately $3\%$ higher in the quintessence model and $2.5\%$ lower in the phantom model. Since the three models share the same cosmological parameters, these residual differences reflect the impact of the different dark-energy histories on the non-linear evolution of cluster mass assembly. As already mentioned, in the quintessence model the larger amplitude of the initial density fluctuations causes the clusters to assemble a larger fraction of their mass earlier than in $\Lambda$CDM. The opposite occurs in the phantom model, where the mass assembly is delayed. At later times, however, as dark energy becomes increasingly dominant, structure growth is more strongly suppressed in the quintessence model than in the phantom model. As a result, the initially slower-growing phantom clusters progressively catch up with their quintessence counterparts, leading to the convergence of their mass-assembly histories towards the present epoch. However, the persistence of small differences in the averaged cluster masses at $z\!=\!0$ is of particular interest, since it indicates that the non-linear processes that leads to the assembly of the clusters maintain the imprint of the underlying dark energy modelling despite the fact that the growth predicted by the linear theory predictions is identical. 

We find that the average gas mass $M_{{\rm gas},200}$ and stellar mass $M_{\star,200}$ to have a redshift evolution at early times that is similar to that of the total mass $M_{200}$, exhibiting similar differences between the dark-energy models. At late times, however, the stellar and gas components exhibit different behaviour. Specifically, while the gas mass differences are of the order of few per-cents, just as for the total mass (see Fig.~\ref{fig:m200gas_z}), the differences between the dark energy models appear to be accentuated in the stellar component. Indeed, at $z=0$, the stellar mass is approximately $6\%$ higher in the quintessence model and $5\%$ lower in the phantom model relative to $\Lambda$CDM (see Fig.~\ref{fig:m200star_z}). These differences are roughly twice as large as those found for the total mass $M_{200}$ and for the gas mass $M_{{\rm gas},200}$, indicating that the stellar component responds more strongly to the different dark energy histories. This enhanced sensitivity is related to differences in the evolution of AGN activity across the three cosmologies, and therefore highlights a degeneracy between cosmological effects and the adopted sub-grid physics, discussed in the next section.

\begin{figure}[t]
    \centering
    \includegraphics[width=1.0\linewidth]{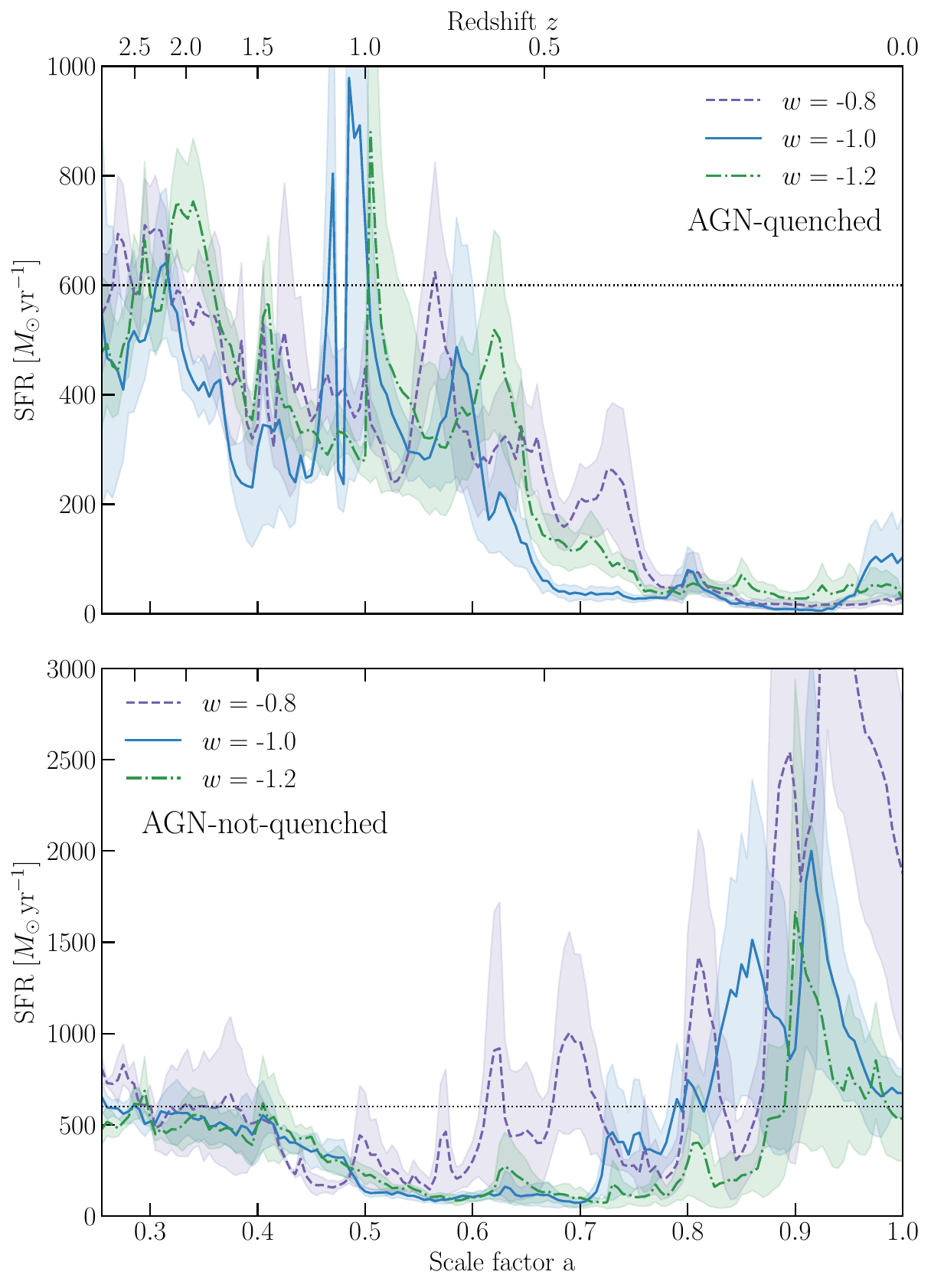}
    \caption{Redshift evolution of the average star formation rate (SFR) of the \textsc{adeline} clusters for the quintessence (dashed purple line), $\Lambda$CDM (solid blue line) and phantom (dashdotted green line) models. The top and bottom panels show the averages for the AGN-quenched and AGN-not-quenched sub-samples, respectively. The horizontal dotted line marks an SFR of $600\,\mathrm{M}_{\odot}\mathrm{yr}^{-1}$ and is shown for reference.}.
    \label{fig:AGN_failed_AGN_not_failed}
\end{figure}

\subsection{AGN feedback and DE models}
\label{sec:agn_and_de_models}

After a careful analysis of the \textsc{adeline} suite, we highlight an interesting coupling between AGN feedback and dark energy modelling, affecting primarily the DM and stellar populations. In this subsection, we discuss in detail such phenomenon. 

We investigate the impact of AGN feedback, and its dependence on the underlying dark energy model, on the star formation histories of the simulated clusters. To this purpose, we investigate the SFR evolution across redshift from $z=3$ to $z=0$. We remark that the \textsc{adeline} sample can be divided into two categories according to the value of the star formation rate (SFR) over the low redshift range $0\lesssim z\lesssim 0.7$. In Fig.~\ref{fig:AGN_failed_AGN_not_failed}, we plot the evolution of the average SFR within $r_{200}$ in the redshift range $0\!\!<z\!\!<3$ for these two categories of clusters. The first subsample comprises systems that exhibit a pronounced increase in star formation activity at low $z$, with SFR values well above $200\,\mathrm{M}_{\odot}\,\mathrm{yr}^{-1}$, while the second category consists of clusters with significantly lower star formation activity at low $z$, typically with SFR values below $200\,\mathrm{M}_{\odot}\,\mathrm{yr}^{-1}$. 

We attribute the late time explosion of the SFR in the first category to a weak regulation of gas cooling by AGNs that translate into a boost of star formation. We refer to these systems, where AGNs do not quench efficiently star formation at low redshift as \textit{AGN-not-quenched}. On the opposite, the second category is referred as \textit{AGN-quenched}. The origin of the enhanced star formation in the AGN-not-quenched systems is related to the adopted value of $\Delta M_d=1.0$, which triggers a radio-mode AGN feedback burst whenever the sink-particle mass doubles relative to its value at the previous ejection event. At low redshift, however, black-hole accretion slows down, and sink particles no longer grow rapidly enough to trigger feedback bursts at a sufficient frequency to prevent excessive cooling in the cluster cores and excessive star formation.

As shown in the bottom panel of Fig.~\ref{fig:AGN_failed_AGN_not_failed}, both the onset and the amplitude of the enhanced star formation activity in the AGN-not-quenched systems depend on the underlying DE model. In the quintessence case, the increase in SFR begins at approximately $z\!\approx\!0.6$, whereas its onset is progressively delayed in the $\Lambda$CDM and phantom models, occurring at $z\!\approx\!0.4$ and $z\!\approx\!0.2$, respectively. Additionally the mean SFR is in overall higher for quintessence clusters than for $\Lambda$CDM ones, while the opposite is seen for phantom clusters. 

The classification of each system is summarised in Table~\ref{tab:AGN-not-quenched_and not-failed}. Although the classification is independent of the cosmological model for most clusters, a few systems are classified differently depending on the DE model. This is the case for AD4, AD6, and AD32, which are AGN-not-quenched in the quintessence and $\Lambda$CDM cosmologies but AGN-quenched in the phantom one.

\begin{table}[]
    \centering
    \begin{tabular}{cccc}
    \hline
             &  $\wCM=-0.8$ & $\wCM=-1.0 $ &  $\wCM=-1.2$\\
         \hline
    AD4 & AGN-nq & AGN-nq & AGN-q \\
    AD6 & AGN-nq & AGN-nq & AGN-q \\
    AD9 & AGN-q & AGN-q & AGN-q \\
    AD10 & AGN-q & AGN-q & AGN-q \\
    AD24 & AGN-q & AGN-q & AGN-q  \\
    AD32 & AGN-nq & AGN-nq & AGN-q  \\
    AD37 & AGN-nq & AGN-nq & AGN-nq \\
    AD72 & AGN-nq & AGN-nq & AGN-nq \\
    AD100 & AGN-q & AGN-q & AGN-q \\
    
    \hline
    \end{tabular}
    \caption{Classification of the \textsc{adeline} clusters based on the ability of AGN feedback to suppress SFR at low redshift. AGN-q stands for AGN-quenched and AGN-nq for AGN-not-quenched.}
    \label{tab:AGN-not-quenched_and not-failed}
\end{table}

To verify whether the late-time poor regulation of the SFR by AGNs is indeed due to an excessively large value of the $\Delta M_{\rm d}$ parameter, we re-simulate cluster AD6 in the $\Lambda$CDM cosmology, adopting $\Delta M_{\rm d}=0.01$. With this configuration, a jet ejection is triggered whenever the sink particle has accreted an additional $1\%$ of its mass since the previous feedback event. Consequently, AGN momentum injection events are less energetic but occur more frequently, allowing the AGN to regulate gas cooling more efficiently. We plot in Fig.~\ref{fig:SFR_agn_weak_strong} the evolution of SFR over redshift for the cases $\Delta M_d = 1.0$ and $\Delta M_d = 0.01$ respectively. We first note that, at high redshift, the cluster simulated with $\Delta M_{\rm d}=0.01$ exhibits a slightly higher star formation rate. At these early epochs, the high cosmic density drives black hole accretion rates to a substantial fraction of the Eddington limit, resulting in rapid black hole growth. Consequently, the quasar mode (thermal feedback) dominates the AGN activity. However, whenever the radio mode is triggered, the time interval between successive feedback events is very short, preventing the gas from significantly overcooling and forming excessive numbers of stars. As a result, the $\Delta M_{\rm d}=1.0$ model does not suffer from a failure of AGN self-regulation at these epochs. In fact, its sink particles inject more energy into the ICM than in the $\Delta M_{\rm d}\!\!=\!\!0.01$ model, which therefore exhibits a slightly higher SFR.
At low redshift, however, AGN self-regulation breaks down in the $\Delta M_{\rm d}\!=\!1.0$ cluster, with the SFR rising to values exceeding a few thousand $M_\odot\,{\rm yr}^{-1}$ during period of unregulated accumulation of gas on the cluster core. By contrast, the $\Delta M_{\rm d}=0.01$ cluster displays an oscillatory behaviour, alternating between intense star formation episodes, with SFRs reaching approximately $2000\,M_\odot\,{\rm yr}^{-1}$, and more regulated phases, during which the SFR decreases to more reasonable values of around $200\,M_\odot\,{\rm yr}^{-1}$. This behaviour is characteristic of an AGN self-regulation cycle: gas overcooling is temporarily suppressed by momentum injection during AGN bursts, thereby reducing the SFR \citep[e.g.][]{Beckmann2019}. As the injected energy dissipates, the gas gradually resumes cooling, eventually triggering another episode of AGN feedback. We expect that adopting even smaller values of $\Delta M_{\rm d}$ will shorten the self-regulation cycle and reduce the peak SFR reached during these episodes of enhanced cooling. 
Overall, our analysis confirms that the late-time enhancement of the SFR in clusters experiencing AGN feedback failure is closely linked to the choice of $\Delta M_{\rm d}$. These results further emphasize the need to explore alternative AGN feedback prescriptions that account for both thermal and kinetic modes, and to assess how their implementation, in conjunction with the underlying cosmological model, affects the efficiency and stability of AGN self-regulation.

Moreover, we remark that all the AGN-quenched clusters experience one or two minor mergers between $z=1$ and $z=0$ (as it can be seen in Fig. \ref{fig:merger_ratio} for AD9, 10, 24, 100), while it is only the case for AD4 and AD32 in the AGN-not-quenched sample. We thus propose a link between the quenching of the AGN-quenched systems and their merger activity. Accretion shock-waves triggered by mergers heat the ICM and prevent over-cooling. The gas accreted during the merger also contributes to increase the mass of the central black hole which triggers more frequent momentum injection in the ICM, contributing to regulate star formation. In systems with no or small merger activity at low redshift, the gas is free to cool and no thermal support prevents its accumulation in the clusters core, which cause the explosion of the SFR.

The lack of efficient AGN self-regulation has a direct impact on the stellar distribution and this impact turns out to be cosmology dependant, in agreement with the cosmology dependence of the SFR that we highlighted in Fig.~\ref{fig:AGN_failed_AGN_not_failed}. Indeed, low redshift differences in the stellar mass content are strongly enhanced in the AGN-not-quenched systems; quintessence clusters exhibit a larger stellar mass in their core than their $\Lambda$CDM counterparts while it is the opposite for the phantom sample. On the opposite, no such amplification is seen in the AGN-quenched sample where cosmological differences on the stellar mass are negligible. Such enhancement explains the low redshift increase of the $M_{\star,200}$ differences among models that can be observed in Fig.~\ref{fig:m200star_z} and that we mentioned in the previous section.

In overall, these results illustrate how the weak AGN self-regulation can amplify the apparent dependence of the stellar mass on the DE model, highlighting a degeneracy between cosmological effects and the adopted sub-grid feedback prescription. 

\subsection{Evolution of gas \& stellar mass fractions}
\label{sec:evolution_gas_star_fraction}
\begin{figure}
    \centering

    \includegraphics[width=1.0\linewidth]{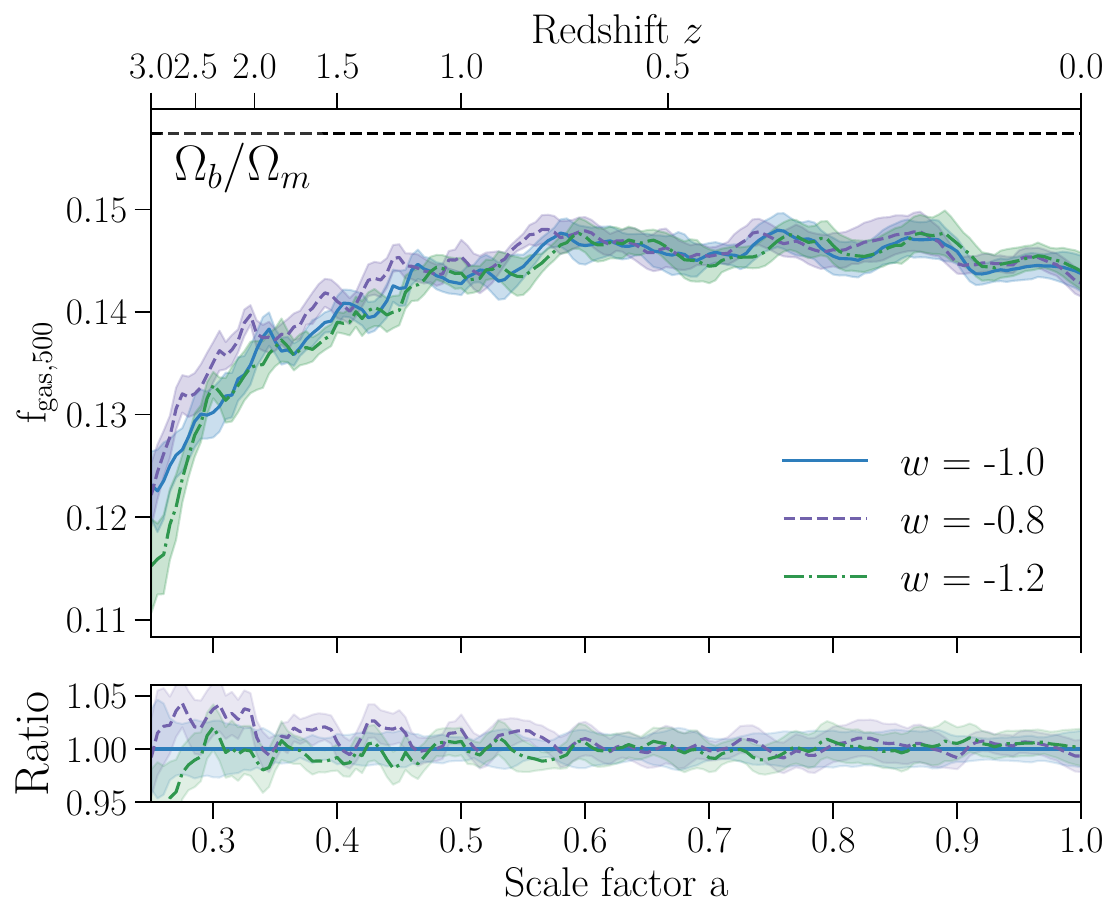}
    \caption{Redshift evolution of the average gas fraction $f_{{\rm gas},500}$ of the \textsc{adeline} clusters for the $\Lambda$CDM (blue line), quintessence (purple line) and phantom (green line) models. The shaded regions indicate the $1\sigma$ scatter around the mean. The black dotted horizontal line marks the cosmic baryon fraction, $f_{\rm bar}\approx0.157$, which is identical in all three cosmological models.}
    \label{fig:average_f_gas_200_z3_z0}
\end{figure}

In Fig.~\ref{fig:average_f_gas_200_z3_z0}, we plot the redshift evolution of the average gas fraction, $f_{{\rm gas},500}=M_{{\rm gas},500}/M_{500}$, evaluated within $r_{500}$ for the different dark energy cosmologies, without distinguishing between the AGN-not-quenched and AGN-quenched sub-samples. In Table~\ref{tab:gas_fraction}, we quote the values of the average gas fractions at $z=0$, evaluated within $r_{500}$ and $r_{200}$ respectively. We find these to be consistent with the value obtained from the X-COP cluster sample \citep{2019A&A...621A..40E}, for which we find $\langle f_{{\rm gas},500}\rangle=0.142\pm 0.006$ and $\langle f_{{\rm gas},200}\rangle=0.148\pm 0.009$, respectively. 

We find modest differences among the gas fractions of the three dark energy models over the redshift range $1\le z\le 3$. However, the average evolution is relatively noisy and affected by individual merger events, which can obscure the expected ordering among the cosmologies. At high redshift, a slight excess of gas is shown in quintessence clusters with respect to $\Lambda$CDM ones, while the opposite goes in phantom clusters. But the deviations from the $\Lambda$CDM case remain small, not exceeding approximately $+4\%$ and $-2\%$ in the quintessence and phantom models, respectively, as shown in Fig.~\ref{fig:average_f_gas_200_z3_z0}. At lower redshifts $z\lesssim 1$, the differences between the three models progressively diminish, and we find no significant evidence of a residual dark energy dependence of the average gas fraction, $f_{\mathrm{gas},500}$. Nevertheless, these results suggest that the choice of dark-energy model may influence slightly cluster gas fractions, particularly at high redshift. A larger sample of simulated systems will be needed to reduce the impact of merger-driven fluctuations and better isolate the underlying cosmological dependence.  In Fig.~\ref{fig:fgas_over_z_AGN}, we show separately the redshift evolution of $f_{\mathrm{gas},500}$ for the AGN-not-quenched and AGN-quenched subsamples. The failure of the radio mode has little impact on the gas fraction over most of the redshift evolution, with both subsamples exhibiting similar trends and cosmological dependencies. However, at low redshift $z \lesssim 0.9$, the average gas fraction of AGN-not-quenched clusters begins to decrease, whereas it remains approximately constant in clusters where AGN feedback remains effective. This behaviour can be attributed to the dramatic increase in the SFR of AGN-not-quenched systems, which progressively depletes the gas reservoir through star formation. This turns into a slightly lower $f_{{\rm gas},500}$ at $z=0$ in AGN-not-quenched systems than in AGN-quenched.

We also notice that phantom clusters exhibit a higher gas fraction than their $\Lambda$CDM counterparts, while the opposite trend is observed for quintessence clusters. This late-time ordering among the cosmological models, which is reversed with respect to the high-redshift behaviour, can also be understood in terms of their different star formation histories. In particular, the higher SFR in quintessence clusters leads to a more efficient depletion of their gas content compared to the other two cosmologies. This behaviour also accounts for the fact that the average $f_{\text{gas},200}$ is higher (smaller) in the phantom (quintessence) model than in the $\Lambda$CDM one (see Table.~\ref{tab:gas_fraction}). At $z=0$, both subsamples exhibit very similar 
gas fractions.

\begin{table}[ht]
    \centering
    \begin{tabular}{ccc}
    \hline
        DE model     &  $f_{{\rm gas},500}$ & $f_{{\rm gas},200}$\\
         \hline
    $\wCM=-0.8$ & $0.143\pm 0.001$ & $0.147\pm 0.001$ \\
    $\wCM=-1.0$   & $0.144\pm 0.001$ & $0.148\pm 0.001$\\
    $\wCM=-1.2$ & $0.144\pm 0.002$ & $0.149\pm 0.002$\\
    \hline
    \end{tabular}
    \caption{Sample average and scatter of the gas mass fraction at $z=0$ for the different dark energy models within $r_{500}$ and $r_{200}$ respectively.}
    \label{tab:gas_fraction}
\end{table}

\begin{table}[t]
    \centering
    \begin{tabular}{ccc}
    \hline
    DE model     &  $f_{\star,500}$ & $f_{\star,200}$\\
         \hline
    $\wCM=-0.8$ & $0.0219\pm 0.0008$ & $0.0196\pm 0.0005$ \\
    $\wCM=-1.0$ & $0.0207\pm 0.0005$ & $0.0188\pm0.0004$\\
    $\wCM=-1.2$ & $0.0202\pm{0.0005}$ & $0.0182\pm 0.0004$\\
    \hline
    \end{tabular}
    \caption{Sample average and scatter of the stellar mass fraction at $z=0$ for the different dark energy models within $r_{500}$ and $r_{200}$ respectively. \label{tab:stellar_fraction}}
\end{table}

\begin{figure}[th]
    \centering
    \includegraphics[width=1.0\linewidth]{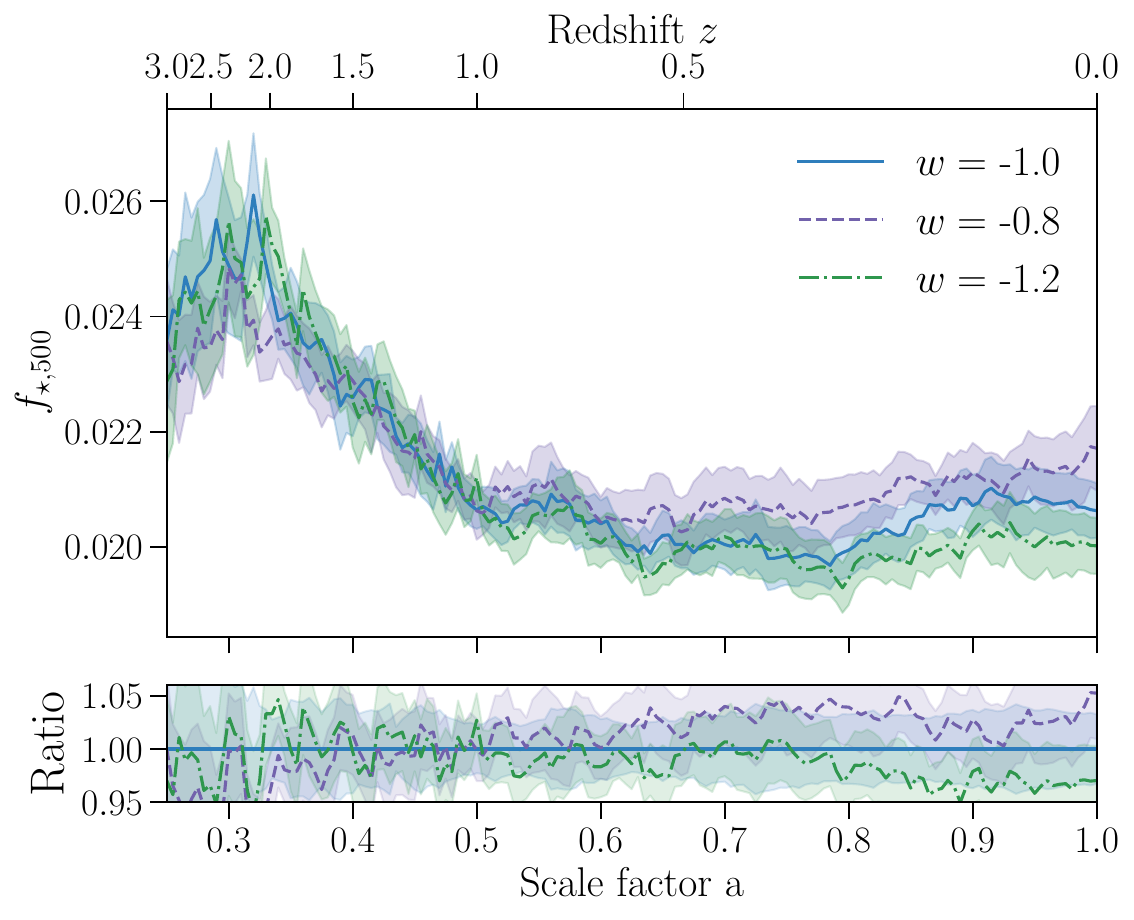}
    \caption{Redshift evolution of the average stellar mass fraction $f_{\star,500}$ of the \textsc{adeline} clusters for the $\Lambda$CDM (solid blue line), quintessence (dashed purple line) and phantom (dashdotted green line) models. The shaded area corresponds to the scatter around the mean.}
    \label{fig:av_fstar500}
\end{figure}

Compared to the gas fraction, the stellar mass fraction $f_{\star,500}=M_{\star,500}/M_{500}$ exhibits a different redshift evolution. This is shown in Fig.~\ref{fig:av_fstar500}, where we plot the average value and the scatter around the mean of the full \textsc{adeline} sample. We find no significant differences among the three cosmologies at $z\gtrsim1.0$. A clear differentiation between the three cosmological models emerges after $z\approx1.0$, with the quintessence clusters shows an excess of stars with respect to the $\Lambda$CDM ones. The opposite behaviour is observed for phantom clusters but the amplitude of the effect is less important around $z\approx1$ while a clear departure from $\Lambda$CDM only emerges around $a\approx0.8$. In particular, at $z=0$, we find the average stellar mass fraction to be approximately $5\%$ higher in the quintessence model and $3\%$ lower in the phantom model relative to $\Lambda$CDM. The corresponding values of $f_{\star,500}$ and $f_{\star,200}$ are reported in Table~\ref{tab:stellar_fraction}. Overall, these values are  higher than observational estimates for clusters in a comparable mass and redshift range. For instance, using the stellar mass fractions reported by \cite{2011ApJ...743...13L} for a sub-sample of HIFLUGCS clusters \citep{2002ApJ...567..716R} with masses comparable to those of the \textsc{adeline} clusters, we find $\langle f_{\star,500}\rangle =0.015\pm 0.001$, approximately $30\%$ lower than the value obtained for the $\Lambda$CDM \textsc{adeline} sample.

It is worth emphasizing that the late-time differences among cosmological models are primarily driven by the AGN-not-quenched subsample, as illustrated in Fig.~\ref{fig:fstar_over_z_AGN}. This figure shows the redshift evolution of the stellar mass fraction for each dark energy model, further separating clusters according to whether AGN feedback fails or remains effective. At $z=0$, quintessence and phantom clusters exhibit, respectively, an enhancement and a suppression of the stellar mass fraction by more than $5\%$ relative to the $\Lambda$CDM reference. We note that the redshift at which differentiation from $\Lambda$CDM arises is each $\wCM$CDM model closely follows the onset redshift of SFR explosion, as seen in Fig.~\ref{fig:AGN_failed_AGN_not_failed}. 

By contrast, no significant differences among cosmological models are observed in the AGN-quenched subsample. At $z=0$, $\Lambda$CDM clusters in the AGN-quenched subsample also exhibit a slightly lower stellar mass fraction than their AGN-not-quenched counterparts, although it remains higher than that of the HIFLUGCS clusters. 

\begin{figure*}
    \centering
    \includegraphics[width=1.0\textwidth]{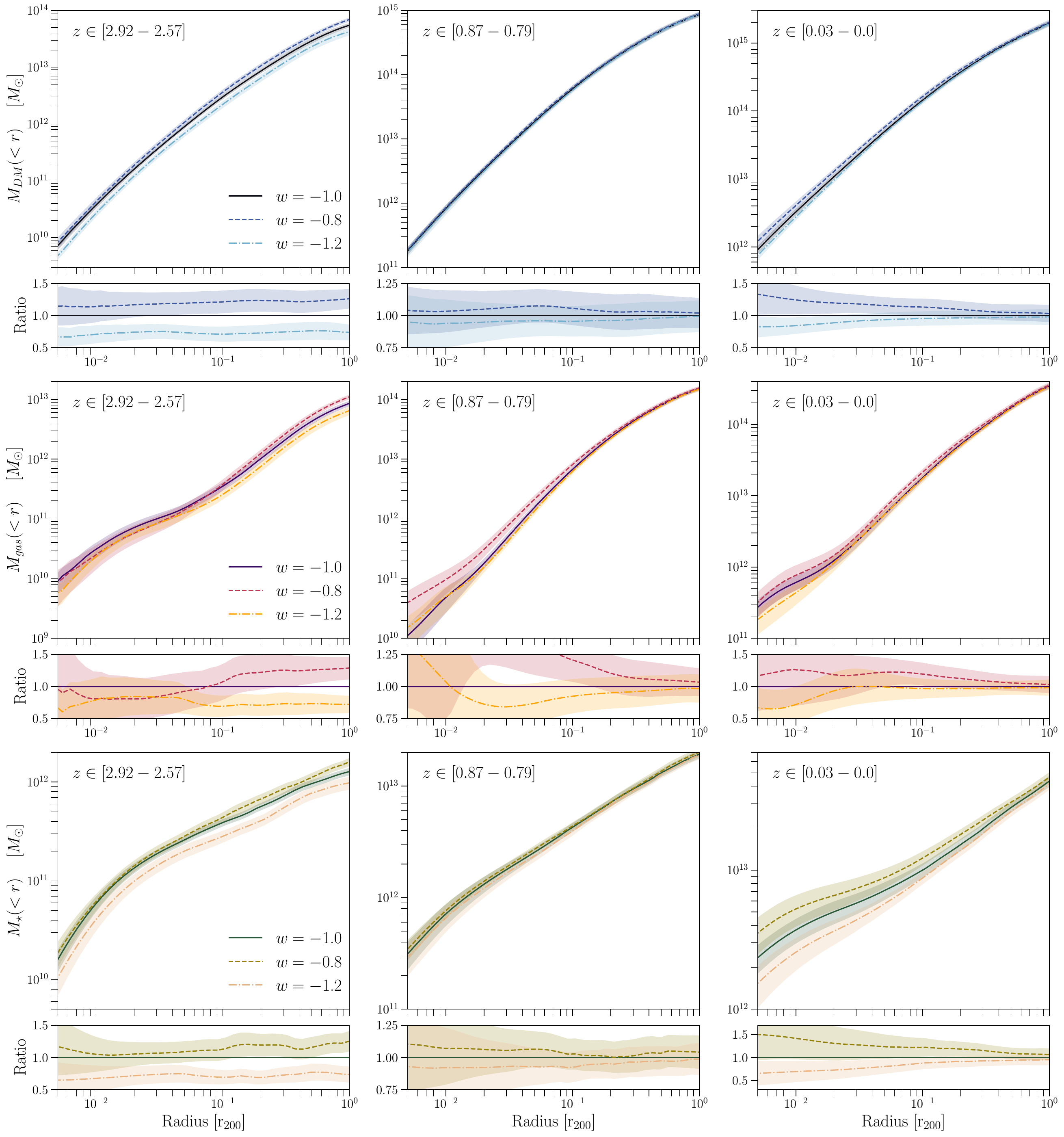}
     \caption{Average dark matter (top panels), gas (central panels) and stellar (bottom panels) cumulative mass profiles for of the \textsc{adeline} clusters at high, intermediate and low redshift (panels from left to right) for the quintessence-like (dashed lines), $\Lambda$CDM (solid lines) and phantom-like (dashdotted lines) models respectively. The shaded areas correspond to the $1\sigma$ scatter around the mean.}
    \label{fig:projection_plots_mass_profile}
\end{figure*}

\section{DE effects on cluster profiles}\label{sec:de_cluster_profiles}

\subsection{Dark matter, gas and stellar mass 
profiles}\label{sec:mass_profile}

In Section.~\ref{sec:global_properties}, we have highlighted the impact of DE on the global properties of the simulated clusters. Here, we investigate the effects on the internal mass distribution. Specifically, rather than computing density profiles, we compute enclosed mass profiles for the different matter species, i.e. the dark matter, gas and stellar components. The reason is that the enclosed mass is a cumulative quantity; hence, it is less sensitive to local fluctuations, thus providing a more robust characterisation of the radial distribution of matter in clusters. 
For each quantity, we compute stacked profiles over the full cluster sample in the radial range $[0.005-1.0]\,r_{200}$, using $50$ logarithmically-spaced radial bins. We focus on three representative redshift ranges, selected to highlight the main features of the evolution induced by the different dark energy models. For each redshift range, we compute the average profiles among systems in 6 successive snapshots for each cosmological model and then average over redshift. This allows to have a significant picture of the impact of DE on the mass profiles at these epochs, while smoothing out non-cosmological signatures caused by transient phenomena.

In Fig.~\ref{fig:projection_plots_mass_profile}, we plot the average DM (top panels), gas (central panels) and stellar (bottom panels) mass profiles of the \textsc{adeline} clusters in the redshift ranges $z\in[2.92,2.57]$, $z\in[0.87,0.79]$ and $z\in[0.03,0.0]$ (panels from left to right) for the three simulated DE models.

At high redshift ($z\in[2.92,2.57]$), the average DM mass profile in the quintessence-like models differs from the $\Lambda$CDM case by an approximately constant factor of $\approx+30\%$ over the radial range considered, while for the phantom-like model, this shift is $ \approx-20\%$. This behaviour reflects the different amplitudes of the matter density fluctuations at early times in the three cosmologies. The gas and stellar mass profiles show a similar cosmological dependence at this epoch with deviations from $\Lambda$CDM in the outer part of the profiles roughly equal to the ones seen in the DM component. We highlight that the expected ordering among models is not preserved in the very central gas distribution where baryonic physics blur the cosmological information.
At intermediate redshift ($z\in[0.87,0.79]$), the differences in the outer region of the average DM profiles have substantially decreased to only a few percent, while larger deviations persist in the central regions. The differences progressively diminish towards larger radii, consistently with the evolution of the linear growth factor: as the growth histories of the different cosmologies converge, their impact on the large-scale assembly of clusters becomes increasingly weaker. In the central regions, however, a clear ordering emerges, with quintessence clusters exhibiting slightly more concentrated DM and stellar mass distributions than their $\Lambda$CDM counterparts, while the opposite trend is observed for phantom cosmologies. A similar behaviour is found for the gas mass profiles, although the amplitude of the differences is considerably larger in the quintessence clusters. However, these variations cannot be attributed solely to the underlying cosmology but are probably amplified at these specific redshift by a merger event or by differences in the thermodynamic state of the core in certain systems. In any case, a coherent ordering is seen in the DM, stellar and gas profiles, showing that cosmological information is preserved, despite the the complex baryonic physics.

At low redshift ($z\in[0.03,0.0]$), the cosmological differences in the outskirts of the clusters are slightly lower than the ones found at intermediate $z$. As already mentioned, the outer regions of clusters show no significant amplification of the DE signatures in the baryonic components relative to the DM component. Since the growth factors of the three cosmological models converge towards the present epoch, only small residual differences are expected at large radii. Indeed, relative to $\Lambda$CDM, the quintessence (phantom) clusters retain a slight excess (deficit) of DM, gas, and stellar mass, at the level of a few per cent. These differences reflect the distinct growth histories and matter-density fluctuation amplitudes of the models at earlier epochs and constitute a non linear imprint of DE that subsists up to $z=0$, although at this redshift, these three Universes are linearly identical.
Towards the cluster centres, however, the modest differences in concentrations observed at intermediate redshifts become significantly amplified. In particular, the quintessence model exhibits an enhancement of the central DM and stellar mass relative to $\Lambda$CDM, whereas the phantom model displays the opposite trend. The gas component follows a similar pattern, but its central mass distribution is more strongly influenced by baryonic processes, including merger-driven shock heating and cooling flows. The interplay of these processes likely accounts for the larger fluctuations observed in the gas mass profiles.

The late-time changes in the concentration of the stellar component in quintessence and phantom clusters, relative to their $\Lambda$CDM counterparts, are in fact mostly sourced by the lack of SFR regulation by the AGN radio mode at low redshift in the AGN-not-quenched clusters, as previously discussed. This effect is particularly evident when investigating the low $z$ stellar mass profiles, but this time separating between AGN-not-quenched and AGN-quenched samples as it is done in Fig.~\ref{fig:star_mass_profiles_last_bin_subsets_AGNfailed_notfailed}. This shows that the large differences in stellar concentration seen at low redshift in Fig.~\ref{fig:projection_plots_mass_profile} are driven by the AGN-not-quenched sample. In this sample, quintessence clusters show a strong enhancement of their central stellar mass relative to their $\Lambda$CDM counterparts, whereas phantom clusters show the opposite trend. At $r\!\!=\!\!0.01\,r_{200}$, the cumulative stellar mass is enhanced by more than $50\%$ in quintessence clusters, whereas it is reduced by approximately $35\%$ in phantom systems, relative to the $\Lambda$CDM reference. This strongly cosmology-dependent enhancement of the SFR imprints the signature of dark energy on the stellar mass profiles, which remains visible despite the perturbations from $N$-body dynamics. On the contrary, AGN-quenched systems only show a modest stellar concentration enhancement, and the expected cosmological ordering is lost in the core region, most likely because of merger events that perturb the stellar profiles.

This raises the question of whether the change in DM concentration at low $z$ seen in Fig.~\ref{fig:projection_plots_mass_profile} is a direct consequence of the underlying cosmological model, or whether it results from the substantial late-time increase in the central stellar mass. Indeed, since the stellar component dominates the mass budget in the cluster core, its enhanced concentration is expected to modify the gravitational potential and thereby induce a redistribution of DM.

To investigate this possibility, Fig.~\ref{fig:star_mass_profiles_last_bin_subsets_AGNfailed_notfailed} shows the low-$z$ DM mass profiles, split between the AGN-not-quenched and AGN-quenched samples. The AGN-not-quenched profiles display a clear ordering among cosmologies at all radii, with strong differences in the core: at $r\!=\!0.005\,r_{200}$, quintessence (phantom) clusters show on average an excess (a deficit) of $\approx+50\%$ ($\approx-20\%$) of DM mass. The AGN-quenched sample also exhibits concentration differences. Notably, the DM mass differences in the two sub-samples have similar amplitudes over most of the radial range. The exception is the very centre, where the expected cosmological ordering is lost in the AGN-quenched sample, probably because of merger activity. Indeed, AGN-quenched systems are on average more perturbed than AGN-not-quenched ones, as shown by the larger width of the error bars on their DM profiles. We briefly return to this point at the end of this section. Overall, this shows that both AGN-quenched and AGN-not-quenched systems undergo a cosmology-dependent change in concentration, while the effect of the stellar mass amplification on the DM distribution arises only in the core of AGN-not-quenched clusters.

\begin{figure}[ht]
    \centering
    \includegraphics[width=0.5\textwidth]{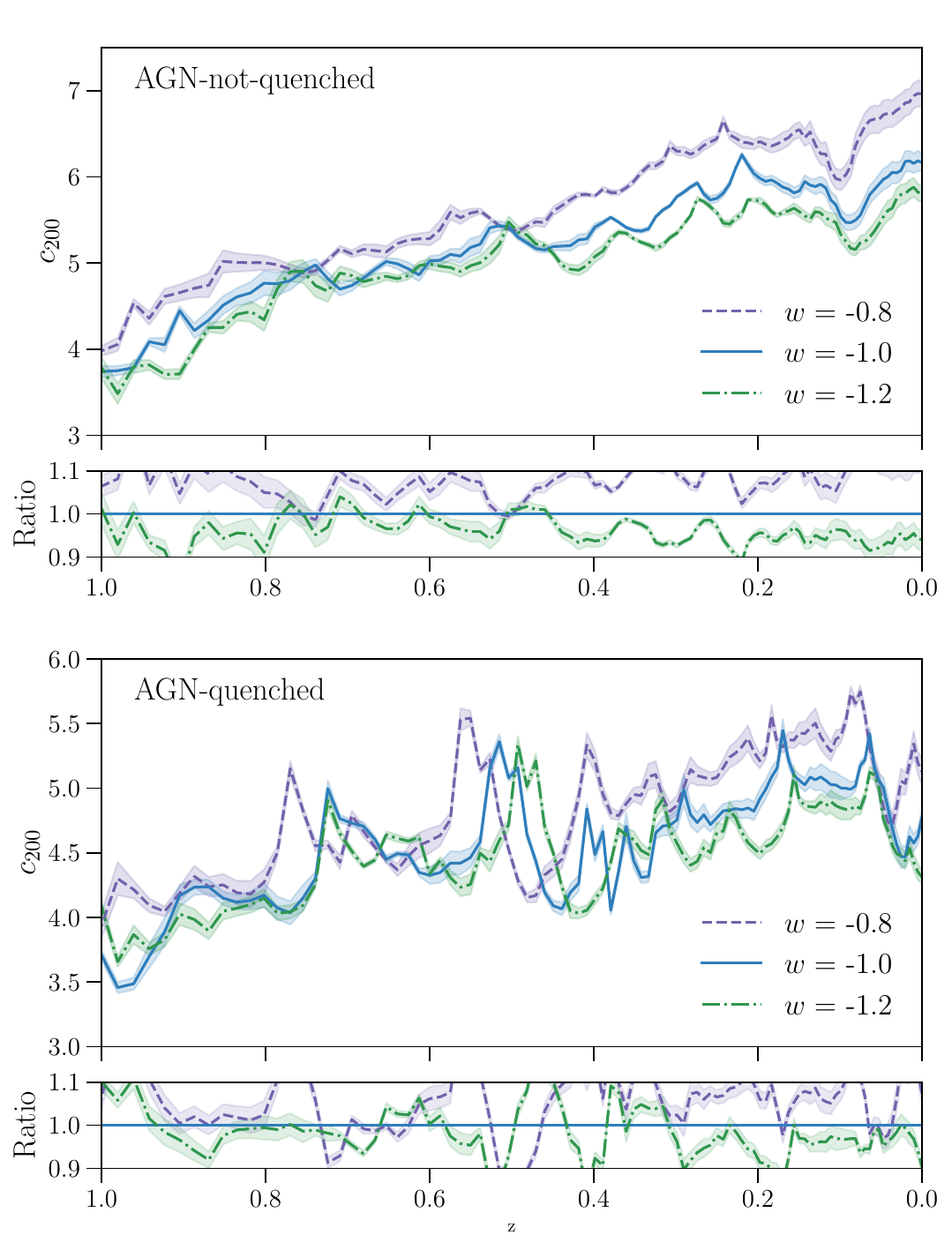}
    \caption{Redshift evolution of the average DM concentration $c_{200}$ of the \textsc{adeline} clusters for the $\Lambda$CDM (solid blue line), quintessence (dashed purple line) and phantom (dashdotted green line) models. The top and bottom panels show the averages for the AGN-not-quenched and AGN-quenched sub-samples, respectively. The shaded area corresponds to the $1\sigma$ uncertainty on the fit.}
    \label{fig:c200_evolution}
\end{figure}

We quantify the change of concentration of the DM distribution by fitting the mean DM mass profile with a Navarro--Frenk--White (NFW) profile \citep[][]{NFW_1997} for each redshift and each cosmological model. The NFW mass profile reads:
\begin{equation}
M(<r) = \frac{M_{200}}{f(c_{200})}
\left[\ln(1 + x) - \frac{x}{1 + x}\right],
\end{equation}
with $x=r/r_s$, $r_s=r_{200}/c_{200}$ and
\begin{equation}
f(c_{200}) = \ln(1 + c_{200}) - \frac{c_{200}}{1 + c_{200}},
\end{equation}
where we set $M_{200}$ (and consequently the value of $r_{200}$) to the value of the mass measured in the simulations. The presence of the stellar component can produce substantial deviations from the NFW form, particularly in the central regions. To prevent these deviations from biasing the fitted concentration, we restrict the fit to radii $r>0.1\,R_{200}$. Fig.~\ref{fig:c200_evolution} shows the evolution of the concentration for the AGN-not-quenched (top panel) and AGN-quenched subsample (bottom panel) in the three DE models. As expected, the AGN-not-quenched clusters exhibit higher concentrations than the quenched systems. For instance, at $z=0$, the mean concentration in the $\Lambda$CDM model is $c_{200}\!\approx\!5.8$ for the AGN-not-quenched subsample, compared with $c_{200}\!\approx\!4.6$ for AGN-quenched systems.

Despite this difference in their overall concentration, both sub-samples exhibit a similar dependence on the DE model at $z=0$. Relative to the $\Lambda$CDM mean, the average concentration is approximately $10\%$ higher in the quintessence model and $5\%$ lower in the phantom model. However, the redshift evolution differs between the two sub-samples: the AGN-not-quenched clusters exhibit a more coherent cosmological ordering, whereas the quenched systems show substantially larger fluctuations in concentration across the three models which makes the cosmological signatures less obvious.

The larger concentrations fluctuations in the AGN-quenched systems are explained by the minor mergers these systems experience to between $z=1$ and $z=0$ (see discussion in Section. \ref{sec:agn_and_de_models}). Indeed, even a low mass ratio merger produces a strong variation of the halo concentration \citep[e.g][]{Wang2020} which can still be visible on the averaged mass profiles. The extension of the sample to a larger number of clusters would probably smooth out these concentrations peaks and strengthen the cosmological dependence. This concentration study confirms that differences driven purely by cosmology are indeed observed, as expected. In particular, since quintessence halos collapse earlier than their \(\Lambda\)CDM counterparts, they develop denser cores, reflecting the higher mean density of the Universe at the time of collapse, and consequently exhibit higher dark matter concentrations. The opposite trend is observed for phantom cosmologies, where halos collapse later and therefore exhibit lower concentrations.

Overall, these results on the mass profiles illustrate how relatively small differences in the cosmological assembly history can be amplified in the inner regions of galaxy clusters through the non-linear response of baryonic processes. They therefore highlight a degeneracy between dark-energy effects and the sub-grid physics of AGN feedback and assess the necessity of considering well-calibrated AGN feedback when exploring the response of galaxy clusters to alternative cosmological models. Moreover, this study shows that DE leave a coherent imprint on the DM, stellar and gas mass distribution, on the full redshift range considered, despite the complex n-body dynamics and the implementation of the relevant astrophysical processes such as AGN feedback. Such signatures would be obviously strengthened if considering a larger sample which will be the objective of a future work.

\begin{figure*}
    \centering
    \includegraphics[width=1.0\textwidth]{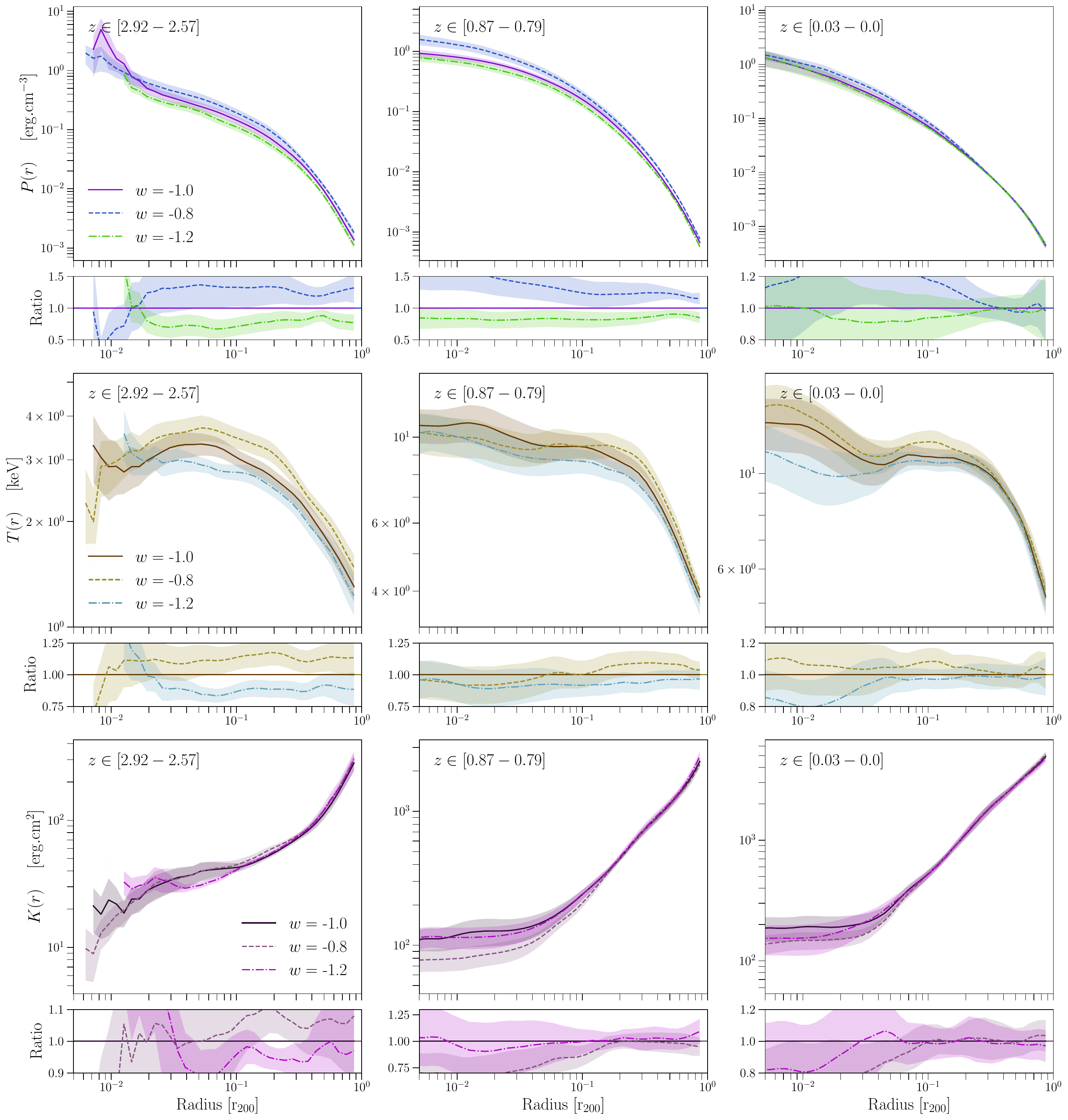}
     \caption{Average pressure (top panels), temperature (central panels) and entropy (bottom panels) profiles for of the \textsc{adeline} clusters at high, intermediate and low redshift (panels from left to right) for the quintessence-like (dashed lines), $\Lambda$CDM (solid lines) and phantom-like (dashdotted lines) models respectively.  All these quantities are volume-weighted. The shaded areas correspond to the $1\sigma$ scatter around the mean.}
    \label{fig:projection_plots_gas_qqty}
\end{figure*}

\subsection{Pressure, temperature and entropy profiles}
The thermodynamic properties of the ICM are very sensitive to the effects of baryonic feedback processes as well as the build up of mass through mergers and accretion. As an example, shocks can form as consequence of AGN flows, or merger events. On individual clusters, these appear as bumps in the pressure and temperature profile temporarily altering the cosmological imprint. However, when averaging over several systems, these transient signatures are smoothed out and the cosmological information can be retrieved. 

In this section, we study the radial distribution of pressure, temperature and entropy in the \textsc{adeline} clusters. In Fig.~\ref{fig:projection_plots_gas_qqty}, we present the radial volume-weighted pressure (top panels), temperature (central panels) and entropy (bottom panels) profiles over the three redshift intervals considered in Sec.~\ref{sec:mass_profile}. Note that when computing the thermodynamic profiles, we exclude cells with gas temperature higher than $30$ keV and lower than $0.1$ keV to avoid unrealistically hot cells that would we be temporarily heated by the jet feedback and unrealistically cold gas that accumulate at the very centre in AGN-not-quenched systems (such procedure is for example performed in \cite{Dubois2011} with a higher temperature cut of $1$ keV).

As observed for the mass profiles, the thermodynamic properties of the intracluster medium become progressively less sensitive to the DE model towards lower redshifts, while still retaining coherent signatures of the underlying cosmology.

At high redshift ($z\in[2.92-2.57]$), the differences are very pronounced in the pressure and temperature profiles. As discussed above, the larger amplitude of the matter-density fluctuations in the quintessence model leads to a more advanced state of cluster assembly, resulting in more massive clusters.
Consequently, the gas is more compressed into the potential well of these systems and exhibits higher pressure and temperature than the $\Lambda$CDM counterparts, while the opposite is seen for the phantom clusters.
The average pressure profiles therefore exhibit clear differences between the three cosmologies, particularly in the outer regions with a boost (diminution) of roughly $+25\%$ $(-20\%)$ in quintessence (phantom) systems with respect to the $\Lambda$CDM ones. The temperature profiles show a similar cosmological dependence, with deviations of approximately $\pm10\%$ relative to $\Lambda$CDM in the outskirts. Differences are also apparent in the outer regions of the average entropy profiles, although their physical interpretation is less straightforward. At these radii, the mean entropy is approximately $7\%$ higher in quintessence clusters and $3\%$ lower in phantom clusters than in their $\Lambda$CDM counterparts. We interpret these entropy differences as reflecting the different merger histories across cosmological models. In particular, the more intense merger activity in quintessence cosmologies generates stronger accretion shocks, which heat the intragroup medium to higher temperatures than in the $\Lambda$CDM model. The opposite trend is observed in the phantom cosmology, where less intense merger activity results in weaker shock heating. The entropy differences could also be related to a potential cosmology-dependance of the AGN activity at high redshift. More mass accretion on the black holes of the quintessence clusters could lead to a stronger feedback and a more important heating of the gas, raising the mean entropy, compared to the $\Lambda$CDM case. The study of this hypothesis is left to future work.

At these high redshifts, the DE signature remains clearly identifiable in the outer cluster regions but becomes obscured in the cores, where baryonic processes disrupt the expected ordering among cosmological models.

As clusters evolve towards lower redshifts, the cosmological imprint on their thermodynamic properties progressively weakens, particularly in the outer regions. At intermediate redshifts, $z\in[0.87,0.79]$, the temperature profiles retain a coherent ordering among the cosmological models in the outskirts, although the amplitude of the differences is reduced by approximately a factor of two compared to the high-redshift regime. In the cluster cores, by contrast, the DE signature is no longer discernible. The pressure profiles, however, retain a pronounced cosmological dependence, despite the relatively weak imprint of DE on the mass profiles over this redshift range (see Fig.~\ref{fig:projection_plots_mass_profile}). The differences in the outskirts remain comparable in amplitude to those found at high redshift, while the ordering among cosmological models is remarkably well preserved across the entire radial range, including the cluster cores. In particular, quintessence clusters exhibit a central pressure enhancement exceeding $50\%$ relative to their $\Lambda$CDM counterparts.

Interestingly, we observe that the mean entropy floor in quintessence clusters is systematically lower than for $\Lambda$CDM systems by more than $25\%$. This behaviour may be related to the different assembly histories of the clusters. In particular, the earlier formation of the quintessence clusters allows their cores to reach a more relaxed state earlier, favouring more efficient gas cooling and leading to a lower central entropy. The later assembly of the $\Lambda$CDM clusters delay this evolution and preserve a higher entropy level in their cores. On the opposite, we could naturally expect the mean entropy floor of phantom clusters to be higher than their $\Lambda$ and quintessence counterparts, but this is not observed, the complex gas dynamics at work in the core probably blurring the cosmological signature. By contrast, in the outer cluster regions, the entropy profiles exhibit the usual power-law regime that is largely insensitive to the underlying DE model. 

At low redshifts ($z\in[0.03,0.0]$), the differences in the outer regions of the pressure and temperature profiles become even less pronounced than at intermediate redshifts, reaching only a few per cent. Nevertheless, coherent differences consistent with the expected ordering among cosmological models remain visible across the full radial range in pressure and temperature profiles. The profiles are, however, affected by baryonic processes, which can modify this ordering in the cluster cores. This is reflected in pressure profiles with the slightly higher core pressure of phantom clusters compared to their \(\Lambda\)CDM counterparts, as well as in the departure from a symmetric response of the quintessence and phantom models relative to the \(\Lambda\)CDM reference.
At these redshifts, the entropy floor of quintessence clusters is still systematically lower then in $\Lambda$CDM clusters, while the opposite is not observed for phantom systems, likely obscured by the complex baryonic processes taking place in cluster cores. This highlights the need for a larger sample than the one currently available in \textsc{adeline}: averaging over a more representative population of clusters would help mitigate the impact of transient baryonic phenomena and reveal the more subtle signatures of the underlying DE model.

Overall, while the pressure and temperature profiles retain a clear cosmological dependence in the outer regions at high redshift, this signature progressively weakens as the large-scale growth histories of the different cosmologies converge. At very low redshift, the residual cosmological dependence appears to be more pronounced in the inner regions of clusters. However, the strong variability of the gas properties in these regions, driven by complex baryonic processes, may limit the usefulness of this signal for cosmological inference. The entropy profiles, in turn, exhibit a weaker overall sensitivity to the cosmological model, although they retain a coherent ordering consistent with the expected cosmological trends in the outer regions at high redshift. These results further illustrate the complex interplay between cosmological assembly and baryonic physics in shaping the thermodynamic properties of ICM gas. They also highlight that dark energy signatures, although being affected by baryonic phenomena, are observable on stacked thermodynamics profiles of massive galaxy clusters at all redshift between $z=3$ and $z=0$. This is a remarkable result, especially considering the very low size of the sample, that could only be strengthened with a larger number of systems. 

\section{Observational implications}\label{sec:obs_implications}

In this section, we investigate the imprints of different dark energy models on the observable properties of simulated galaxy clusters. We specifically focus on the Sunyaev–Zel'dovich (SZ) effect \citep{Sunyaev1970} and the X-ray emission of the intra-cluster gas.

\subsection{Sunayev-Zeldovich effect}
Free electrons in the hot intracluster medium (ICM) inverse-Compton scatter cosmic microwave background (CMB) photons, producing a characteristic spectral distortion of the CMB intensity at microwave frequencies, known as the thermal Sunyaev--Zel'dovich (SZ) effect \citep{Sunyaev1970,Sunyaev1972}. To investigate the impact of DE on the SZ signal, we compute the integrated Compton parameter, $Y_{500}$, within $r_{500}$, defined as
\begin{equation}
Y_{500} = \int_{|\boldsymbol{x}| < r_{500}}
\sigma_T \frac{kT}{m_e c^2} n_e \ \mathrm{d}^3 \boldsymbol{x},
\end{equation}
where $T$ and $n_e$ are the gas temperature and electron number density, respectively, $\sigma_T$ is the Thomson cross-section, and $m_e$ is the electron mass.

\begin{figure}
    \centering
    \includegraphics[width=1.0\linewidth]{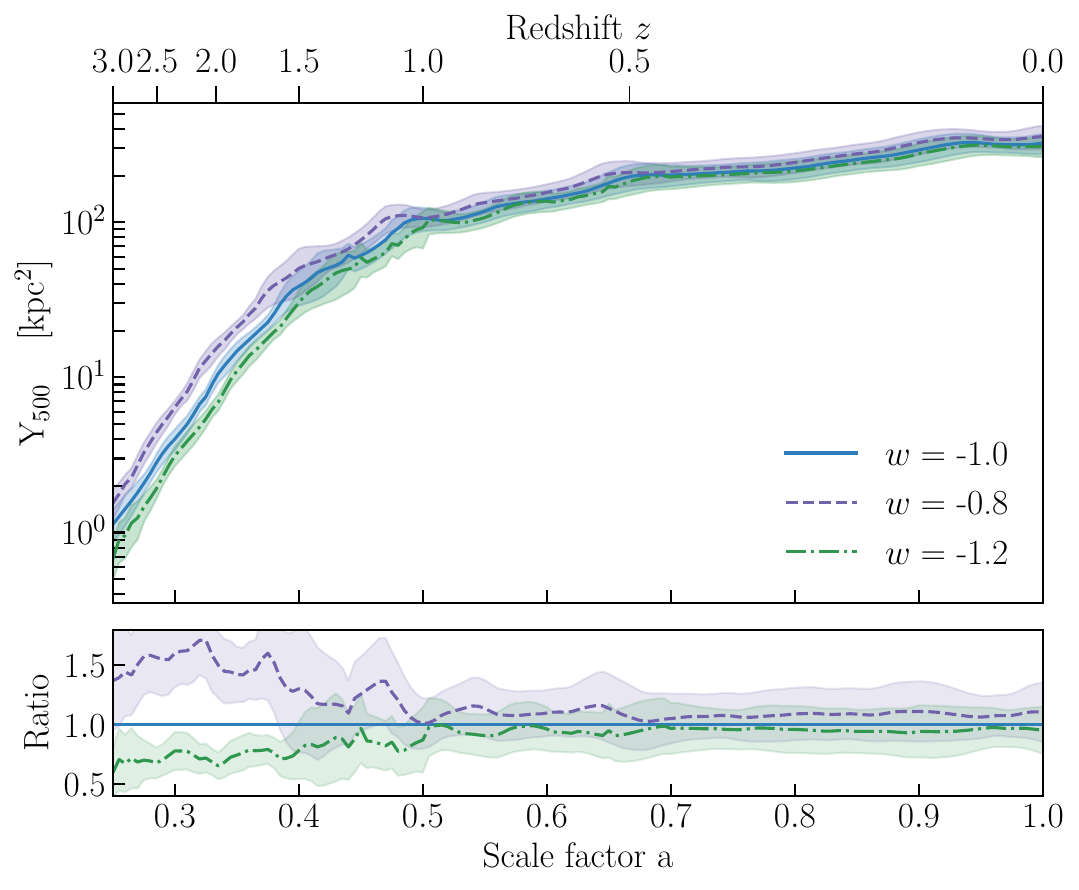}
    \caption{Redshift evolution of the average Compton-Y parameter $Y_{500}$ of the \textsc{adeline} clusters for the $\Lambda$CDM (solid blue line), quintessence (dashed purple line) and phantom (dashdotted green line) models. The shaded area corresponds to the scatter around the mean.}
    \label{fig:Y500_vs_scale_factor}
\end{figure}

Figure~\ref{fig:Y500_vs_scale_factor} shows the redshift evolution of the sample-averaged $Y_{500}$ for the different $\wCM$CDM cosmologies considered in the \textsc{adeline} simulations. We find pronounced differences between the models at high redshift, which progressively decrease towards $z=0$. In particular, the quintessence model exhibits an enhanced SZ signal relative to the $\Lambda$CDM case, whereas the phantom model shows a corresponding deficit. These differences are expected regarding the variations in cluster mass discussed in Fig.~\ref{fig:m200_z}. More massive clusters host deeper gravitational potential wells, which lead to a higher degree of compression and heating of the intracluster gas, thereby increasing its thermal pressure and, consequently, the integrated SZ signal. Conversely, the shallower potential wells of less massive phantom clusters result in lower gas pressure and a weaker SZ signal relative to their $\Lambda$CDM counterparts. This leads to an excess (diminution) of $\approx$ +50\% ($\approx - 25\%$) in quintessence (phantom) clusters with respect to the $\Lambda$CDM ones at high redshift while the low redshift differences are reduced to the order of a few percent.

We further investigate the impact of DE on the $Y_{500}$--$M_{500}$ scaling relation. For each DE cosmology, we use the values of $M_{500}$ and $Y_{500}$ measured for each cluster across $N_z=151$ simulation snapshots spanning the redshift range $0\leq z\leq 3$. We then fit the resulting distribution of points with a power law of the form
\begin{equation}
E^{-2/3}(z)\left[\dfrac{Y_{500}}{\rm kpc^2}\right] = 10^A\,\bigg( \dfrac{M_{500}}{M_{\odot}}\bigg)^{\alpha},
\end{equation}
where $E(z)=\sqrt{\Omega_m(1+z)^3+\Omega_{\rm DE}(1+z)^{3(1+w)}}$, and $A$ and $\alpha$ are the fitting parameters describing the amplitude and slope of the scaling relation, respectively. The best-fitting parameters and the corresponding uncertainties for each DE cosmology are reported in Table~\ref{tab:fit_SZ}.

We find that both the amplitude $A$ is slightly higher for the quintessence model than for $\Lambda$CDM, while the opposite trend is observed in the phantom model. A coherent ordering is also observed in the slope $\alpha$ with a slightly steeper relation in the phantom cosmology compared to the $\Lambda$CDM while a slightly shallower slope is seen for the quintessence clusters. 

\begin{figure}
    \centering
    \includegraphics[width=1.0\linewidth]{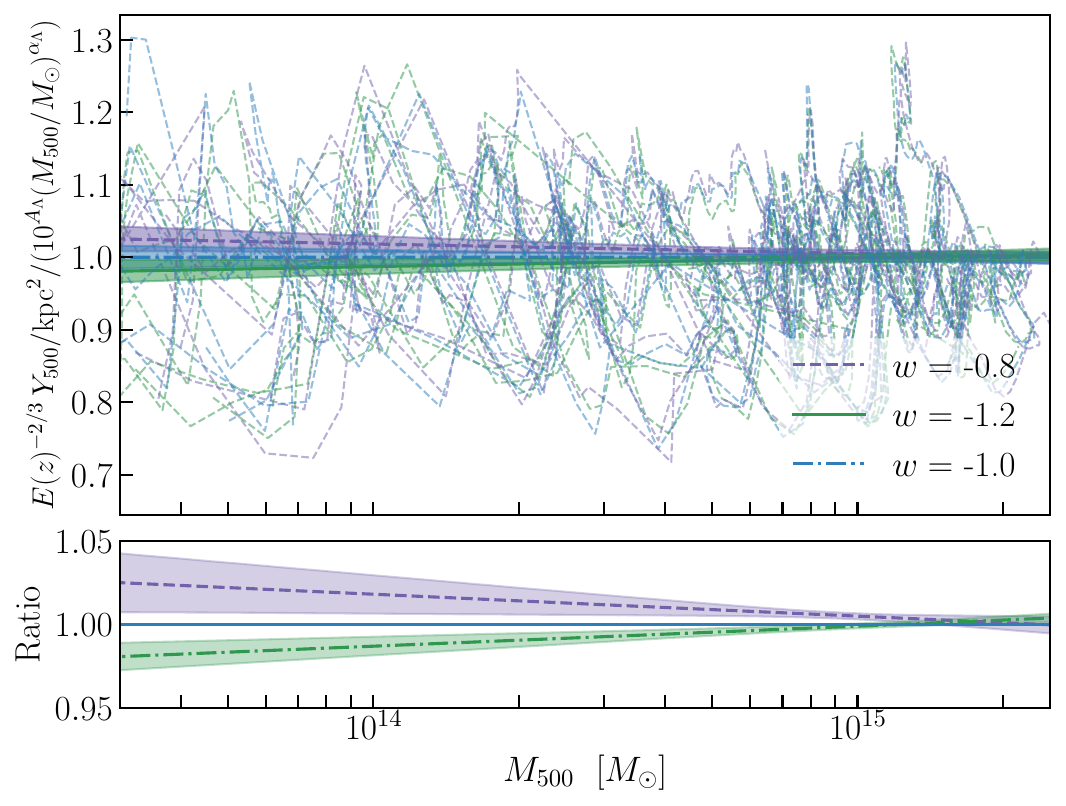}
    \caption{Evolution of the \textsc{adeline} clusters along the $Y_{500}$-$M_{500}$ scaling relation for quintessence-like (dashed purple line), $\Lambda$CDM (solid blue line) and phantom-like (dashdotted green) clusters as well as the power-law fits for each cosmological model. For clarity, we normalize the y-axis by the $\Lambda$CDM fit: $10^{A_{\Lambda}} (M_{500}/M_{\odot})^{\alpha_{\Lambda}}$. The bottom panel shows the ratio of the power law fits with respect to the $\Lambda$CDM one.}
    \label{fig:Y500_M500_scaling_relation}
\end{figure}

These differences translate into a small enhancement (reduction) of the SZ signal at fixed mass, of approximately $3\%$ ($2\%$) in the mass range $M_{500}=[4\times10^{13},10^{14}]\,M_{\odot}$ for quintessence (phantom) clusters relative to their $\Lambda$CDM counterparts. At higher masses, these differences become progressively smaller, and the three cluster populations exhibit identical $Y_{500}$ values at fixed mass for $M_{500}>10^{15}\,M_{\odot}$. This behaviour is illustrated in Fig.~\ref{fig:Y500_M500_scaling_relation}, which shows the scaling relations for the two DE models relative to the $\Lambda$CDM relation.
This shows that the excess (lack) of $Y_{500}$ in quintessence (phantom) clusters compared to the $\Lambda$CDM ones is not fully explained by a self-similar rescaling sourced by the mass change. Such cosmological departure from self-similarity could be caused by differences in the radial dependence of the depletion factor among cosmologies, different AGN activity, especially at high $z$ or by the cosmology dependence of the gas fraction seen at high redshift that we highlighted in Section.~\ref{sec:evolution_gas_star_fraction}. We leave the clear identification of the cause of this phenomena for future work.

Overall, our results indicate that DE induces per cent-level modifications to the $Y_{500}$--$M_{500}$ scaling relation at the low-mass end, where baryonic processes can significantly affect the relation and contribute to its scatter. This highlights a potential degeneracy between cosmological effects and baryonic physics, but we emphasize that the biggest uncertainties would more likely arise from the modelling of the baryonic physics rather than the dependence in cosmology, the latter being very small.

\begin{table}[t]
    \centering
    \begin{tabular}{cccc}
    \hline
       &  $\wCM=-0.8$ & $\wCM=-1.0$ & $\wCM=-1.2$\\
         \hline
    $A$ & $-23.95\pm0.18$ & $-24.06\pm0.18$ & $-24.14\pm0.16$\\
    $\alpha$ &$1.737\pm0.012$ & $1.744\pm0.013$ & $1.750\pm0.011$\\
    \hline
    \end{tabular}
    \caption{Parameters of the power law fit of the relation $E^{-2/3}(z) [Y_{500}/\text{kpc}^2]=10^{A}M_{500}^{\alpha}$ for the 3 cosmologies explored in this work \label{tab:fit_SZ}}
\end{table}

\subsection{X-ray luminosity}
To quantify the impact of DE on the X-ray emission of galaxy clusters, we compute the X-ray luminosity, $L_{X,500}$, within $r_{500}$ for each \textsc{adeline} cluster at every simulation snapshot. The gas emissivity is evaluated for each gas cell using the tabulated APEC cooling functions \citep[][]{Smith_2001, Foster_2012}, through the \texttt{pyxsim} \citep{ZuHone2016} package within the \texttt{yt} framework \citep{Turk_2011}. We then calculate the X-ray luminosity in the radial range $0.15\,r_{500}<|\boldsymbol{x}|<r_{500}$ as
\begin{equation}
L_{X,500} = \int_{0.15\,r_{500}<|\boldsymbol{x}|<r_{500}}
\Lambda_{X}\left[T(\boldsymbol{x},Z(\boldsymbol{x})\right]n_e(\boldsymbol{x}) n_H(\boldsymbol{x}),\mathrm{d}^3\boldsymbol{x},
\end{equation}
where $\Lambda_X(T,Z)$ is the temperature- and metallicity-dependent APEC emissivity (cooling function), while $n_e$ and $n_H$ are the electron and hydrogen number densities, respectively.

\begin{figure}
    \centering
    \includegraphics[width=1.0\linewidth]{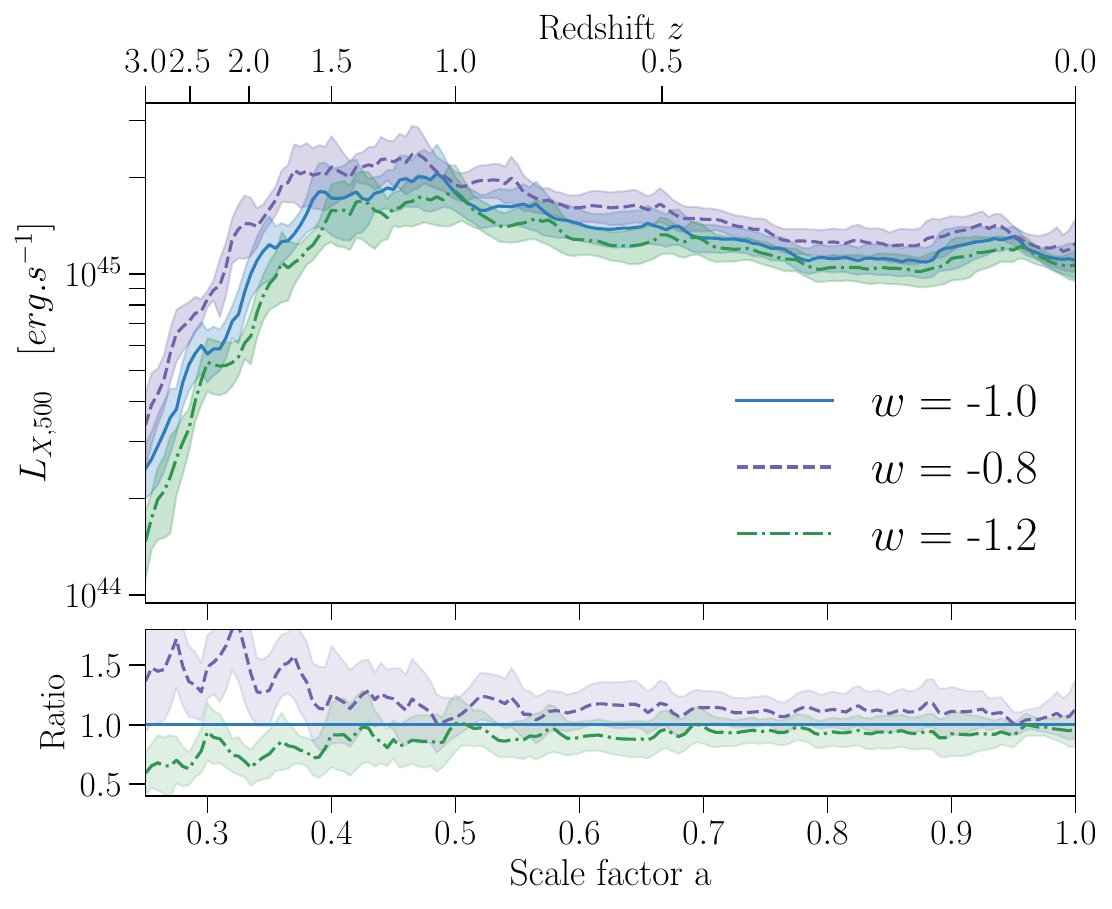}
    \caption{Redshift evolution of the average X-ray luminosity $L_{X,500}$ of the \textsc{adeline} clusters for the $\Lambda$CDM (solid blue line), quintessence (dashed purple line) and phantom (dash-dotted green line) models. The shaded area corresponds to the scatter around the mean.}
    \label{fig:LX_vs_scale_factor}
\end{figure}

To avoid strong X-ray variability usually caused by the gas dynamics in the core of clusters (cool-core / non-cool dichotomy and AGN feedback), we exclude the central region within $0.15\,r_{500}$ when computing $L_{X,500}$ \citep[a common practice in observations, see e.g][]{Pratt2009,Pratt2022}, and integrate the X-ray emissivity over the $0.1$–$2$ keV energy band. Fig.~\ref{fig:LX_vs_scale_factor} shows the redshift evolution of the average $L_{X,500}$ for the \textsc{adeline} clusters in the three DE cosmologies. At high redshift ($z>1$), we find pronounced differences among the models: quintessence clusters exhibit an X-ray luminosity excess of approximately $50\%$, whereas phantom clusters are about $25\%$ less luminous than their $\Lambda$CDM counterparts. These differences become less pronounced at lower redshift ($z<1$), but remain significant, with luminosity enhancements and reductions of approximately $15\%$ and $10\%$ for quintessence and phantom clusters, respectively, relative to $\Lambda$CDM. As for the integrated Compton parameter, these trends follow the previously discussed differences in cluster mass and gas density. More massive clusters are expected to be more X-ray luminous because their deeper gravitational potential wells lead to greater compression and heating of the intra-cluster gas, thereby increasing its density and temperature.

\begin{figure}
    \centering
    \includegraphics[width=1.0\linewidth]{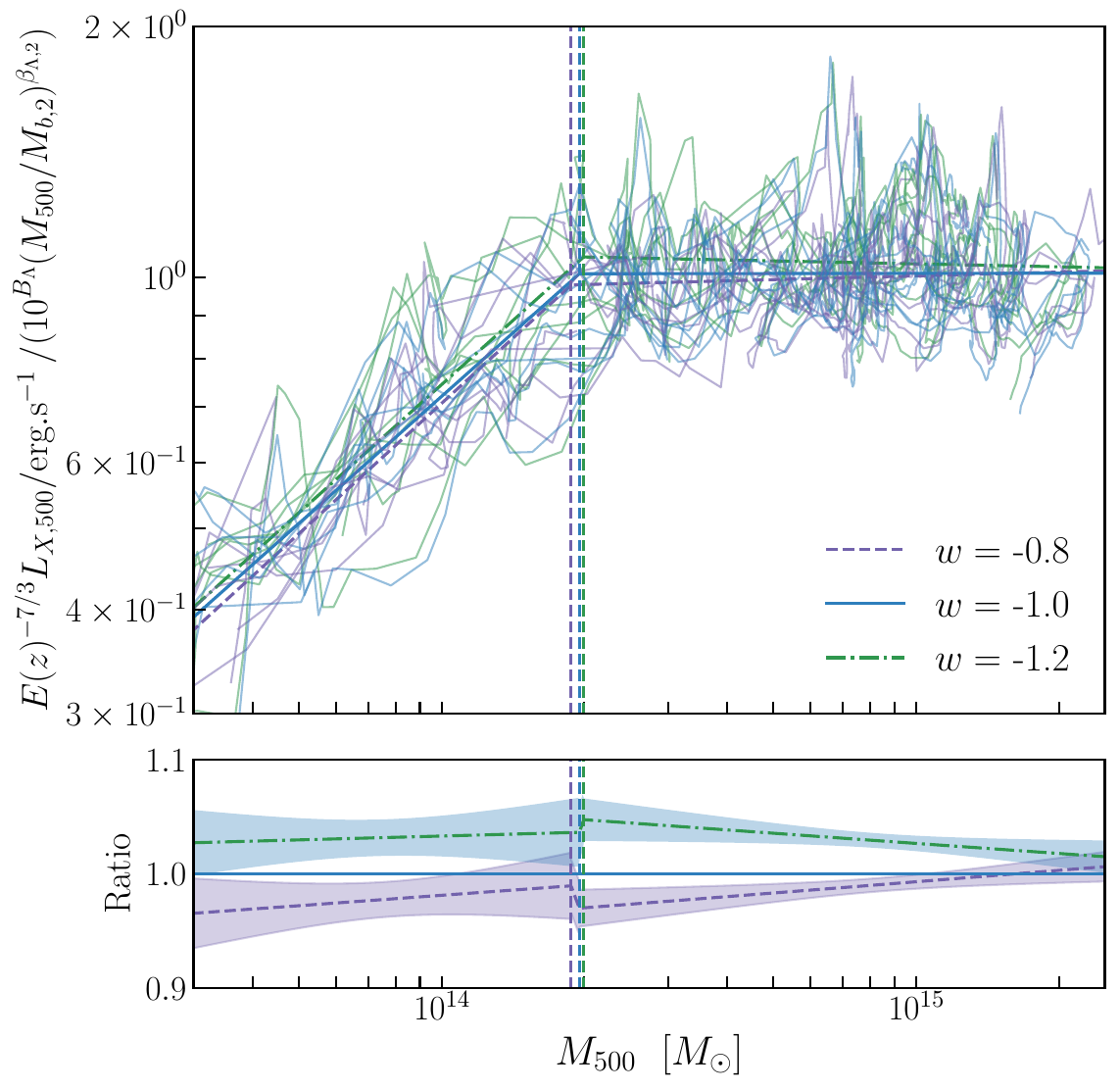}
    \caption{Evolution of the \textsc{adeline} clusters along the $L_{X,500}$-$M_{500}$ scaling relation for quintessence-like (dashed purple) line, $\Lambda$CDM (solid blue line) and phantom-like (dash-dotted green line) clusters as well as the broken power-law fits for each cosmological model. 
    The vertical dotted lines represent the mass $M_b$ at which the break between the two scaling regimes occur for each DE model.
    For clarity, we normalize the y-axis by the $\Lambda$CDM fit in the high mass range: $10^{B_{\Lambda}}(M_{500}/M_{b,2})^{\beta_{\Lambda}}$. The bottom panel shows the ratios of the power law fits with respect to the $\Lambda$CDM one.}
    \label{fig:LX_vs_M500}
\end{figure}

Similarly to the $Y_{500}$--$M_{500}$ relation, in Fig.~\ref{fig:LX_vs_M500}, we plot the evolution of the \textsc{adeline} clusters along the $L_{X,500}$--$M_{500}$ scaling relation. For each cosmology, we fit the X-ray luminosities using a broken power law to account for the different scaling behaviours in the group and cluster mass regimes. The adopted relation is
\begin{equation}
\begin{aligned}
\label{eq:broken_law_TX}
E^{-7/3}(z)\frac{L_{X,500}}{\mathrm{erg\,s^{-1}}}
&=10^{B}\left(\frac{M_{500}}{M_b}\right)^{\beta(M_{500})},\\[6pt]
\beta(M_{500})&=
\begin{cases}
\beta_1 & M_{500}<M_b,\\
\beta_2 & M_{500}\geq M_b,
\end{cases}
\end{aligned}
\end{equation}
where $M_b$ is the characteristic mass marking the transition between the group and cluster regimes and $\beta_1$ and $\beta_2$ are the slopes of the relation in the group and cluster regimes, respectively. The best-fitting parameters for the three cosmologies are reported in Table~\ref{tab:fit_TX}.

The normalisation $B$ is slightly higher in the phantom model and lowest in the quintessence model. The break mass seem to exhibit a weak cosmological dependence, with a slightly lower value in the quintessence model, while the $\Lambda$CDM and phantom values are nearly identical. In the group regime, the slope $\beta_1$ is similar across the three cosmologies and does not follow a clear ordering across the three models. Although the $\beta_1$ values do not follow a clear ordering, in the group regime, the phantom scaling relation is systematically higher than its $\Lambda$CDM counterpart, whereas the quintessence relation lies below it. The corresponding uncertainties are larger than in the cluster regime, reflecting the limited number of systems in this mass range and their larger intrinsic scatter. Indeed, the \textsc{adeline} clusters populate the group regime mainly at high redshift, when major mergers and strong feedback events can induce substantial variations in their X-ray luminosities. They subsequently evolve rapidly towards the cluster regime, where they spend most of their time, resulting in a less well-constrained fit at low masses. 

In the cluster regime, the slopes $\beta_2$ exhibit a more coherent ordering, increasing from the phantom to the quintessence cosmology. The differences between the fitted relations are coherent and exhibit the same ordering than in the group regime: at a given mass, the phantom relation predicts a slightly higher rescaled luminosity than the $\Lambda$CDM relation, while the quintessence relation is marginally lower at intermediate masses. Near the mass break, these offsets are of the order of $+5\%$ ($-3\%$) for the quintessence (phantom) model compared to the $\Lambda$CDM reference. They progressively decrease towards higher masses, and the three relations are nearly identical around $M_{500}\approx 2\times10^{15}\,M_{\odot}$.
We highlight the fact that the unscaled $L_{X,500}-M_{500}$ relation exhibits an excess (lack) of X-ray luminosity in the quintessence (phantom) model with respect to the $\Lambda$CDM one, at a given system mass. When including the self-similar factor $E(z)^{-7/3}$ as in Fig~\ref{fig:LX_vs_M500}, the ordering flips and the scaling relation of the phantom model becomes greater than the $\Lambda$CDM and quintessence ones. This suggests that, contrary to the case of the $Y_{500}-M_{500}$ relation, the higher (lower) X-ray emission at fixed mass associated to the change in the value of the equation of state w of the quintessence (phantom) model is actually smaller than the prediction of the self-similar scaling. We leave a detailed study of this effect to a future work, highlighting that the excision of the core of the systems when evaluating $L_{X,500}$ may play a role.

Overall, the $L_{X,500}$--$M_{500}$ relation shows a coherent cosmological dependence in both the group and cluster regimes. However, although existing, this cosmological dependence is very weak for these adopted $\wCM$ values and we may wonder about its relevance in an observational context, where uncertainties about the impact of baryonic processes, especially in groups, are high.

\begin{table}[t]
    \centering
    \begin{tabular}{cccc}
    \hline
       &  $\wCM=-0.8$ & $\wCM=-1.0$ & $\wCM=-1.2$\\
         \hline
    $B$ & $44.01\pm0.02$ & $44.05\pm 0.03$ & $44.07\pm0.02$\\
    $\beta_1$ &$1.64\pm0.02$ & $1.60\pm0.02$ & $1.62\pm0.02$\\
    $\beta_2$ &$1.11\pm0.01$ & $1.10\pm0.01$ & $1.09\pm0.01$\\
    $\log(M_b/M_{\odot})$ &$14.26\pm0.02$ & $14.29\pm0.02$ & $14.29\pm0.02$\\
    \hline
    \end{tabular}
    \caption{Parameters of the broken power law fitting function, Eq.~(\ref{eq:broken_law_TX}), of the X-ray luminosity-mass relation for the 3 cosmologies explored in this work. \label{tab:fit_TX}}
\end{table}

\section{Conclusion}\label{sec:conclusions}
The properties of galaxy clusters are shaped by the interplay between the gravitational mass assembly over cosmic time and the astrophysical processes that govern the distribution and evolution of the baryonic components. Understanding how these processes operate is therefore essential to interpreting cluster observations and using them as cosmological probes. In the context of the rapidly increasing wealth of observational data and the ongoing quest to uncover the fundamental nature of dark energy, it is particularly timely to investigate how the formation and internal properties of galaxy clusters are affected by departures from the standard $\Lambda$CDM model. 

Here, we have presented the \textsc{adeline} simulation suite, a set of high-resolution zoom-in hydrodynamical simulations designed to investigate how dark energy affects the formation and evolution of massive galaxy clusters and their baryonic properties. We have followed nine massive clusters, selected from phase-matched dark-matter-only simulations, in three DE models consisting of a reference $\Lambda$CDM cosmology best-fit to the \textit{Planck}-2018 data, and two constant $\wCM$CDM models representing quintessence ($\wCM=-0.8$) and phantom ($\wCM=-1.2$) dark energy. By keeping the present-day cosmological parameters fixed, we have constructed a controlled framework in which to isolate the effects of changing the DE equation of state on cluster assembly, internal structure, and observable properties. Our analysis follows the evolution of the clusters from $z=3$ to the present and combines the study of their mass distributions and intracluster medium (ICM) thermodynamics with an investigation of the role of baryonic processes, particularly AGN feedback.

We find that changing the dark-energy equation of state primarily affects their early mass assembly: quintessence models form earlier, while phantom models evolve later than in the reference $\Lambda$CDM cosmology. The cosmological signature is imprinted in the DM, star and gas mass distribution where differences among models are strongest at high redshift, reflecting our choice to normalise all models to the same present-day $\sigma_8$. Since their linear growth histories differ, this normalisation implies different initial fluctuation amplitudes. Although the outer mass differences progressively decrease towards the present, they do not completely vanish, indicating that the non-linear phase of structure formation retains a fossil imprint of the different growth histories. Moreover, we report cosmology-driven differences in the concentration of the DM distribution, consistent with the epoch of collapse of the haloes in the three models we explored.

The response of baryonic components is more complex and depends on the interplay between gravitational assembly and astrophysical processes. In particular, the adopted AGN feedback prescription can amplify differences in central stellar content and halo concentration in certain systems, highlighting a degeneracy between cosmological effects and sub-grid physics. The thermodynamic properties of the intracluster medium also retain the imprint of DE, especially in their temperature and pressure profiles, whereas outer entropy profiles show comparatively little sensitivity. In overall, we show that DE signatures are imprinted in the mass and thermodynamics properties of galaxy clusters, despite the inclusion of a realistic treatment of the baryonic physics, strengthening the use of galaxy clusters as a cosmological probe to understand the nature of dark energy.

These differences also affect cluster observables. Significant differences among cosmologies are observed in the mean SZ and X-rays emission at a given redshift, especially at high redshift, while the low redshift dependence in DE is weaker. The impact of DE modelling on these observable is shown to be of larger amplitude than the one on the mass distribution.

Both the $Y_{500}$--$M_{500}$ and  $L_{X,500}$--$M_{500}$ scaling relations show a weak, but existing cosmological dependence, the latter being more pronounced for the mass--luminosity relation. These differences could be explained by different departures from self-similarity in the different DE models that we explore.

The simulation suite can be used to further investigate the imprint of DE on other observable properties of clusters, such as the weak lensing shear profiles, the evolution of the galaxy richness as well as the distribution of the intracluster light. We leave these analyses to future work. Overall, our results show that the impact of dark energy on cluster properties is redshift- and observable-dependent, and that its interpretation requires careful consideration of baryonic physics and feedback modelling. 
This exploratory study investigated how different values of the dark energy equation-of-state parameter, $\wCM$, affect the properties of massive galaxy clusters. The adopted values of $\wCM$, combined with the other cosmological parameters fixed to their fiducial $\Lambda$CDM values, do not constitute observationally viable cosmologies, as the remaining parameters would need to be consistently recalibrated for each value of $\wCM$ to satisfy current observational constraints. However, satisfying these constraints may require compensating changes in other cosmological parameters, potentially introducing additional effects. Quantifying their impact is essential to determine whether realistic $\wCM$CDM models can be distinguished through cluster observations and how their signatures depend on the underlying subgrid physics. This will be addressed in future work.

\begin{acknowledgements} This work was supported by the Programme National Astro of CNRS/INSU with INP and IN2P3, co-funded by CEA and CNES. FT, PSC and AMCLB thank the Ecole Doctorale Astronomie et Astrophysique d’Ile de France for funding their thesis project. FT, PSC and AMCLB acknowledge funding APR
4eedb6a7b6 from CNES. The \textsc{adeline} suite has been carried using computational resources allocated on Adastra Genoa (CINES) and Jean-Zay CSL (IDRIS) supercomputers by GENCI, through the DARI project A0190402287. The following python libraries were used for this study: \texttt{numpy},  \texttt{matplotlib}, \texttt{yt}, \texttt{pyxsim}, \texttt{scipy}, \texttt{colossus}, \texttt{astropy}. 
      
\end{acknowledgements}

\bibliographystyle{aa}
\bibliography{references}

@ARTICLE{2008ApJ...688..709T,
       author = {{Tinker}, Jeremy L. and {Kravtsov}, Andrey V. and
         {Klypin}, Anatoly and {Abazajian}, Kevork and {Warren}, Michael S. and
         {Yepes}, Gustavo and {Gottl{\"o}ber}, Stefan and {Holz}, Daniel E.},
        title = "{Toward a Halo Mass Function for Precision Cosmology: The Limits of Universality}",
      journal = {ApJ},
         year = 2008,
        month = nov,
       volume = {688},
        pages = {709-728},
          doi = {10.1086/591439},
archivePrefix = {arXiv},
       eprint = {0803.2706},
 primaryClass = {astro-ph},
       adsurl = {https://ui.adsabs.harvard.edu/abs/2008ApJ...688..709T}
}

@ARTICLE{2012MNRAS.426.2046A,
       author = {{Angulo}, Raul E. and {Springel}, Volker and
         {White}, Simon D.~M. and {Jenkins}, Adrian and {Baugh}, Carlton M. and
         {Frenk}, Carlos S.},
        title = "{Scaling relations for galaxy clusters in the Millennium-XXL simulation}",
      journal = {MNRAS},
         year = 2012,
        month = nov,
       volume = {426},
        pages = {2046-2062},
          doi = {10.1111/j.1365-2966.2012.21830.x},
archivePrefix = {arXiv},
       eprint = {1203.3216},
 primaryClass = {astro-ph.CO},
       adsurl = {https://ui.adsabs.harvard.edu/abs/2012MNRAS.426.2046A}
}

@ARTICLE{Klypin2016,
       author = {{Klypin}, Anatoly and {Yepes}, Gustavo and {Gottl{\"o}ber}, Stefan and {Prada}, Francisco and {He{\ss}}, Steffen},
        title = "{MultiDark simulations: the story of dark matter halo concentrations and density profiles}",
      journal = {\mnras},
         year = 2016,
        month = apr,
       volume = {457},
       number = {4},
        pages = {4340-4359},
          doi = {10.1093/mnras/stw248},
archivePrefix = {arXiv},
       eprint = {1411.4001},
 primaryClass = {astro-ph.CO},
       adsurl = {https://scixplorer.org/abs/2016MNRAS.457.4340K}
}

@article{Hirschmann2014,
    author = {Hirschmann, Michaela and Dolag, Klaus and Saro, Alexandro and Bachmann, Lisa and Borgani, Stefano and Burkert, Andreas},
    title = {Cosmological simulations of black hole growth: AGN luminosities and downsizing},
    journal = {Monthly Notices of the Royal Astronomical Society},
    volume = {442},
    number = {3},
    pages = {2304-2324},
    year = {2014},
    month = {08},
    issn = {0035-8711},
    doi = {10.1093/mnras/stu1023},
    url = {https://doi.org/10.1093/mnras/stu1023},
    eprint = {https://academic.oup.com/mnras/article-pdf/442/3/2304/3505107/stu1023.pdf},
}

@ARTICLE{McCarthy2017,
       author = {{McCarthy}, Ian G. and {Schaye}, Joop and {Bird}, Simeon and {Le Brun}, Amandine M.~C.},
        title = "{The BAHAMAS project: calibrated hydrodynamical simulations for large-scale structure cosmology}",
      journal = {\mnras},
         year = 2017,
        month = mar,
       volume = {465},
       number = {3},
        pages = {2936-2965},
          doi = {10.1093/mnras/stw2792},
archivePrefix = {arXiv},
       eprint = {1603.02702},
 primaryClass = {astro-ph.CO},
       adsurl = {https://scixplorer.org/abs/2017MNRAS.465.2936M}
}

@article{Schaye2023,
    author = {Schaye, Joop and Kugel, Roi and Schaller, Matthieu and Helly, John C and Braspenning, Joey and Elbers, Willem and McCarthy, Ian G and van Daalen, Marcel P and Vandenbroucke, Bert and Frenk, Carlos S and Kwan, Juliana and Salcido, Jaime and Bahé, Yannick M and Borrow, Josh and Chaikin, Evgenii and Hahn, Oliver and Huško, Filip and Jenkins, Adrian and Lacey, Cedric G and Nobels, Folkert S J},
    title = {The FLAMINGO project: cosmological hydrodynamical simulations for large-scale structure and galaxy cluster surveys},
    journal = {\mnras},
    volume = {526},
    number = {4},
    pages = {4978-5020},
    year = {2023},
    month = {12},
    issn = {0035-8711},
    doi = {10.1093/mnras/stad2419},
    url = {https://doi.org/10.1093/mnras/stad2419},
    eprint = {https://academic.oup.com/mnras/article-pdf/526/4/4978/52313196/stad2419.pdf},
}

@ARTICLE{Mummery2017,
       author = {{Mummery}, Benjamin O. and {McCarthy}, Ian G. and {Bird}, Simeon and {Schaye}, Joop},
        title = "{The separate and combined effects of baryon physics and neutrino free streaming on large-scale structure}",
      journal = {\mnras},
         year = 2017,
        month = oct,
       volume = {471},
       number = {1},
        pages = {227-242},
          doi = {10.1093/mnras/stx1469},
archivePrefix = {arXiv},
       eprint = {1702.02064},
 primaryClass = {astro-ph.CO},
       adsurl = {https://scixplorer.org/abs/2017MNRAS.471..227M}
}

@article{Dolag2025,
  author  = {Dolag, K. and Remus, R.-S. and Valenzuela, L. M. and others},
  title   = {Encyclopedia {Magneticum}: Scaling Relations from Cosmic Dawn to Present Day},
  journal = {A\&A, accepted [arXiv:2504.01061]},
  year    = {2025}
}

@ARTICLE{Barnes2017,
       author = {{Barnes}, David J. and {Kay}, Scott T. and {Bah{\'e}}, Yannick M. and {Dalla Vecchia}, Claudio and {McCarthy}, Ian G. and {Schaye}, Joop and {Bower}, Richard G. and {Jenkins}, Adrian and {Thomas}, Peter A. and {Schaller}, Matthieu and et al.},
        title = "{The Cluster-EAGLE project: global properties of simulated clusters with resolved galaxies}",
      journal = {\mnras},
         year = 2017,
        month = oct,
       volume = {471},
       number = {1},
        pages = {1088-1106},
          doi = {10.1093/mnras/stx1647},
archivePrefix = {arXiv},
       eprint = {1703.10907},
 primaryClass = {astro-ph.GA},
       adsurl = {https://scixplorer.org/abs/2017MNRAS.471.1088B}
}

@article{Henden2018,
    author = {Henden, Nicholas A and Puchwein, Ewald and Shen, Sijing and Sijacki, Debora},
    title = {The FABLE simulations: a feedback model for galaxies, groups, and clusters},
    journal = {\mnras},
    volume = {479},
    number = {4},
    pages = {5385-5412},
    year = {2018},
    month = {10},
    issn = {0035-8711},
    doi = {10.1093/mnras/sty1780},
    url = {https://doi.org/10.1093/mnras/sty1780},
    eprint = {https://academic.oup.com/mnras/article-pdf/479/4/5385/25218425/sty1780.pdf},
}

@article{Cui2018,
    author = {Cui, Weiguang and Knebe, Alexander and Yepes, Gustavo and Pearce, Frazer and Power, Chris and Dave, Romeel and Arth, Alexander and Borgani, Stefano and Dolag, Klaus and Elahi, Pascal and Mostoghiu, Robert and Murante, Giuseppe and Rasia, Elena and Stoppacher, Doris and Vega-Ferrero, Jesus and Wang, Yang and Yang, Xiaohu and Benson, Andrew and Cora, Sofía A and Croton, Darren J and Sinha, Manodeep and Stevens, Adam R H and Vega-Martínez, Cristian A and Arthur, Jake and Baldi, Anna S and Cañas, Rodrigo and Cialone, Giammarco and Cunnama, Daniel and De Petris, Marco and Durando, Giacomo and Ettori, Stefano and Gottlöber, Stefan and Nuza, Sebastián E and Old, Lyndsay J and Pilipenko, Sergey and Sorce, Jenny G and Welker, Charlotte},
    title = {The Three Hundred project: a large catalogue of theoretically modelled galaxy clusters for cosmological and astrophysical applications},
    journal = {\mnras},
    volume = {480},
    number = {3},
    pages = {2898-2915},
    year = {2018},
    month = {11},
    issn = {0035-8711},
    doi = {10.1093/mnras/sty2111},
    url = {https://doi.org/10.1093/mnras/sty2111},
    eprint = {https://academic.oup.com/mnras/article-pdf/480/3/2898/25500565/sty2111.pdf},
}

@article{Cui2022,
    author = {Cui, Weiguang and Dave, Romeel and Knebe, Alexander and Rasia, Elena and Gray, Meghan and Pearce, Frazer and Power, Chris and Yepes, Gustavo and Anbajagane, Dhayaa and Ceverino, Daniel and Contreras-Santos, Ana and de Andres, Daniel and De Petris, Marco and Ettori, Stefano and Haggar, Roan and Li, Qingyang and Wang, Yang and Yang, Xiaohu and Borgani, Stefano and Dolag, Klaus and Zu, Ying and Kuchner, Ulrike and Cañas, Rodrigo and Ferragamo, Antonio and Gianfagna, Giulia},
    title = {The Three Hundred project: The gizmo-simba run},
    journal = {\mnras},
    volume = {514},
    number = {1},
    pages = {977-996},
    year = {2022},
    month = {07},
    issn = {0035-8711},
    doi = {10.1093/mnras/stac1402},
    url = {https://doi.org/10.1093/mnras/stac1402},
    eprint = {https://academic.oup.com/mnras/article-pdf/514/1/977/43984919/stac1402.pdf},
}

@article{Dolag_2004,
   title={Numerical study of halo concentrations in dark-energy cosmologies},
   volume={416},
   ISSN={1432-0746},
   url={http://dx.doi.org/10.1051/0004-6361:20031757},
   DOI={10.1051/0004-6361:20031757},
   number={3},
   journal={A\&A},
   publisher={EDP Sciences},
   author={Dolag, K. and Bartelmann, M. and Perrotta, F. and Baccigalupi, C. and Moscardini, L. and Meneghetti, M. and Tormen, G.},
   year={2004},
   month=Mar, pages={853–864} }

@article{Klypin_2003,
   title={Halo Properties in Models with Dynamical Dark Energy},
   volume={599},
   ISSN={1538-4357},
   url={http://dx.doi.org/10.1086/379237},
   DOI={10.1086/379237},
   number={1},
   journal={\apj},
   publisher={American Astronomical Society},
   author={Klypin, A. and Macci\'o, A. V. and Mainini, R. and Bonometto, S. A.},
   year={2003},
   month=Dec, pages={31–37} }

@article{Kuhlen_2005,
    author = {Kuhlen, Michael and Strigari, Louis E. and Zentner, Andrew R. and Bullock, James S. and Primack, Joel R.},
    title = {Dark energy and dark matter haloes},
    journal = {\mnras},
    volume = {357},
    number = {1},
    pages = {387-400},
    year = {2005},
    month = {02},
    issn = {0035-8711},
    doi = {10.1111/j.1365-2966.2005.08663.x},
    url = {https://doi.org/10.1111/j.1365-2966.2005.08663.x},
    eprint = {https://academic.oup.com/mnras/article-pdf/357/1/387/3500781/357-1-387.pdf},
}

@ARTICLE{De_Boni_2011,
       author = {{De Boni}, C. and {Dolag}, K. and {Ettori}, S. and {Moscardini}, L. and {Pettorino}, V. and {Baccigalupi}, C.},
        title = "{Hydrodynamical simulations of galaxy clusters in dark energy cosmologies - I. General properties}",
      journal = {\mnras},
         year = 2011,
        month = aug,
       volume = {415},
       number = {3},
        pages = {2758-2772},
          doi = {10.1111/j.1365-2966.2011.18894.x},
archivePrefix = {arXiv},
       eprint = {1008.5376},
 primaryClass = {astro-ph.CO},
       adsurl = {https://ui.adsabs.harvard.edu/abs/2011MNRAS.415.2758D}
}

@ARTICLE{De_Boni_2012,
       author = {{De Boni}, C. and {Ettori}, S. and {Dolag}, K. and {Moscardini}, L.},
        title = "{Hydrodynamical simulations of galaxy clusters in dark energy cosmologies - II. c-M relation}",
      journal = {\mnras},
         year = 2013,
        month = feb,
       volume = {428},
       number = {4},
        pages = {2921-2938},
          doi = {10.1093/mnras/sts235},
archivePrefix = {arXiv},
       eprint = {1205.3163},
 primaryClass = {astro-ph.CO},
       adsurl = {https://ui.adsabs.harvard.edu/abs/2013MNRAS.428.2921D}
}

@ARTICLE{Maksimova_2021,
       author = {{Maksimova}, Nina A. and {Garrison}, Lehman H. and {Eisenstein}, Daniel J. and {Hadzhiyska}, Boryana and {Bose}, Sownak and {Satterthwaite}, Thomas P.},
        title = "{ABACUSSUMMIT: a massive set of high-accuracy, high-resolution N-body simulations}",
      journal = {\mnras},
         year = 2021,
        month = dec,
       volume = {508},
       number = {3},
        pages = {4017-4037},
          doi = {10.1093/mnras/stab2484},
archivePrefix = {arXiv},
       eprint = {2110.11398},
 primaryClass = {astro-ph.CO},
       adsurl = {https://ui.adsabs.harvard.edu/abs/2021MNRAS.508.4017M}
}

@article{Rasera_2022,
   title={The RayGalGroupSims cosmological simulation suite for the study of relativistic effects: An application to lensing-matter clustering statistics},
   volume={661},
   ISSN={1432-0746},
   url={http://dx.doi.org/10.1051/0004-6361/202141908},
   DOI={10.1051/0004-6361/202141908},
   journal={A\&A},
   publisher={EDP Sciences},
   author={Rasera, Y. and Breton, M.-A. and Corasaniti, P.-S. and Allingham, J. and Roy, F. and Reverdy, V. and Pellegrin, T. and Saga, S. and Taruya, A. and Agarwal, S. and Anselmi, S.},
   year={2022},
   month=May, pages={A90} }

@ARTICLE{Moran_2022,
       author = {{Moran}, Kelly R. and {Heitmann}, Katrin and {Lawrence}, Earl and {Habib}, Salman and {Bingham}, Derek and {Upadhye}, Amol and {Kwan}, Juliana and {Higdon}, David and {Payne}, Richard},
        title = "{The Mira-Titan Universe - IV. High-precision power spectrum emulation}",
      journal = {\mnras},
         year = 2023,
        month = apr,
       volume = {520},
       number = {3},
        pages = {3443-3458},
          doi = {10.1093/mnras/stac3452},
archivePrefix = {arXiv},
       eprint = {2207.12345},
 primaryClass = {astro-ph.CO},
       adsurl = {https://ui.adsabs.harvard.edu/abs/2023MNRAS.520.3443M}
}

@ARTICLE{Booth_Shaye_2009,
       author = {{Booth}, C.~M. and {Schaye}, Joop},
        title = "{Cosmological simulations of the growth of supermassive black holes and feedback from active galactic nuclei: method and tests}",
      journal = {\mnras},
         year = 2009,
        month = sep,
       volume = {398},
       number = {1},
        pages = {53-74},
          doi = {10.1111/j.1365-2966.2009.15043.x},
archivePrefix = {arXiv},
       eprint = {0904.2572},
 primaryClass = {astro-ph.CO},
       adsurl = {https://ui.adsabs.harvard.edu/abs/2009MNRAS.398...53B}
}

@ARTICLE{Dubois_2012,
       author = {{Dubois}, Yohan and {Devriendt}, Julien and {Slyz}, Adrianne and {Teyssier}, Romain},
        title = "{Self-regulated growth of supermassive black holes by a dual jet-heating active galactic nucleus feedback mechanism: methods, tests and implications for cosmological simulations}",
      journal = {\mnras},
         year = 2012,
        month = mar,
       volume = {420},
       number = {3},
        pages = {2662-2683},
          doi = {10.1111/j.1365-2966.2011.20236.x},
archivePrefix = {arXiv},
       eprint = {1108.0110},
 primaryClass = {astro-ph.CO},
       adsurl = {https://ui.adsabs.harvard.edu/abs/2012MNRAS.420.2662D}
}

@ARTICLE{2025MNRAS.544...67A,
       author = {{Aljamal}, Eddie and {Evrard}, August E. and {Farahi}, Arya and {Pillepich}, Annalisa and {Nelson}, Dylan and {Schaye}, Joop and {Schaller}, Matthieu and {Braspenning}, Joey},
        title = "{Mass proxy quality of massive halo properties in the ILLUSTRISTNG and FLAMINGO simulations: I. Hot gas}",
      journal = {\mnras},
         year = 2025,
        month = nov,
       volume = {544},
       number = {1},
        pages = {67-94},
          doi = {10.1093/mnras/staf1665},
archivePrefix = {arXiv},
       eprint = {2507.05176},
 primaryClass = {astro-ph.GA},
       adsurl = {https://scixplorer.org/abs/2025MNRAS.544...67A}
}

@ARTICLE{2021Univ....7..142E,
       author = {{Eckert}, Dominique and {Gaspari}, Massimo and {Gastaldello}, Fabio and {Le Brun}, Amandine M.~C. and {O'Sullivan}, Ewan},
        title = "{Feedback from Active Galactic Nuclei in Galaxy Groups}",
      journal = {Universe},
         year = 2021,
        month = may,
       volume = {7},
       number = {5},
          eid = {142},
        pages = {142},
          doi = {10.3390/universe7050142},
archivePrefix = {arXiv},
       eprint = {2106.13259},
 primaryClass = {astro-ph.GA},
       adsurl = {https://scixplorer.org/abs/2021Univ....7..142E}
}

@ARTICLE{2012AdAst2012E...6G,
       author = {{Gitti}, Myriam and {Brighenti}, Fabrizio and {McNamara}, Brian R.},
        title = "{Evidence for AGN Feedback in Galaxy Clusters and Groups}",
      journal = {Advances in Astronomy},
         year = 2012,
        month = jan,
       volume = {2012},
          eid = {950641},
        pages = {950641},
          doi = {10.1155/2012/950641},
archivePrefix = {arXiv},
       eprint = {1109.3334},
 primaryClass = {astro-ph.CO},
       adsurl = {https://scixplorer.org/abs/2012AdAst2012E...6G}
}

@ARTICLE{2012ARA&A..50..455F,
       author = {{Fabian}, A.~C.},
        title = "{Observational Evidence of Active Galactic Nuclei Feedback}",
      journal = {\araa},
         year = 2012,
        month = sep,
       volume = {50},
        pages = {455-489},
          doi = {10.1146/annurev-astro-081811-125521},
archivePrefix = {arXiv},
       eprint = {1204.4114},
 primaryClass = {astro-ph.CO},
       adsurl = {https://scixplorer.org/abs/2012ARA&A..50..455F}
}

@ARTICLE{2017MNRAS.466.4442L,
       author = {{Le Brun}, Amandine M.~C. and {McCarthy}, Ian G. and {Schaye}, Joop and {Ponman}, Trevor J.},
        title = "{The scatter and evolution of the global hot gas properties of simulated galaxy cluster populations}",
      journal = {\mnras},
         year = 2017,
        month = apr,
       volume = {466},
       number = {4},
        pages = {4442-4469},
          doi = {10.1093/mnras/stw3361},
archivePrefix = {arXiv},
       eprint = {1606.04545},
 primaryClass = {astro-ph.CO},
       adsurl = {https://scixplorer.org/abs/2017MNRAS.466.4442L}
}

@ARTICLE{LeBrun_2014,
       author = {{Le Brun}, Amandine M.~C. and {McCarthy}, Ian G. and {Schaye}, Joop and {Ponman}, Trevor J.},
        title = "{Towards a realistic population of simulated galaxy groups and clusters}",
      journal = {\mnras},
         year = 2014,
        month = jun,
       volume = {441},
       number = {2},
        pages = {1270-1290},
          doi = {10.1093/mnras/stu608},
archivePrefix = {arXiv},
       eprint = {1312.5462},
 primaryClass = {astro-ph.CO},
       adsurl = {https://ui.adsabs.harvard.edu/abs/2014MNRAS.441.1270L}
}

@article{Pellissier2023,
    author = {Pellissier, Alisson and Hahn, Oliver and Ferrari, Chiara},
    title = {Rhapsody-C simulations – anisotropic thermal conduction, black hole physics, and the robustness of massive galaxy cluster scaling relations},
    journal = {\mnras},
    volume = {522},
    number = {1},
    pages = {721-749},
    year = {2023},
    month = {06},
    issn = {0035-8711},
    doi = {10.1093/mnras/stad888},
    url = {https://doi.org/10.1093/mnras/stad888},
    eprint = {https://academic.oup.com/mnras/article-pdf/522/1/721/49994756/stad888.pdf},
}

@ARTICLE{Lukic_2007,
       author = {{Luki{\'c}}, Zarija and {Heitmann}, Katrin and {Habib}, Salman and {Bashinsky}, Sergei and {Ricker}, Paul M.},
        title = "{The Halo Mass Function: High-Redshift Evolution and Universality}",
      journal = {\apj},
         year = 2007,
        month = dec,
       volume = {671},
       number = {2},
        pages = {1160-1181},
          doi = {10.1086/523083},
archivePrefix = {arXiv},
       eprint = {astro-ph/0702360},
 primaryClass = {astro-ph},
       adsurl = {https://ui.adsabs.harvard.edu/abs/2007ApJ...671.1160L}
}

@ARTICLE{Teyssier_2002,
       author = {{Teyssier}, R.},
        title = "{Cosmological hydrodynamics with adaptive mesh refinement. A new high resolution code called RAMSES}",
      journal = {\aap},
         year = 2002,
        month = apr,
       volume = {385},
        pages = {337-364},
          doi = {10.1051/0004-6361:20011817},
archivePrefix = {arXiv},
       eprint = {astro-ph/0111367},
 primaryClass = {astro-ph},
       adsurl = {https://scixplorer.org/abs/2002A&A...385..337T}
}

@ARTICLE{Planck_2020,
       author = {{Planck Collaboration} and {Aghanim}, N. and {Akrami}, Y. and {Ashdown}, M. and {Aumont}, J. and {Baccigalupi}, C. and {Ballardini}, M. and {Banday}, A.~J. and {Barreiro}, R.~B. and {Bartolo}, N. and {Basak}, S. and {Battye}, R. and {Benabed}, K. and {Bernard}, J.-P. and {Bersanelli}, M. and {Bielewicz}, P. and {Bock}, J.~J. and {Bond}, J.~R. and {Borrill}, J. and {Bouchet}, F.~R. and {Boulanger}, F. and {Bucher}, M. and {Burigana}, C. and {Butler}, R.~C. and {Calabrese}, E. and {Cardoso}, J.-F. and {Carron}, J. and {Challinor}, A. and {Chiang}, H.~C. and {Chluba}, J. and {Colombo}, L.~P.~L. and {Combet}, C. and {Contreras}, D. and {Crill}, B.~P. and {Cuttaia}, F. and {de Bernardis}, P. and {de Zotti}, G. and {Delabrouille}, J. and {Delouis}, J.-M. and {Di Valentino}, E. and {Diego}, J.~M. and {Dor{\'e}}, O. and {Douspis}, M. and {Ducout}, A. and {Dupac}, X. and {Dusini}, S. and {Efstathiou}, G. and {Elsner}, F. and {En{\ss}lin}, T.~A. and {Eriksen}, H.~K. and {Fantaye}, Y. and {Farhang}, M. and {Fergusson}, J. and {Fernandez-Cobos}, R. and {Finelli}, F. and {Forastieri}, F. and {Frailis}, M. and {Fraisse}, A.~A. and {Franceschi}, E. and {Frolov}, A. and {Galeotta}, S. and {Galli}, S. and {Ganga}, K. and {G{\'e}nova-Santos}, R.~T. and {Gerbino}, M. and {Ghosh}, T. and {Gonz{\'a}lez-Nuevo}, J. and {G{\'o}rski}, K.~M. and {Gratton}, S. and {Gruppuso}, A. and {Gudmundsson}, J.~E. and {Hamann}, J. and {Handley}, W. and {Hansen}, F.~K. and {Herranz}, D. and {Hildebrandt}, S.~R. and {Hivon}, E. and {Huang}, Z. and {Jaffe}, A.~H. and {Jones}, W.~C. and {Karakci}, A. and {Keih{\"a}nen}, E. and {Keskitalo}, R. and {Kiiveri}, K. and {Kim}, J. and {Kisner}, T.~S. and {Knox}, L. and {Krachmalnicoff}, N. and {Kunz}, M. and {Kurki-Suonio}, H. and {Lagache}, G. and {Lamarre}, J.-M. and {Lasenby}, A. and {Lattanzi}, M. and {Lawrence}, C.~R. and {Le Jeune}, M. and {Lemos}, P. and {Lesgourgues}, J. and {Levrier}, F. and {Lewis}, A. and {Liguori}, M. and {Lilje}, P.~B. and {Lilley}, M. and {Lindholm}, V. and {L{\'o}pez-Caniego}, M. and {Lubin}, P.~M. and {Ma}, Y.-Z. and {Mac{\'\i}as-P{\'e}rez}, J.~F. and {Maggio}, G. and {Maino}, D. and {Mandolesi}, N. and {Mangilli}, A. and {Marcos-Caballero}, A. and {Maris}, M. and {Martin}, P.~G. and {Martinelli}, M. and {Mart{\'\i}nez-Gonz{\'a}lez}, E. and {Matarrese}, S. and {Mauri}, N. and {McEwen}, J.~D. and {Meinhold}, P.~R. and {Melchiorri}, A. and {Mennella}, A. and {Migliaccio}, M. and {Millea}, M. and {Mitra}, S. and {Miville-Desch{\^e}nes}, M.-A. and {Molinari}, D. and {Montier}, L. and {Morgante}, G. and {Moss}, A. and {Natoli}, P. and {N{\o}rgaard-Nielsen}, H.~U. and {Pagano}, L. and {Paoletti}, D. and {Partridge}, B. and {Patanchon}, G. and {Peiris}, H.~V. and {Perrotta}, F. and {Pettorino}, V. and {Piacentini}, F. and {Polastri}, L. and {Polenta}, G. and {Puget}, J.-L. and {Rachen}, J.~P. and {Reinecke}, M. and {Remazeilles}, M. and {Renzi}, A. and {Rocha}, G. and {Rosset}, C. and {Roudier}, G. and {Rubi{\~n}o-Mart{\'\i}n}, J.~A. and {Ruiz-Granados}, B. and {Salvati}, L. and {Sandri}, M. and {Savelainen}, M. and {Scott}, D. and {Shellard}, E.~P.~S. and {Sirignano}, C. and {Sirri}, G. and {Spencer}, L.~D. and {Sunyaev}, R. and {Suur-Uski}, A.-S. and {Tauber}, J.~A. and {Tavagnacco}, D. and {Tenti}, M. and {Toffolatti}, L. and {Tomasi}, M. and {Trombetti}, T. and {Valenziano}, L. and {Valiviita}, J. and {Van Tent}, B. and {Vibert}, L. and {Vielva}, P. and {Villa}, F. and {Vittorio}, N. and {Wandelt}, B.~D. and {Wehus}, I.~K. and {White}, M. and {White}, S.~D.~M. and {Zacchei}, A. and {Zonca}, A.},
        title = "{Planck 2018 results. VI. Cosmological parameters}",
      journal = {\aap},
         year = 2020,
        month = sep,
       volume = {641},
          eid = {A6},
        pages = {A6},
          doi = {10.1051/0004-6361/201833910},
archivePrefix = {arXiv},
       eprint = {1807.06209},
 primaryClass = {astro-ph.CO},
       adsurl = {https://ui.adsabs.harvard.edu/abs/2020A&A...641A...6P}
}

@article{NFW_1997,
   title={A Universal Density Profile from Hierarchical Clustering},
   volume={490},
   ISSN={1538-4357},
   url={http://dx.doi.org/10.1086/304888},
   DOI={10.1086/304888},
   number={2},
   journal={\apj},
   publisher={American Astronomical Society},
   author={Navarro, Julio F. and Frenk, Carlos S. and White, Simon D. M.},
   year={1997},
   month=Dec, pages={493–508} }

@ARTICLE{2011JCoPh.230.4756G,
       author = {{Guillet}, Thomas and {Teyssier}, Romain},
        title = "{A simple multigrid scheme for solving the Poisson equation with arbitrary domain boundaries}",
      journal = {Journal of Computational Physics},
         year = 2011,
        month = jun,
       volume = {230},
       number = {12},
        pages = {4756-4771},
          doi = {10.1016/j.jcp.2011.02.044},
archivePrefix = {arXiv},
       eprint = {1104.1703},
 primaryClass = {physics.comp-ph},
       adsurl = {https://ui.adsabs.harvard.edu/abs/2011JCoPh.230.4756G}
}

@ARTICLE{2011MNRAS.415.2101H,
       author = {{Hahn}, Oliver and {Abel}, Tom},
        title = "{Multi-scale initial conditions for cosmological simulations}",
      journal = {\mnras},
         year = 2011,
        month = aug,
       volume = {415},
       number = {3},
        pages = {2101-2121},
          doi = {10.1111/j.1365-2966.2011.18820.x},
archivePrefix = {arXiv},
       eprint = {1103.6031},
 primaryClass = {astro-ph.CO},
       adsurl = {https://ui.adsabs.harvard.edu/abs/2011MNRAS.415.2101H}
}

@ARTICLE{Dubois_2014,
       author = {{Dubois}, Y. and {Pichon}, C. and {Welker}, C. and {Le Borgne}, D. and {Devriendt}, J. and {Laigle}, C. and {Codis}, S. and {Pogosyan}, D. and {Arnouts}, S. and {Benabed}, K. and {Bertin}, E. and {Blaizot}, J. and {Bouchet}, F. and {Cardoso}, J.-F. and {Colombi}, S. and {de Lapparent}, V. and {Desjacques}, V. and {Gavazzi}, R. and {Kassin}, S. and {Kimm}, T. and {McCracken}, H. and {Milliard}, B. and {Peirani}, S. and {Prunet}, S. and {Rouberol}, S. and {Silk}, J. and {Slyz}, A. and {Sousbie}, T. and {Teyssier}, R. and {Tresse}, L. and {Treyer}, M. and {Vibert}, D. and {Volonteri}, M.},
        title = "{Dancing in the dark: galactic properties trace spin swings along the cosmic web}",
      journal = {\mnras},
         year = 2014,
        month = oct,
       volume = {444},
       number = {2},
        pages = {1453-1468},
          doi = {10.1093/mnras/stu1227},
archivePrefix = {arXiv},
       eprint = {1402.1165},
 primaryClass = {astro-ph.CO},
       adsurl = {https://ui.adsabs.harvard.edu/abs/2014MNRAS.444.1453D}
}

@ARTICLE{Hahn_2017,
       author = {{Hahn}, Oliver and {Martizzi}, Davide and {Wu}, Hao-Yi and {Evrard}, August E. and {Teyssier}, Romain and {Wechsler}, Risa H.},
        title = "{rhapsody-g simulations - I. The cool cores, hot gas and stellar content of massive galaxy clusters}",
      journal = {\mnras},
         year = 2017,
        month = sep,
       volume = {470},
       number = {1},
        pages = {166-186},
          doi = {10.1093/mnras/stx001},
archivePrefix = {arXiv},
       eprint = {1509.04289},
 primaryClass = {astro-ph.CO},
       adsurl = {https://ui.adsabs.harvard.edu/abs/2017MNRAS.470..166H}
}

@ARTICLE{Behroozi_2013,
       author = {{Behroozi}, Peter S. and {Wechsler}, Risa H. and {Wu}, Hao-Yi},
        title = "{The ROCKSTAR Phase-space Temporal Halo Finder and the Velocity Offsets of Cluster Cores}",
      journal = {\apj},
         year = 2013,
        month = jan,
       volume = {762},
       number = {2},
          eid = {109},
        pages = {109},
          doi = {10.1088/0004-637X/762/2/109},
archivePrefix = {arXiv},
       eprint = {1110.4372},
 primaryClass = {astro-ph.CO},
       adsurl = {https://ui.adsabs.harvard.edu/abs/2013ApJ...762..109B}
}

@ARTICLE{Courtin_2011,
       author = {{Courtin}, J. and {Rasera}, Y. and {Alimi}, J.-M. and {Corasaniti}, P.-S. and {Boucher}, V. and {F{\"u}zfa}, A.},
        title = "{Imprints of dark energy on cosmic structure formation - II. Non-universality of the halo mass function}",
      journal = {\mnras},
         year = 2011,
        month = jan,
       volume = {410},
       number = {3},
        pages = {1911-1931},
          doi = {10.1111/j.1365-2966.2010.17573.x},
archivePrefix = {arXiv},
       eprint = {1001.3425},
 primaryClass = {astro-ph.CO},
       adsurl = {https://ui.adsabs.harvard.edu/abs/2011MNRAS.410.1911C}
}

@ARTICLE{2022MNRAS.513.4951R,
       author = {{Richardson}, T.~R.~G. and {Corasaniti}, P.-S.},
        title = "{Timing the last major merger of galaxy clusters with large halo sparsity}",
      journal = {\mnras},
         year = 2022,
        month = jul,
       volume = {513},
       number = {4},
        pages = {4951-4967},
          doi = {10.1093/mnras/stac1241},
archivePrefix = {arXiv},
       eprint = {2112.04926},
 primaryClass = {astro-ph.CO},
       adsurl = {https://ui.adsabs.harvard.edu/abs/2022MNRAS.513.4951R}
}

@ARTICLE{2016MNRAS.458.2848J,
       author = {{Jiang}, Fangzhou and {van den Bosch}, Frank C.},
        title = "{Statistics of dark matter substructure - I. Model and universal fitting functions}",
      journal = {\mnras},
         year = 2016,
        month = may,
       volume = {458},
       number = {3},
        pages = {2848-2869},
          doi = {10.1093/mnras/stw439},
       adsurl = {https://ui.adsabs.harvard.edu/abs/2016MNRAS.458.2848J}
}

@ARTICLE{1998ApJ...495...80B,
       author = {{Bryan}, Greg L. and {Norman}, Michael L.},
        title = "{Statistical Properties of X-Ray Clusters: Analytic and Numerical Comparisons}",
      journal = {\apj},
         year = 1998,
        month = mar,
       volume = {495},
       number = {1},
        pages = {80-99},
          doi = {10.1086/305262},
archivePrefix = {arXiv},
       eprint = {astro-ph/9710107},
 primaryClass = {astro-ph},
       adsurl = {https://ui.adsabs.harvard.edu/abs/1998ApJ...495...80B}
}

@ARTICLE{2011MNRAS.413.1373W,
       author = {{Wang}, J. and {Navarro}, J.~F. and {Frenk}, C.~S. and {White}, S.~D.~M. and {Springel}, V. and {Jenkins}, A. and {Helmi}, A. and {Ludlow}, A. and {Vogelsberger}, M.},
        title = "{Assembly history and structure of galactic cold dark matter haloes}",
      journal = {\mnras},
         year = 2011,
        month = may,
       volume = {413},
       number = {2},
        pages = {1373-1382},
          doi = {10.1111/j.1365-2966.2011.18220.x},
archivePrefix = {arXiv},
       eprint = {1008.5114},
 primaryClass = {astro-ph.CO},
       adsurl = {https://ui.adsabs.harvard.edu/abs/2011MNRAS.413.1373W}
}

@ARTICLE{2018A&C....25..159C,
author = {{Creasey}, P.},
        title = "{Tree-less 3d friends-of-friends using spatial hashing}",
      journal = {Astronomy and Computing},
         year = 2018,
        month = oct,
       volume = {25},
        pages = {159-167},
          doi = {10.1016/j.ascom.2018.09.010},
archivePrefix = {arXiv},
       eprint = {1805.04911},
 primaryClass = {astro-ph.CO},
       adsurl = {https://ui.adsabs.harvard.edu/abs/2018A&C....25..159C}
}

@ARTICLE{2003MNRAS.338...14P,
author = {{Power}, C. and {Navarro}, J.~F. and {Jenkins}, A. and {Frenk}, C.~S. and {White}, S.~D.~M. and {Springel}, V. and {Stadel}, J. and {Quinn}, T.},
        title = "{The inner structure of {\ensuremath{\Lambda}}CDM haloes - I. A numerical convergence study}",
      journal = {\mnras},
         year = 2003,
        month = jan,
       volume = {338},
       number = {1},
        pages = {14-34},
          doi = {10.1046/j.1365-8711.2003.05925.x},
archivePrefix = {arXiv},
       eprint = {astro-ph/0201544},
 primaryClass = {astro-ph},
       adsurl = {https://ui.adsabs.harvard.edu/abs/2003MNRAS.338...14P}
}

@ARTICLE{2019A&A...621A..40E,
       author = {{Eckert}, D. and {Ghirardini}, V. and {Ettori}, S. and {Rasia}, E. and {Biffi}, V. and {Pointecouteau}, E. and {Rossetti}, M. and {Molendi}, S. and {Vazza}, F. and {Gastaldello}, F. and {Gaspari}, M. and {De Grandi}, S. and {Ghizzardi}, S. and {Bourdin}, H. and {Tchernin}, C. and {Roncarelli}, M.},
        title = "{Non-thermal pressure support in X-COP galaxy clusters}",
      journal = {\aap},
         year = 2019,
        month = jan,
       volume = {621},
          eid = {A40},
        pages = {A40},
          doi = {10.1051/0004-6361/201833324},
archivePrefix = {arXiv},
       eprint = {1805.00034},
 primaryClass = {astro-ph.CO},
       adsurl = {https://ui.adsabs.harvard.edu/abs/2019A&A...621A..40E}
}

@ARTICLE{2002ApJ...567..716R,
       author = {{Reiprich}, Thomas H. and {B{\"o}hringer}, Hans},
        title = "{The Mass Function of an X-Ray Flux-limited Sample of Galaxy Clusters}",
      journal = {\apj},
         year = 2002,
        month = mar,
       volume = {567},
       number = {2},
        pages = {716-740},
          doi = {10.1086/338753},
archivePrefix = {arXiv},
       eprint = {astro-ph/0111285},
 primaryClass = {astro-ph},
       adsurl = {https://ui.adsabs.harvard.edu/abs/2002ApJ...567..716R}
}

@ARTICLE{2011ApJ...743...13L,
       author = {{Lagan{\'a}}, Tatiana F. and {Zhang}, Yu-Ying and {Reiprich}, Thomas H. and {Schneider}, Peter},
        title = "{XMM-Newton/Sloan Digital Sky Survey: Star Formation Efficiency in Galaxy Clusters and Constraints on the Matter-density Parameter}",
      journal = {\apj},
         year = 2011,
        month = dec,
       volume = {743},
       number = {1},
          eid = {13},
        pages = {13},
          doi = {10.1088/0004-637X/743/1/13},
archivePrefix = {arXiv},
       eprint = {1108.3678},
 primaryClass = {astro-ph.CO},
       adsurl = {https://ui.adsabs.harvard.edu/abs/2011ApJ...743...13L}
}

@article{Sunyaev1970,
  author  = {Sunyaev, R. A. and Zeldovich, Ya. B.},
  title   = {Small-scale fluctuations of relic radiation},
  journal = {Astrophysics and Space Science},
  year    = {1970},
  volume  = {7},
  number  = {1},
  pages   = {3--19},
  doi     = {10.1007/BF00653471}
}

@article{Sunyaev1972,
  author  = {Sunyaev, R. A. and Zeldovich, Ya. B.},
  title   = {The Observations of Relic Radiation as a Test of the Nature of X-Ray Radiation from the Clusters of Galaxies},
  journal = {Comments on Astrophysics and Space Physics},
  year    = {1972},
  volume  = {4},
  pages   = {173--178},
  adsurl  = {https://ui.adsabs.harvard.edu/abs/1972CoASP...4..173S},
  bibcode = {1972CoASP...4..173S}
}

@ARTICLE{Sutherland1993,
       author = {{Sutherland}, Ralph S. and {Dopita}, M.~A.},
        title = "{Cooling Functions for Low-Density Astrophysical Plasmas}",
      journal = {\apjs},
         year = 1993,
        month = sep,
       volume = {88},
        pages = {253},
          doi = {10.1086/191823},
       adsurl = {https://ui.adsabs.harvard.edu/abs/1993ApJS...88..253S}
}

@ARTICLE{Haardt1996,
       author = {{Haardt}, Francesco and {Madau}, Piero},
        title = "{Radiative Transfer in a Clumpy Universe. II. The Ultraviolet Extragalactic Background}",
      journal = {\apj},
         year = 1996,
        month = apr,
       volume = {461},
        pages = {20},
          doi = {10.1086/177035},
archivePrefix = {arXiv},
       eprint = {astro-ph/9509093},
 primaryClass = {astro-ph},
       adsurl = {https://ui.adsabs.harvard.edu/abs/1996ApJ...461...20H}
}

@ARTICLE{Kennicutt1998,
       author = {{Kennicutt}, Jr., Robert C.},
        title = "{Star Formation in Galaxies Along the Hubble Sequence}",
      journal = {\araa},
         year = 1998,
        month = jan,
       volume = {36},
        pages = {189-232},
          doi = {10.1146/annurev.astro.36.1.189},
archivePrefix = {arXiv},
       eprint = {astro-ph/9807187},
 primaryClass = {astro-ph},
       adsurl = {https://ui.adsabs.harvard.edu/abs/1998ARA&A..36..189K}
}

@ARTICLE{Krumholz2007,
       author = {{Krumholz}, Mark R. and {Tan}, Jonathan C.},
        title = "{Slow Star Formation in Dense Gas: Evidence and Implications}",
      journal = {\apj},
         year = 2007,
        month = jan,
       volume = {654},
       number = {1},
        pages = {304-315},
          doi = {10.1086/509101},
archivePrefix = {arXiv},
       eprint = {astro-ph/0606277},
 primaryClass = {astro-ph},
       adsurl = {https://ui.adsabs.harvard.edu/abs/2007ApJ...654..304K}
}

@ARTICLE{Rasera2006,
       author = {{Rasera}, Y. and {Teyssier}, R.},
        title = "{The history of the baryon budget. Cosmic logistics in a hierarchical universe}",
      journal = {\aap},
         year = 2006,
        month = jan,
       volume = {445},
       number = {1},
        pages = {1-27},
          doi = {10.1051/0004-6361:20053116},
archivePrefix = {arXiv},
       eprint = {astro-ph/0505473},
 primaryClass = {astro-ph},
       adsurl = {https://ui.adsabs.harvard.edu/abs/2006A&A...445....1R}
}

@ARTICLE{DuboisTeyssier2008,
       author = {{Dubois}, Y. and {Teyssier}, R.},
        title = "{On the onset of galactic winds in quiescent star forming galaxies}",
      journal = {\aap},
         year = 2008,
        month = jan,
       volume = {477},
       number = {1},
        pages = {79-94},
          doi = {10.1051/0004-6361:20078326},
archivePrefix = {arXiv},
       eprint = {0707.3376},
 primaryClass = {astro-ph},
       adsurl = {https://ui.adsabs.harvard.edu/abs/2008A&A...477...79D}
}

@article{Elahi2019,
   title={Hunting for galaxies and halos in simulations with VELOCIraptor},
   volume={36},
   ISSN={1448-6083},
   url={http://dx.doi.org/10.1017/pasa.2019.12},
   DOI={10.1017/pasa.2019.12},
   journal={Publications of the Astronomical Society of Australia},
   publisher={Cambridge University Press (CUP)},
   author={Elahi, Pascal J. and Cañas, Rodrigo and Poulton, Rhys J. J. and Tobar, Rodrigo J. and Willis, James S. and Lagos, Claudia del P. and Power, Chris and Robotham, Aaron S. G.},
   year={2019} }

@ARTICLE{Pratt2009,
       author = {{Pratt}, G.~W. and {Croston}, J.~H. and {Arnaud}, M. and {B{\"o}hringer}, H.},
        title = "{Galaxy cluster X-ray luminosity scaling relations from a representative local sample (REXCESS)}",
      journal = {\aap},
         year = 2009,
        month = may,
       volume = {498},
       number = {2},
        pages = {361-378},
          doi = {10.1051/0004-6361/200810994},
archivePrefix = {arXiv},
       eprint = {0809.3784},
 primaryClass = {astro-ph},
       adsurl = {https://ui.adsabs.harvard.edu/abs/2009A&A...498..361P}
}

@ARTICLE{Pratt2022,
       author = {{Pratt}, G.~W. and {Arnaud}, M. and {Maughan}, B.~J. and {Melin}, J.-B.},
        title = "{Linking a universal gas density profile to the core-excised X-ray luminosity in galaxy clusters up to z {\ensuremath{\sim}} 1.1}",
      journal = {\aap},
         year = 2022,
        month = sep,
       volume = {665},
          eid = {A24},
        pages = {A24},
          doi = {10.1051/0004-6361/202243074},
archivePrefix = {arXiv},
       eprint = {2206.06656},
 primaryClass = {astro-ph.CO},
       adsurl = {https://ui.adsabs.harvard.edu/abs/2022A&A...665A..24P}
}

@ARTICLE{2023MNRAS.524.2539P,
       author = {{Pakmor}, R{\"u}diger and {Springel}, Volker and {Coles}, Jonathan P. and {Guillet}, Thomas and {Pfrommer}, Christoph and {Bose}, Sownak and {Barrera}, Monica and {Delgado}, Ana Maria and {Ferlito}, Fulvio and {Frenk}, Carlos and et al.},
        title = "{The MillenniumTNG Project: the hydrodynamical full physics simulation and a first look at its galaxy clusters}",
      journal = {\mnras},
         year = 2023,
        month = sep,
       volume = {524},
       number = {2},
        pages = {2539-2555},
          doi = {10.1093/mnras/stac3620},
archivePrefix = {arXiv},
       eprint = {2210.10060},
 primaryClass = {astro-ph.CO},
       adsurl = {https://scixplorer.org/abs/2023MNRAS.524.2539P}
}

@article{Nelson2024,
	author = {{Nelson, D.} and {Pillepich, A.} and {Ayromlou, M.} and {Lee, W.} and {Lehle, K.} and {Rohr, E.} and {Truong, N.}},
	title = {Introducing the TNG-Cluster simulation: Overview and the physical properties of the gaseous intracluster medium},
	DOI= "10.1051/0004-6361/202348608",
	url= "https://doi.org/10.1051/0004-6361/202348608",
	journal = {A\&A},
	year = 2024,
	volume = 686,
	pages = "A157",
}

@article{Sijacki2007,
    author = {Sijacki, Debora and Springel, Volker and Di Matteo, Tiziana and Hernquist, Lars},
    title = {A unified model for AGN feedback in cosmological simulations of structure formation},
    journal = {\mnras},
    volume = {380},
    number = {3},
    pages = {877-900},
    year = {2007},
    month = {09},
    issn = {0035-8711},
    doi = {10.1111/j.1365-2966.2007.12153.x},
    url = {https://doi.org/10.1111/j.1365-2966.2007.12153.x},
    eprint = {https://academic.oup.com/mnras/article-pdf/380/3/877/2792738/mnras0380-0877.pdf},
}

@article{Sijacki2008,
    author = {Sijacki, Debora and Pfrommer, Christoph and Springel, Volker and Enßlin, Torsten A.},
    title = {Simulations of cosmic-ray feedback by active galactic nuclei in galaxy clusters},
    journal = {\mnras},
    volume = {387},
    number = {4},
    pages = {1403-1415},
    year = {2008},
    month = {07},
    issn = {0035-8711},
    doi = {10.1111/j.1365-2966.2008.13310.x},
    url = {https://doi.org/10.1111/j.1365-2966.2008.13310.x},
    eprint = {https://academic.oup.com/mnras/article-pdf/387/4/1403/3796068/mnras0387-1403.pdf},
}

@article{Dubois2010,
    author = {Dubois, Yohan and Devriendt, Julien and Slyz, Adrianne and Teyssier, Romain},
    title = {Jet-regulated cooling catastrophe},
    journal = {\mnras},
    volume = {409},
    number = {3},
    pages = {985-1001},
    year = {2010},
    month = {12},
    issn = {0035-8711},
    doi = {10.1111/j.1365-2966.2010.17338.x},
    url = {https://doi.org/10.1111/j.1365-2966.2010.17338.x},
    eprint = {https://academic.oup.com/mnras/article-pdf/409/3/985/3827675/mnras0409-0985.pdf},
}

@article{Dubois2011,
    author = {Dubois, Yohan and Devriendt, Julien and Teyssier, Romain and Slyz, Adrianne},
    title = {How active galactic nucleus feedback and metal cooling shape cluster entropy profiles},
    journal = {\mnras},
    volume = {417},
    number = {3},
    pages = {1853-1870},
    year = {2011},
    month = {11},
    issn = {0035-8711},
    doi = {10.1111/j.1365-2966.2011.19381.x},
    url = {https://doi.org/10.1111/j.1365-2966.2011.19381.x},
    eprint = {https://academic.oup.com/mnras/article-pdf/417/3/1853/3802528/mnras0417-1853.pdf},
}

@article{Teyssier2011,
    author = {Teyssier, Romain and Moore, Ben and Martizzi, Davide and Dubois, Yohan and Mayer, Lucio},
    title = {Mass distribution in galaxy clusters: the role of Active Galactic Nuclei feedback},
    journal = {\mnras},
    volume = {414},
    number = {1},
    pages = {195-208},
    year = {2011},
    month = {06},
    issn = {0035-8711},
    doi = {10.1111/j.1365-2966.2011.18399.x},
    url = {https://doi.org/10.1111/j.1365-2966.2011.18399.x},
    eprint = {https://academic.oup.com/mnras/article-pdf/414/1/195/3799571/mnras0414-0195.pdf},
}

@article{Martizzi2012,
    author = {Martizzi, Davide and Teyssier, Romain and Moore, Ben},
    title = {The formation of the brightest cluster galaxies in cosmological simulations: the case for active galactic nucleus feedback},
    journal = {\mnras},
    volume = {420},
    number = {4},
    pages = {2859-2873},
    year = {2012},
    month = {03},
    issn = {0035-8711},
    doi = {10.1111/j.1365-2966.2011.19950.x},
    url = {https://doi.org/10.1111/j.1365-2966.2011.19950.x},
    eprint = {https://academic.oup.com/mnras/article-pdf/420/4/2859/2930989/mnras0420-2859.pdf},
}

@article{Beckmann2019,
	author = {{Beckmann, R. S.} and {Dubois, Y.} and {Guillard, P.} and {Salome, P.} and {Olivares, V.} and {Polles, F.} and {Cadiou, C.} and {Combes, F.} and {Hamer, S.} and {Lehnert, M. D.} and {Pineau des Forets, G.}},
	title = {Dense gas formation and destruction in a simulated Perseus-like galaxy cluster with spin-driven black hole feedback},
	DOI= "10.1051/0004-6361/201936188",
	url= "https://doi.org/10.1051/0004-6361/201936188",
	journal = {A\&A},
	year = 2019,
	volume = 631,
	pages = "A60",
}

@article{Smith_2001,
doi = {10.1086/322992},
url = {https://doi.org/10.1086/322992},
year = {2001},
month = {jul},
publisher = {},
volume = {556},
number = {2},
pages = {L91},
author = {Smith, Randall K. and Brickhouse, Nancy S. and Liedahl, Duane A. and Raymond, John C.},
title = {Collisional Plasma Models with APEC/APED: Emission-Line Diagnostics of Hydrogen-like and Helium-like Ions},
journal = {\apj}
}

@article{Foster_2012,
doi = {10.1088/0004-637X/756/2/128},
url = {https://doi.org/10.1088/0004-637X/756/2/128},
year = {2012},
month = {aug},
publisher = {The American Astronomical Society},
volume = {756},
number = {2},
pages = {128},
author = {Foster, A. R. and Ji, L. and Smith, R. K. and Brickhouse, N. S.},
title = {UPDATED ATOMIC DATA AND CALCULATIONS FOR X-RAY SPECTROSCOPY},
journal = {\apj}
}

@software{ZuHone2016,
       author = {{ZuHone}, John A. and {Hallman}, Eric. J.},
        title = "{pyXSIM: Synthetic X-ray observations generator}",
 howpublished = {Astrophysics Source Code Library, record ascl:1608.002},
         year = 2016,
        month = aug,
          eid = {ascl:1608.002},
archivePrefix = {ascl},
       eprint = {1608.002},
       adsurl = {https://scixplorer.org/abs/2016ascl.soft08002Z}
}

@ARTICLE{Turk_2011,
       author = {{Turk}, Matthew J. and {Smith}, Britton D. and {Oishi}, Jeffrey S. and {Skory}, Stephen and {Skillman}, Samuel W. and {Abel}, Tom and {Norman}, Michael L.},
        title = "{yt: A Multi-code Analysis Toolkit for Astrophysical Simulation Data}",
      journal = {\apjs},
         year = 2011,
        month = jan,
       volume = {192},
       number = {1},
          eid = {9},
        pages = {9},
          doi = {10.1088/0067-0049/192/1/9},
archivePrefix = {arXiv},
       eprint = {1011.3514},
 primaryClass = {astro-ph.IM},
       adsurl = {https://scixplorer.org/abs/2011ApJS..192....9T}
}

@article{Aghanim2009,
	author = {{Aghanim, N.} and {da Silva, A. C.} and {Nunes, N. J.}},
	title = {Cluster scaling relations from cosmological hydrodynamic simulations in a dark-energy dominated universe},
	DOI= "10.1051/0004-6361/200810692",
	url= "https://doi.org/10.1051/0004-6361/200810692",
	journal = {A\&A},
	year = 2009,
	volume = 496,
	number = 3,
	pages = "637-644",
}

@article{Wang2020,
    author = {Wang, Kuan and Mao, Yao-Yuan and Zentner, Andrew R and Lange, Johannes U and van den Bosch, Frank C and Wechsler, Risa H},
    title = {Concentrations of dark haloes emerge from their merger histories},
    journal = {\mnras},
    volume = {498},
    number = {3},
    pages = {4450-4464},
    year = {2020},
    month = {11},
    issn = {0035-8711},
    doi = {10.1093/mnras/staa2733},
    url = {https://doi.org/10.1093/mnras/staa2733},
    eprint = {https://academic.oup.com/mnras/article-pdf/498/3/4450/33791537/staa2733.pdf},
}

\begin{appendix}

\section{Evolution of gas and stellar masses}\label{app:derivations}

\begin{figure}[ht]
    \centering
    \includegraphics[width=1.0\linewidth]{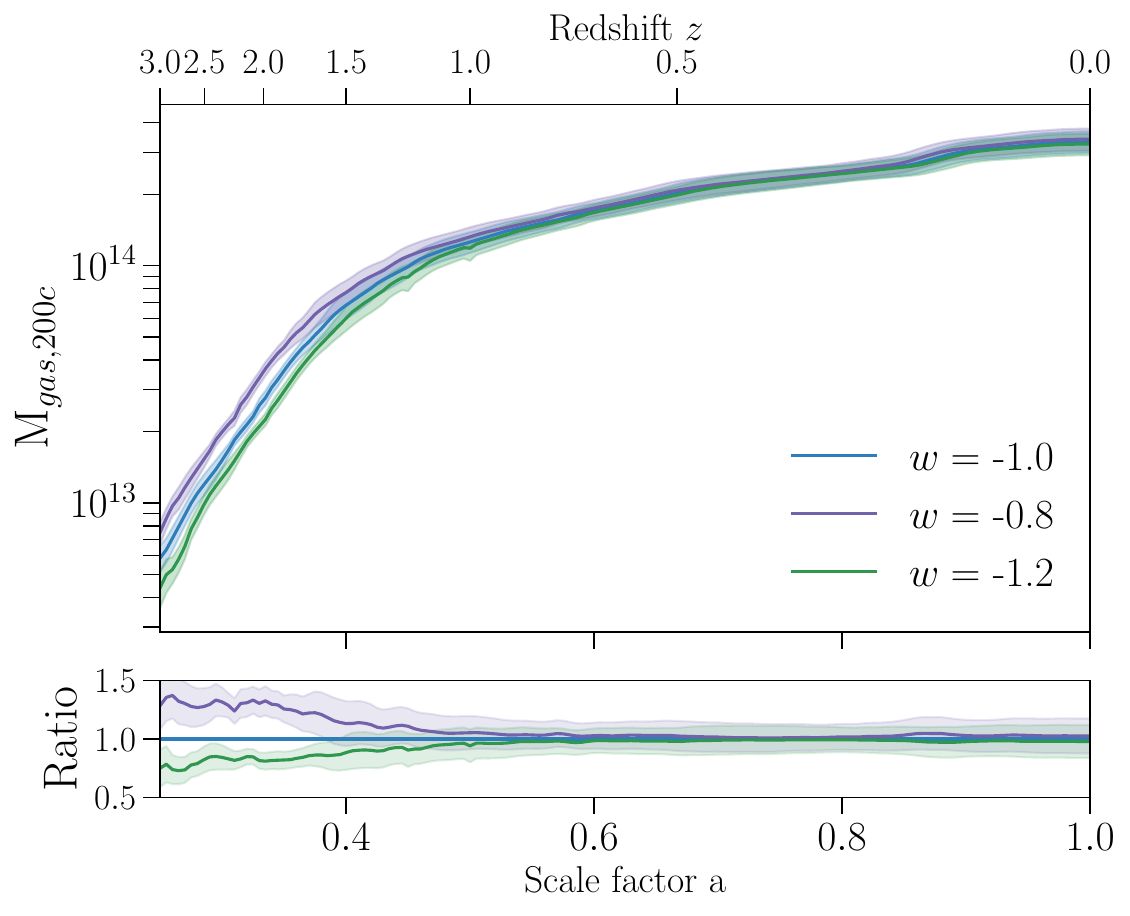}
    \caption{Redshift evolution of the average gas masses $M_{\text{gas},200}$ of the \textsc{adeline} clusters for the $\Lambda$CDM (blue line), quintessence (purple line) and phantom (green line) models. The shaded area corresponds to the $1\sigma$ scatter around the mean.}
    \label{fig:m200gas_z}
\end{figure}

\begin{figure}[ht]
    \centering
    \includegraphics[width=1.0\linewidth]{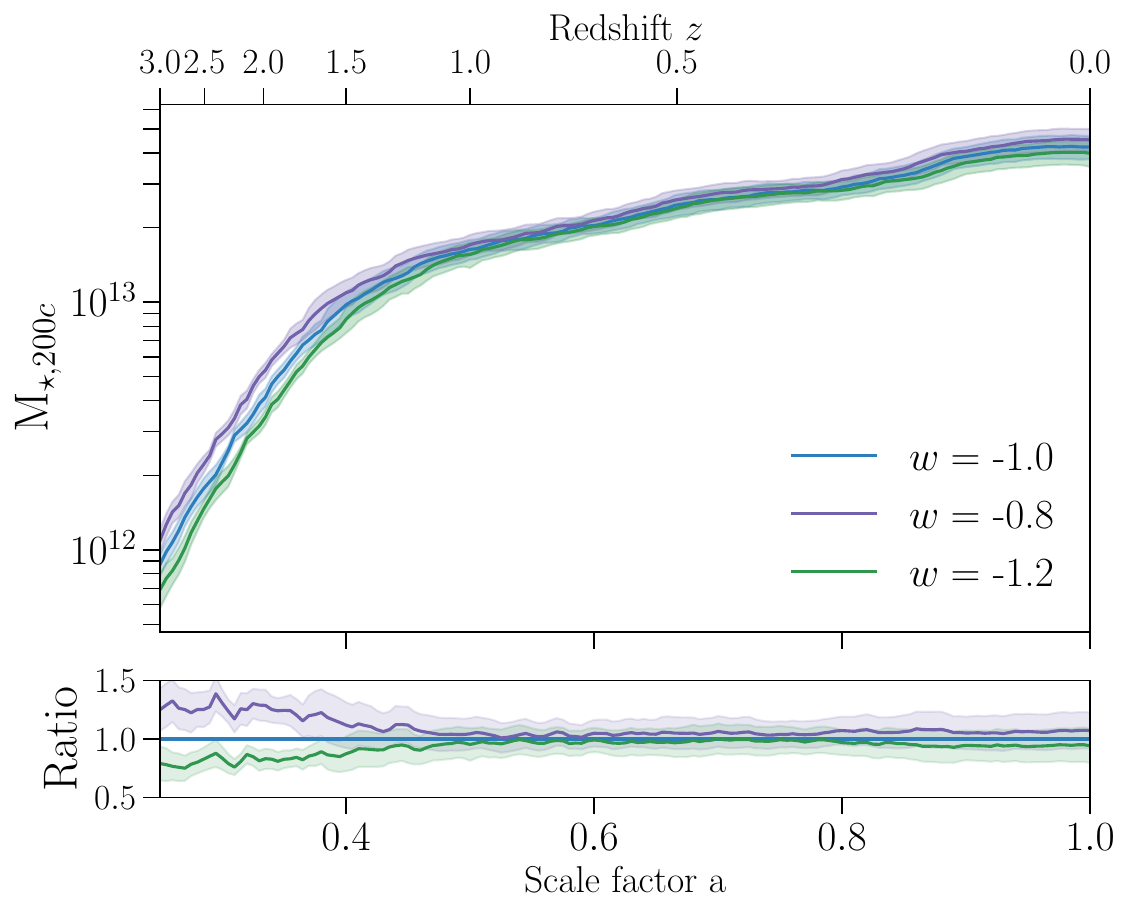}
    \caption{Redshift evolution of the average stellar masses $M_{\text{star},200}$ of the \textsc{adeline} clusters for the $\Lambda$CDM (blue line), quintessence (purple line) and phantom (green line) models. The shaded area corresponds to the $1\sigma$ scatter around the mean.}
    \label{fig:m200star_z}
\end{figure}

In Fig.~\ref{fig:m200gas_z} and Fig.~\ref{fig:m200star_z}, we show the average redshift evolution of the gas and stellar masses, respectively, of the \textsc{adeline} clusters.

\section{AGN feedback efficiency and SFR evolution}\label{app:derivations}

\begin{figure}[ht]
    \centering
    \includegraphics[width=1.0\linewidth]{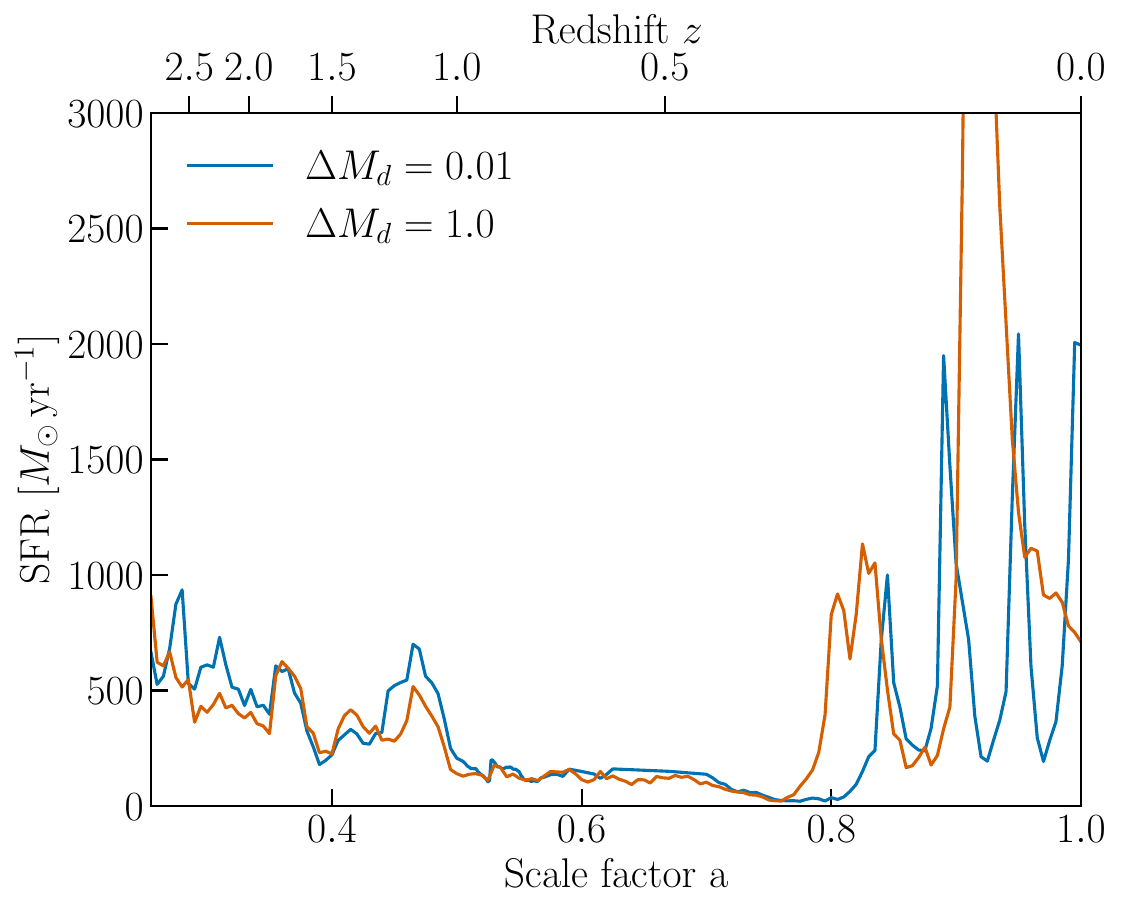}
    \caption{SFR evolution over redshift of the AD6 cluster ($\Lambda$CDM version) for the two models of kinetic AGN feedback explored in this work: $\Delta M_d = 1.0$ (orange line) and $\Delta M_d = 0.01$ (blue line).}
    \label{fig:SFR_agn_weak_strong}
\end{figure}

In Fig.~\ref{fig:SFR_agn_weak_strong}, we show the evolution of the SFR over redshift of the $\Lambda$CDM version of the AD6 cluster for the two modes of AGN kinetic feedback that we explore. The first mode, $\Delta M_d = 1.0$ models strong injections of momentum in the ICM that are very spaced in time (especially at low redshift) while the second mode, $\Delta M_d = 0.01$ models less intense but more frequent AGN bursts.

\newpage

\section{Impact of the low regulation of SFR by AGN feedback on  the evolution of gas and stellar fraction}\label{app:appendixC}

\begin{figure}[ht]
    \centering
    \includegraphics[width=1.0\linewidth]{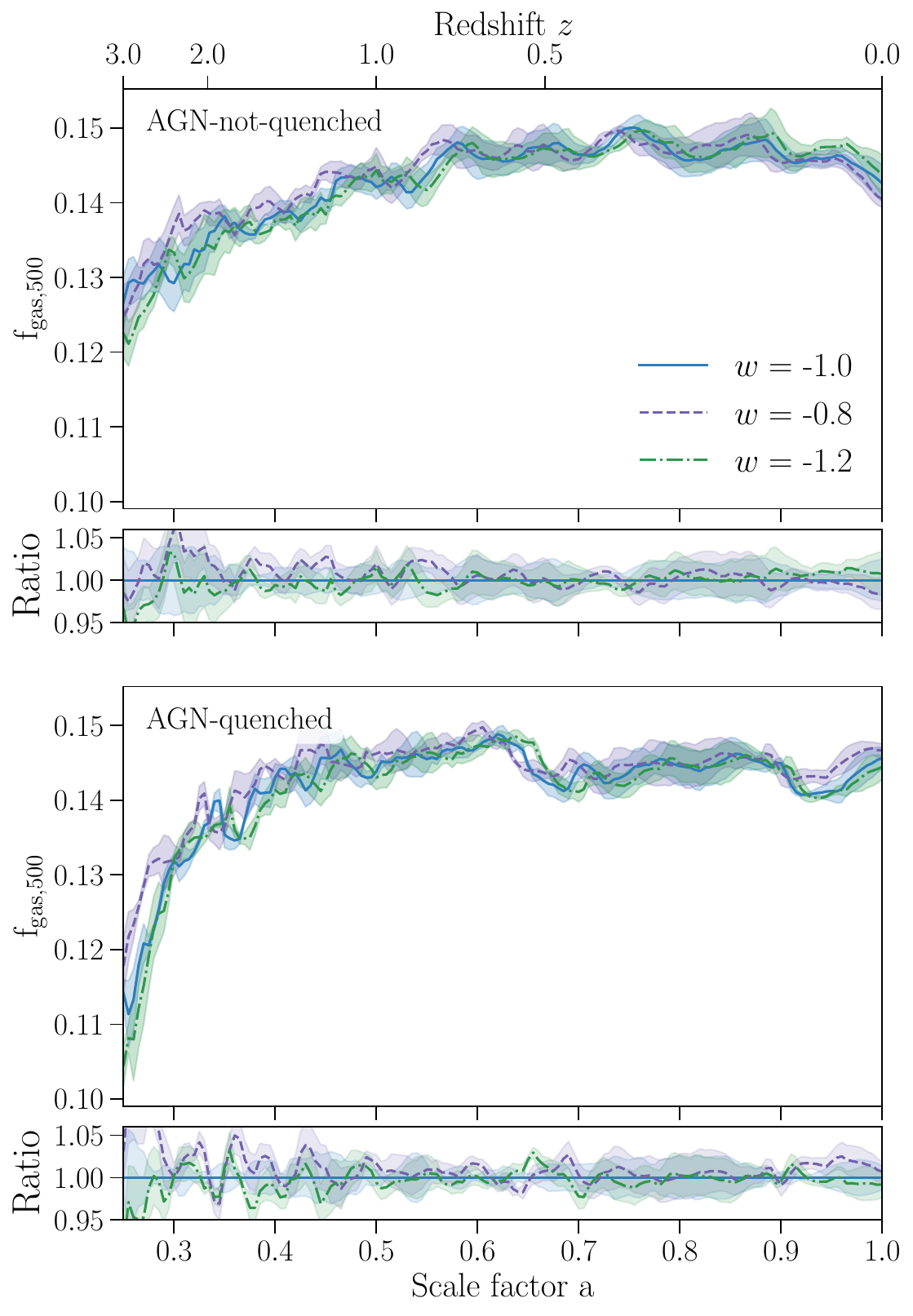}
    \caption{Redshift evolution of the average gas fraction $f_{\text{gas},500}$ of the \textsc{adeline} clusters for the $\Lambda$CDM (solid blue line), quintessence (dashed purple line) and phantom (dashdotted green line) models. The top and bottom panels show the averages for the AGN-quenched and AGN-not-quenched sub-samples, respectively. The shaded area corresponds to the $1\sigma$ scatter around the mean.}
    \label{fig:fgas_over_z_AGN}
\end{figure}

\begin{figure}[ht]
    \centering
    \includegraphics[width=1.0\linewidth]{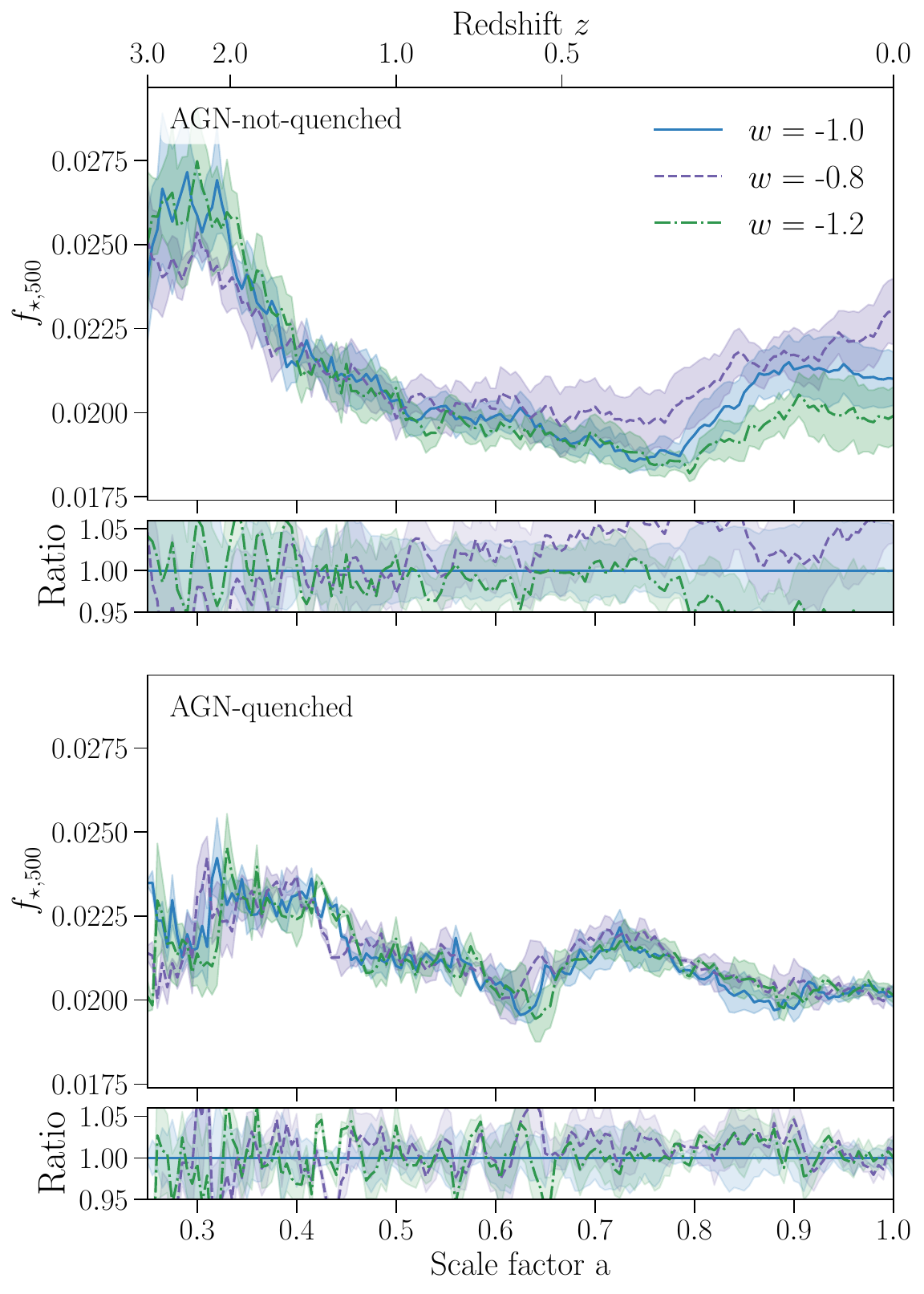}
    \caption{Redshift evolution of the average gas fraction $f_{\text{star},500}$ of the \textsc{adeline} clusters for the $\Lambda$CDM (solid blue line), quintessence (dashed purple line) and phantom (dashdotted green line) models. The top and bottom panels show the averages for the AGN-quenched and AGN-not-quenched sub-samples, respectively. The shaded area corresponds to the $1\sigma$ scatter around the mean.}
    \label{fig:fstar_over_z_AGN}
\end{figure}

On Fig.~\ref{fig:fgas_over_z_AGN} and Fig.~\ref{fig:fstar_over_z_AGN}, we show the evolution of the gas fraction $f_{{\rm gas},500}$ and stellar fraction $f_{\star,500}$, respectively, over redshift, distinguishing between the AGN-not-quenched and AGN-quenched subsets of clusters.

\section{Impact of the low regulation of SFR by AGN feedback on DM and stellar mass profiles at low $z$}\label{app:appendixD}

\begin{figure}[ht]
    \centering
    \includegraphics[width=0.85\linewidth]{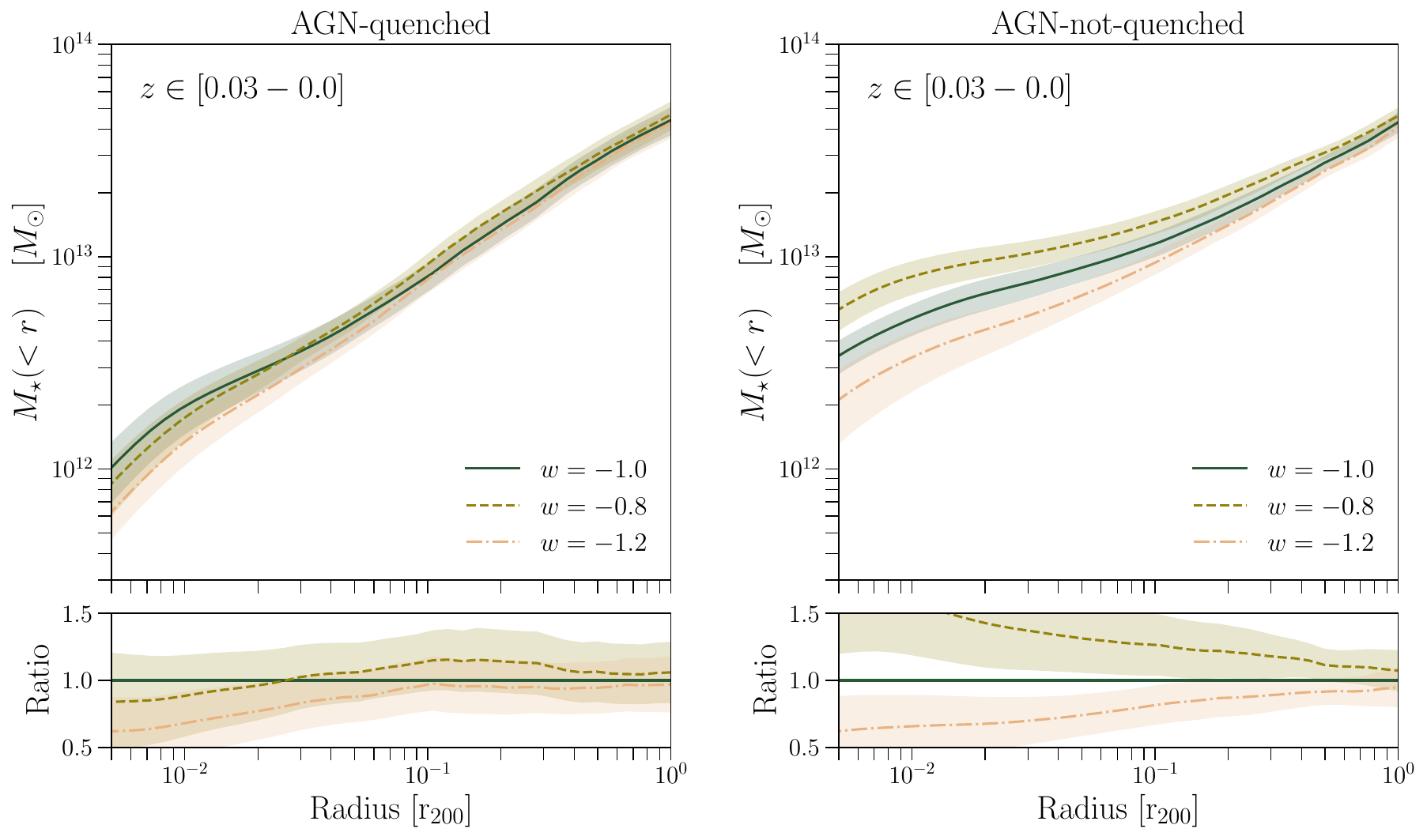}
    \caption{Average stellar cumulative mass profiles of the \textsc{adeline} clusters at low for the quintessence-like (dashed lines), $\Lambda$CDM (solid lines) and phantom-like (dashdotted lines) models respectively, separating between the AGN-quenched sample (left) and the AGN-not-quenched sample (right). The shaded areas correspond to the $1\sigma$ scatter around the mean.}
    \label{fig:star_mass_profiles_last_bin_subsets_AGNfailed_notfailed}
\end{figure}

\begin{figure}[ht]
    \centering
    \includegraphics[width=0.85\linewidth]{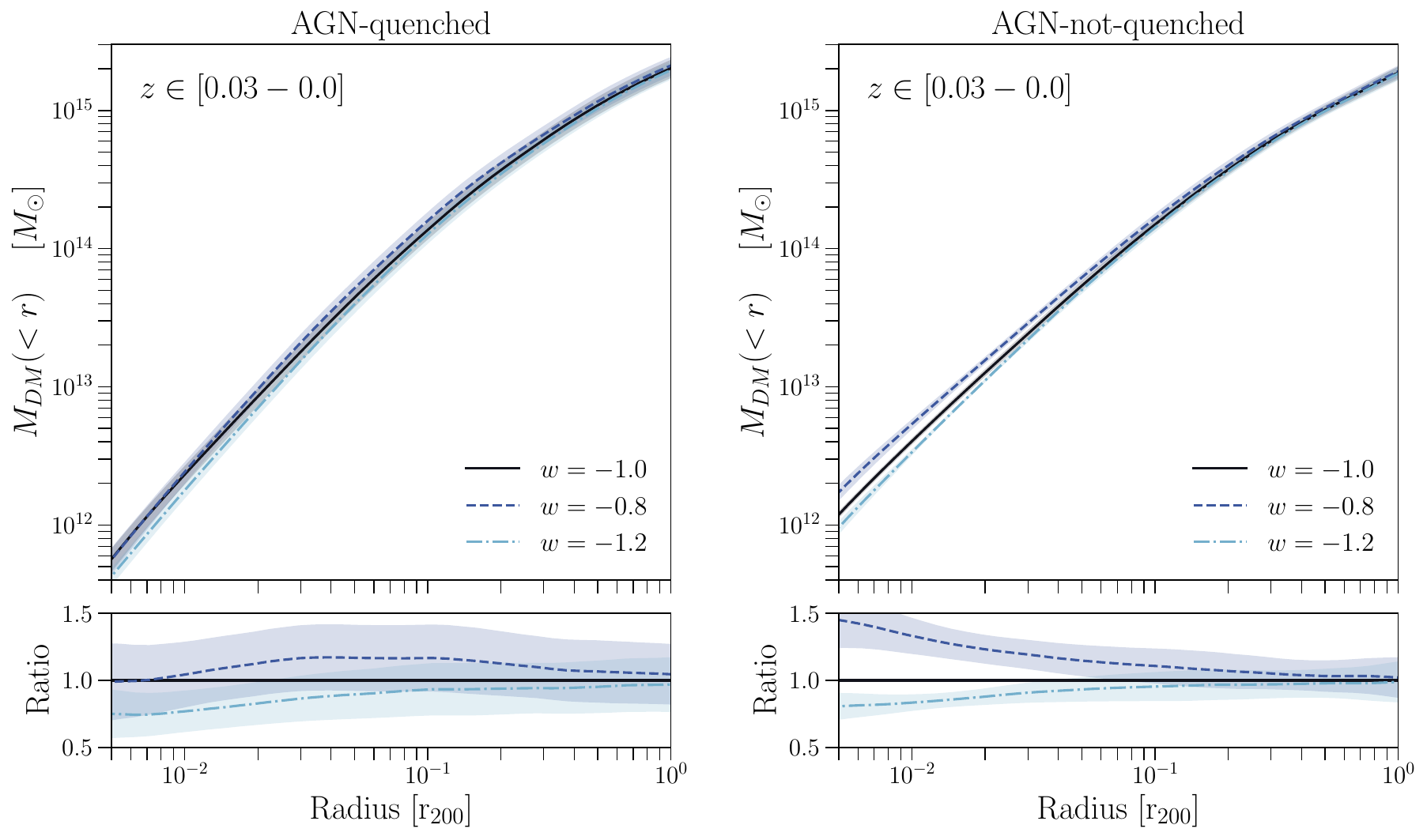}
    \caption{Average dark matter cumulative mass profiles of the \textsc{adeline} clusters at low for the quintessence-like (dashed lines), $\Lambda$CDM (solid lines) and phantom-like (dashdotted lines) models respectively, separating between the AGN-quenched sample (left) and the AGN-not-quenched sample (right). The shaded areas correspond to the $1\sigma$ scatter around the mean.}
    \label{fig:dm_mass_profiles_last_bin_subsets_AGNfailed_notfailed}
\end{figure}

In Fig.~\ref{fig:star_mass_profiles_last_bin_subsets_AGNfailed_notfailed} and Fig.~\ref{fig:dm_mass_profiles_last_bin_subsets_AGNfailed_notfailed}, we show the stacked DM and stellar mass profiles in the low redshift range, distinguishing between the AGN-quenched and AGN-not-quenched sub-samples.

\onecolumn

\end{appendix}

\end{document}